\documentclass[a4paper,11pt]{article}
\usepackage{jheppub} 
\usepackage{lineno}
\usepackage{slashed}
\usepackage{xcolor}
\usepackage{subfigure}
\usepackage{comment}
\usepackage{array}
\usepackage{xcolor}

\makeatletter
\gdef\@fpheader{\phantom{Prepared for submission to JHEP}}
\DeclareRobustCommand{\cev}[1]{%
  {\mathpalette\do@cev{#1}}%
}
\newcommand{\do@cev}[2]{%
  \vbox{\offinterlineskip
    \sbox\z@{$\m@th#1 x$}%
    \ialign{##\cr
      \hidewidth\reflectbox{$\m@th#1\vec{}\mkern4mu$}\hidewidth\cr
      \noalign{\kern-\ht\z@}
      $\m@th#1#2$\cr
    }%
  }%
}

\title{\boldmath $B \to f_2(1270)$ form factors at next-to-leading order from the $B$-meson light-cone sum rules}

\author[a,*]{Hao-Yi Ci,\note[*]{Corresponding authors.}}
\author[b,*]{Teng-Fei Wang,}
\author[a,*]{Xue-Chen Zhao}
\affiliation[a]{Nankai University,\\
Weijin Road 94, Tianjin 300071, P.R. China}
\affiliation[b]{School of Science and Engineering, The Chinese University of Hong Kong, Shenzhen,\\
Shenzhen 518172, China}

\emailAdd{cihaoyi@mail.nankai.edu.cn}
\emailAdd{226010452@link.cuhk.edu.cn}
\emailAdd{zhaoxuechen@nankai.edu.cn}

\abstract{ We construct the light-cone sum rules (LCSRs) for the $B \to f_2(1270)$ transition form factors at next-to-leading-order accuracy based on the $B$-meson light-cone distribution amplitudes (LCDAs). The factorization formula for the vacuum-to-$B$-meson correlation functions with local derivative interpolating currents for the tensor meson is established at leading power in the $\sqrt{\Lambda_{\rm QCD}/m_b}$ expansion using the method of regions. The large logarithms in the factorization formula are further resummed to next-to-leading-logarithmic (NLL) accuracy by means of renormalization group evolution. Numerically, the LCSR results for the seven $B \to f_2(1270)$ form factors are extrapolated to the entire kinematic region using the BCL $z$-series parametrization, thereby providing theoretical predictions for comparison with future experimental measurements.}

\begin{document}
\maketitle
\flushbottom
\section{Introduction}
\label{sec:intro}

Semileptonic $B$-meson decays encode both the quark-flavor mixing mechanism of the Standard Model (SM) and rich information on strong-interaction dynamics, and therefore play an important role for precision determinations of the Cabibbo-Kobayashi-Maskawa (CKM) matrix elements and searches for new physics. For many years, the exclusive and inclusive determinations of $|V_{ub}|$ exhibited a persistent tension at the level of $2$--$3\sigma$, which has gradually diminished with successive updates of the inclusive analyses and world averages, and has been reduced to approximately one standard deviation in the latest PDG average \cite{ParticleDataGroup:2026mpi}. In recent years, as lattice QCD calculations have been extended to a broader kinematic region, the systematic uncertainties associated with the LCSR approach have become more evident. Earlier PDG reviews also quoted exclusive determinations of $|V_{ub}|$ incorporating LCSR information, which tended to slightly increase the tension with the inclusive determination \cite{ParticleDataGroup:2024cfk}. Nevertheless, the predictive capability of LCSR in the large-recoil region remains highly valuable. As pointed out in Ref.~\cite{Cui:2023jiw}, combined with a $z$-series parametrization, LCSR calculations can provide a large set of strongly correlated form factor inputs at large recoil, which impose stringent constraints on the $q^2$ dependence of the form factors in combined analyses of multiple semileptonic decay channels. Although the tension in $|V_{ub}|$ has been substantially reduced in recent years, a more precise understanding of the underlying quark-flavor mixing mechanism requires systematic uncertainties to be brought under better control and the predictive power of QCD to be further exploited at higher loop orders.

Built upon light-cone expansions, dispersion relations, and the assumption of quark-hadron duality, the LCSR approach has achieved substantial success in the study of multiscale heavy-to-light processes, particularly semileptonic $B$-meson decays \cite{Khodjamirian:2023wol}. In particular, next-to-leading-order QCD corrections and higher-twist contributions have been systematically investigated for processes such as $B\to S\ell\bar{\nu}_\ell$ \cite{Han:2023pgf}, $B\to P\ell\bar{\nu}_\ell$ \cite{Wang:2015vgv,Lu:2018cfc,Gubernari:2018wyi}, $B\to V\ell\bar{\nu}_\ell$ \cite{Bharucha:2015bzk,Gao:2019lta}, and $B\to A\ell\bar{\nu}_\ell$ \cite{Di:2025hdu}, both of which have been found to induce sizable effects on the resulting form factors. Compared with others, the tensor meson offers a richer phenomenology due to its spin-2 nature, while its interpolating current necessarily involves gauge-covariant derivatives and thus introduces additional theoretical complexity. Correspondingly, the loop corrections to such processes exhibit distinctly different dynamical structures and are therefore also of considerable theoretical interest.

The intrinsically nonperturbative nature of hadronic processes prevents them from being fully described by an order-by-order calculation within QCD. To address such problems, a variety of nonperturbative methods have been developed. Of particular relevance to the present work, the $B\to T$ form factors were studied in the covariant light-front (CLF) quark model in Ref.~\cite{Cheng:2009ms}, while a later analysis employed an improved self-consistent CLF formulation based on the type-II correspondence scheme, which resolves the self-consistency and covariance problems encountered in the traditional treatment~\cite{Chen:2021ywv}. In the perturbative QCD approach based on $k_T$ factorization, the $B\to T$ form factors are expressed as convolutions of hadronic wave functions and perturbatively calculable hard kernels in the large-recoil region~\cite{Wang:2010ni}. The $B_{(s)}\to T$ form factors have also been studied using three-point QCD sum rules, where the three-point correlation functions are evaluated by means of a local operator-product expansion including vacuum-condensate contributions and matched to the hadronic representation through quark-hadron duality and Borel transformation~\cite{Khosravi:2015jfa}.

The LCSR approach has several advantages in the study of heavy-to-light transitions. Relative to light-front quark models, it is formulated more directly in terms of QCD degrees of freedom, with the nonperturbative dynamics encoded in hadronic light-cone distribution amplitudes. Compared with the perturbative QCD approach, LCSR does not require the form factors to be dominated entirely by perturbative hard scattering and can naturally incorporate soft contributions. And in contrast to three-point QCD sum rules based on the local operator-product expansion, the light-cone expansion is better suited to energetic light final states and organizes nonperturbative effects systematically according to twist. However, since the soft contributions depend on the nonperturbative inputs of hadronic light-cone distribution amplitudes, LCSR inevitably carries a certain degree of LCDA-model dependence. The assumption of quark-hadron duality, together with the Borel and continuum-threshold parameters introduced to suppress the continuum contributions, also gives rise to systematic uncertainties. Combined with the truncation of perturbative calculations, the finite accuracy of the twist expansion of the hadronic distribution amplitudes, and the power expansion inherent in the factorization framework, the precision of LCSR predictions is therefore limited by several sources of theoretical uncertainty. In addition, since the underlying expansion is performed near the light cone, the direct applicability of LCSR is restricted to the large-recoil region \cite{Colangelo:2000dp}. Within the LCSR framework, early studies employing the light-cone distribution amplitudes of the final-state tensor meson focused on the radiative $B\to K_2^*\gamma$ transition~\cite{Safir:2001cd}. With the subsequent development of tensor-meson LCDAs, the analysis was extended to the complete set of $B_{u,d,s}\to T$ form factors~\cite{Yang:2010qd}. The $B\to f_2(1270)$ form factors were further investigated by including higher-twist two- and three-particle tensor-meson distribution amplitudes~\cite{Emmerich:2018rug}. Alternatively, LCSRs based on $B$-meson distribution amplitudes were developed for the $B\to K_2^*,a_2,f_2$ transitions~\cite{Wang:2010tz}, and later extended to $B\to D_2^*,K_2^*,a_2,f_2$ with two-particle higher-twist contributions up to twist four~\cite{Aliev:2019ojc}. These calculations, however, were performed at tree level in QCD.

In this work, we construct the LCSRs for the $B\to f_2(1270)$ form factors $V$, $A_0$, $A_1$, $A_2$, $T_1$, $T_2$, and $T_3$ at $\mathcal{O}(\alpha_s)$ and at leading power in the $\lambda$ expansion, with $\lambda=\sqrt{\Lambda_{\rm QCD}/m_{b}}$. And we employ the $B$-meson LCDAs as the nonperturbative inputs to the LCSR framework \cite{Khodjamirian:2005ea, DeFazio:2005dx,Khodjamirian:2006st}. To this end, we evaluate four vacuum-to-$B$-meson correlation functions constructed from the helicity-0 and helicity-$\pm1$ spin-2 projections of the interpolating current for the tensor meson and the vector and tensor weak currents. Using the method of regions \cite{Beneke:1997zp}, we factorize the perturbative dynamics associated with the hard and hard-collinear regions from the soft nonperturbative hadronic contributions in the correlation functions, which are encoded in the hard functions, jet functions, and $B$-meson LCDAs, respectively. We verify the scale independence of the factorization formula at $\mathcal{O}(\alpha_s)$ and employ renormalization group evolution to evolve the hard functions and LCDA contributions to the hard-collinear scale, thereby obtaining NLL-resummed LCSR predictions for the $B\to f_2(1270)$ form factors.

For the numerical analysis, we adopt the equation-of-motion (EOM) constrained models of the $B$-meson LCDAs developed in Refs.~\cite{Braun:2017liq,Beneke:2018wjp}, with the inverse moment $\lambda_B$ and the shape parameters varied within their phenomenologically allowed ranges to estimate the theoretical uncertainties. The LCSRs are evaluated in the large-recoil region, where the light-cone expansion is well justified. To extend the predictions to the entire kinematic region, the resulting form factors are extrapolated from large recoil to the full physical $q^2$ range using the BCL $z$-series parametrization \cite{Bourrely:2008za}.

The remainder of this paper is organized as follows. In Section~\ref{sec:tree-level-lcsr}, we introduce the form factors and correlation functions and derive the tree-level LCSRs. Section~\ref{sec:one-loop-calculation} is devoted to the one-loop matching, where we derive the renormalized hard and jet functions, verify the factorization formulae, and implement the RG evolution required for NLL resummation. The NLO LCSRs for the $B\to f_2(1270)$ form factors are derived in section~\ref{sec:nlo-lcsr}. The numerical analysis is presented in Section~\ref{sec:numerical-analysis}. Based on the specified theoretical inputs, we present the numerical predictions for the form factors in the large-recoil region and further extrapolate them to the full physical $q^2$ region using the BCL parametrization. Section~\ref{sec:conclusion} concludes the paper with a summary of our main results.

\section{The LCSR of form factors at tree level}
\label{sec:tree-level-lcsr}

\subsection{\texorpdfstring{Definition of $B\to f_2(1270)$ form factors and the framework}{Definition of B -> f2(1270) form factors and the framework}}
Based on the previous work \cite{Wang:2010ni}, the $B \to T$ form factors can be defined as
\begin{align}
\langle T(p,\epsilon)|\bar{q}\gamma^\mu b|\bar{B}(p_B)\rangle ={}&-\frac{2V(q^2)}{m_B+m_T}\epsilon^{\mu\nu\rho\sigma}\epsilon_{T\nu}^*p_{B\rho}p_{\sigma}, \nonumber\\
\langle T(p,\epsilon)|\bar{q}\gamma^\mu\gamma_5b|\bar{B}(p_B)\rangle ={}&\ 2im_TA_0(q^2)\frac{\epsilon_T^*\cdot q}{q^2}q^\mu \nonumber\\
& +i(m_B+m_T)A_1(q^2)\left[\epsilon_{T}^{*\mu}-\frac{\epsilon_T^*\cdot q}{q^2}q^\mu\right] \nonumber \\
 & -iA_2(q^2)\frac{\epsilon_T^*\cdot q}{m_B+m_T}\left[P^\mu-\frac{m_B^2-m_T^2}{q^2}q^\mu\right], \nonumber\\
\langle T(p,\epsilon)|\bar{q}\sigma^{\mu\nu}q_\nu b|\bar{B}(p_B)\rangle ={}& -2iT_1(q^2)\epsilon^{\mu\nu\rho\sigma}\epsilon_{T\nu}^*p_{B\rho}p_{\sigma}, \nonumber\\
\langle T(p,\epsilon)|\bar{q}\sigma^{\mu\nu}\gamma_5q_\nu b|\bar{B}(p_B)\rangle ={}&\ T_2(q^2)\left[(m_B^2-m_T^2)\epsilon_{T}^{*\mu}-\epsilon_T^*\cdot qP^\mu\right] \nonumber \\
&+T_3(q^2)\epsilon_T^*\cdot q\left[q^\mu-\frac{q^2}{m_B^2-m_T^2}P^\mu\right],
\label{eq:form-factor-definitions}
\end{align}
where $q^\mu = p_B^\mu-p^\mu$ is the momentum transfer, $P^\mu = p_B^\mu+p^\mu$ is the sum of the momenta of the $B$-meson and the final-state tensor particle, and $\epsilon_T^{\mu\nu}$ is the polarization tensor of the tensor particle, and we use $\epsilon_{0123}=-1$. Compared with the $B\to V$ form factors \cite{Gao:2019lta}, the definition of the $B\to T$ form factors differs only by an overall hadronic-state phase factor of $i$. The polarization tensor with a single Lorentz index is a shorthand notation, which implies a contraction with $p_B^\nu$, $\epsilon_{\mu}^{T}=\epsilon^T_{\mu\nu} p^{\nu}_B/m_B$. Here are some useful formulas for the polarization tensor:
\begin{equation}
    \epsilon^T_{\mu\nu}p^\nu=0, \quad \epsilon^\mu_{T\mu}=0 
\end{equation}
\begin{equation}
    \sum_\xi\epsilon_{T\mu\nu}^{(\xi)}\left(\epsilon_{T\rho\sigma}^{(\xi)}\right)^*=\frac{1}{2}M_{\mu\rho}M_{\nu\sigma}+\frac{1}{2}M_{\mu\sigma}M_{\nu\rho}-\frac{1}{3}M_{\mu\nu}M_{\rho\sigma}
    \label{eq:polarsum}
\end{equation}
where $M_{\mu\nu}=g_{\mu\nu}-\frac{p_{\mu}p_{\nu}}{m_{f_2}^2}$. The absence of a kinematic singularity in the axial-vector matrix element and the Dirac algebra relating the tensor and pseudotensor currents imply, respectively,
\begin{equation}
	2m_T A_0(0)=(m_B+m_T)A_1(0)-(m_B-m_T)A_2(0),\qquad
	T_1(0)=T_2(0).
	\label{eq:kinematic-constraints}
\end{equation}

To construct the light-cone sum rules for the $B \to f_2(1270)$ form factors, we introduce an interpolating current whose vacuum-to-tensor matrix element is nonvanishing and can be parametrized by the tensor-meson decay constant. For a tensor meson $T(p,\xi)$ with momentum $p$ and helicity $\xi$, the relevant interpolating current involving covariant derivatives is defined as follows \cite{Cheng:2010yd}:
\begin{equation}
\langle T(p,\xi)|J_{\mu\nu}(0)|0\rangle =f_Tm_T^2\epsilon_{\mu\nu}^{*(\xi)},
\end{equation}
where
\begin{equation}
J_{\mu\nu}(0)=\frac{1}{2}\left[\bar{q}_1(0)\gamma_\mu \, i \, \overset{\leftrightarrow}{D}_{\nu} \, q_2(0)+\bar{q}_1(0)\gamma_\nu \, i\, \overset{\leftrightarrow}{D}_{\mu} \,  q_2(0)\right],
\end{equation}
and $\overset{\leftrightarrow}{D}_{\mu}=\overset{\rightarrow}{D}_{\mu}-\overset{\leftarrow}{D}_{\mu}$ with $\overset{\rightarrow}{D}_{\mu}=\overset{\rightarrow}{\partial}_{\mu}-ig_s A_\mu^a T^a$ and $\overset{\leftarrow}{D}_{\mu}=\overset{\leftarrow}{\partial}_{\mu}+ig_s A_\mu^a T^a$. We take $f_2(1270)$ to be the isoscalar state $(u\bar u+d\bar d)/\sqrt{2}$ and neglect its small mixing with $f_2'(1525)$~\cite{Cheng:2010hn}. Accordingly, the interpolating current defined above is understood as the normalized isoscalar combination
\begin{equation}
J_{\mu\nu}(0)=\frac{1}{\sqrt{2}}\sum_{q=u,d}\frac{1}{2}\left[\bar{q}(0)\gamma_\mu \, i \, \overset{\leftrightarrow}{D}_{\nu} \, q(0)+\bar{q}(0)\gamma_\nu \, i\, \overset{\leftrightarrow}{D}_{\mu} \,  q(0)\right],
\label{eq:f2-current}
\end{equation}
for which $f_T$ coincides with the decay constant $f_{f_2}$ defined in Ref.~\cite{Cheng:2010hn}.\par
In constructing the vacuum-to-$B$-meson correlation functions, we note that the symmetric tensor interpolating current $J_{\mu\nu}$ can also couple to spin-0 and spin-1 states:
\begin{equation}
\begin{aligned}
\langle 0|J_{\mu\nu}|S(p)\rangle&=a_S\,p_\mu p_\nu+b_S\,g_{\mu\nu},\\
\langle 0|J_{\mu\nu}|V(p,e)\rangle&=c_V\,(p_\mu e_\nu+p_\nu e_\mu),
\end{aligned}
\end{equation}
with $p\cdot e=0$. If one performs a power expansion of the interpolating current in the light-cone basis and retains only its leading-power component $n^\mu n^\nu J_{\mu\nu}$, the resulting correlation function receives spin-0 and spin-1 contributions in addition to the desired spin-2 contribution. Contracting $J_{\mu\nu}$ with symmetric tensors that are transverse to $p$ and traceless eliminates the lower-spin contamination exactly, without invoking the leading-power approximation. To construct such tensors, we introduce the vector $\hat e^\mu$, which, together with $p^\mu$, spans the longitudinal subspace:
\begin{equation}
	\hat e^{\mu}\equiv n\cdot p\,\bar n^{\mu}-\bar n\cdot p\,n^{\mu},
	\qquad
	p\cdot\hat e=0,\qquad \hat e^{\,2}=-4p^2.
\end{equation}
We introduce a rank-four projection operator $P^{(2)}$~\cite{Rivers:1964nfl,Barnes:1965ylk,VanNieuwenhuizen:1973fi} to project the interpolating current $J_{\mu\nu}$ onto the spin-2 subspace:
\begin{equation}
\begin{aligned}
\theta_{\mu\nu}(p)&\equiv g_{\mu\nu}-\frac{p_\mu p_\nu}{p^2}=g_{\perp\mu\nu}-\frac{\hat e_\mu\hat e_\nu}{4p^2},\\
P^{(2)}_{\mu\nu,\alpha\beta}(p)&\equiv\frac{1}{2}\left[\theta_{\mu\alpha}(p)\,\theta_{\nu\beta}(p)+\theta_{\mu\beta}(p)\,\theta_{\nu\alpha}(p)\right]-\frac{1}{D-1}\,\theta_{\mu\nu}(p)\,\theta_{\alpha\beta}(p),
\end{aligned}
\label{eq:spin2-full-projector}
\end{equation}
where $g_\perp^{\mu\nu}=g^{\mu\nu}-(n^\mu\bar n^\nu+n^\nu\bar n^\mu)/2$ is the transverse metric and the light-cone vectors satisfy $ n^2=\bar{n}^2=0$ and $ n \cdot \bar{n} = 2 $. Here $\theta_{\mu\nu}(p)$ projects a vector onto the $(D-1)$-dimensional subspace orthogonal to $p$. Applying $\theta(p)$ to both indices of $J^{\alpha\beta}$ eliminates the spin-1 matrix element and the term $a_S p_\mu p_\nu$ of the spin-0 matrix element. Although $J_{\mu\nu}$ is already symmetric, the first term of $P^{(2)}$ is explicitly symmetrized under $\mu\leftrightarrow\nu$ and $\alpha\leftrightarrow\beta$ to ensure that the projector annihilates any antisymmetric tensor component. The last term of $P^{(2)}$ further subtracts the trace in the $(D-1)$-dimensional subspace, thereby removing the remaining spin-0 contribution originating from $b_Sg_{\mu\nu}$. Hence $p^\mu P^{(2)}_{\mu\nu,\alpha\beta}=g^{\mu\nu}P^{(2)}_{\mu\nu,\alpha\beta}=0$, and $P^{(2)}$ leaves every symmetric, transverse and traceless tensor unchanged. For $D=4$ and $p^2=m_{f_2}^2$, $\theta_{\mu\nu}(p)$ becomes $M_{\mu\nu}$ and $P^{(2)}$ reduces to the polarization sum in Eq.~\eqref{eq:polarsum}. The helicity-0 and helicity-$\pm1$ components of the tensor meson are then extracted by the spin-2 projection tensors
\begin{equation}
\hat{\mathcal L}^{\rho\nu}\equiv\hat e^{\rho}\hat e^{\nu}+\frac{4p^2}{D-2}\,g_\perp^{\rho\nu},
\qquad
\hat{\mathcal V}_{\mu}^{\ \rho\nu}\equiv\frac{1}{2}\left(g_{\perp\mu}^{\ \ \rho}\,\hat e^{\nu}+g_{\perp\mu}^{\ \ \nu}\,\hat e^{\rho}\right).
\label{eq:spin2-projectors}
\end{equation}
The two projection tensors are obtained from the contractions $\hat e^{\alpha}\hat e^{\beta}P^{(2)}_{\alpha\beta,\rho\nu}=\frac{D-2}{D-1}\,\hat{\mathcal L}_{\rho\nu}$ and $g_{\perp\mu}^{\ \ \alpha}\,\hat e^{\beta}P^{(2)}_{\alpha\beta,\rho\nu}=\hat{\mathcal V}_{\mu\rho\nu}$. Unlike $P^{(2)}$, both tensors are free of $1/p^2$ terms. With $\bar n\cdot p=p^2/(n\cdot p)$, they satisfy $p_\rho\hat{\mathcal L}^{\rho\nu}=g_{\rho\nu}\hat{\mathcal L}^{\rho\nu}=0$ and $p_\rho\hat{\mathcal V}_{\mu}^{\ \rho\nu}=g_{\rho\nu}\hat{\mathcal V}_{\mu}^{\ \rho\nu}=0$ for arbitrary off-shell $p^2$ in $D=4-2\epsilon$ dimensions, as required by the dispersion relation. In particular, the $D$-dependence of the coefficient $4p^2/(D-2)$ must be retained to avoid spurious finite contributions arising from the product of the $\mathcal O(\epsilon)$ trace with one-loop poles. At the pole $p^2=m_T^2$, $\hat{\mathcal L}^{\rho\nu}J_{\rho\nu}$ couples exclusively to the helicity-0 state, whereas $\hat{\mathcal V}_{\mu}^{\ \rho\nu}J_{\rho\nu}$ couples only to the helicity-$\pm1$ states. The helicity-$\pm2$ states do not contribute to the $B\to f_2(1270)$ transition, since $\epsilon^{\mu\nu}p_{B\nu}$ vanishes for these states. We thus define the longitudinal and transverse projected currents
\begin{equation}
J^{\parallel}_{\mu}\equiv \hat{\mathcal L}^{\rho\nu} J_{\rho\nu}\,\frac{\bar{n}_{\mu}}{2},\qquad
J_{\mu}^{\perp}\equiv \hat{\mathcal V}_{\mu}^{\ \rho\nu} J_{\rho\nu}=g_{\perp\mu\rho}\,\hat e_{\nu}\,J^{\rho\nu},
\end{equation}
where the auxiliary factor $\bar n_\mu/2$ is introduced solely to ensure that both projected currents carry a single free Lorentz index. Together with the vector and tensor weak currents, we construct the four vacuum-to-$B$-meson correlation functions:
\begin{equation}
\begin{aligned}
\Pi_{\mu\alpha}^{\parallel,\mathrm{V}}(n\cdot p,\bar{n}\cdot p)
&= \sqrt{2}\int d^4x\, e^{ip\cdot x}
\langle 0| T\{ J^{\parallel}_{\mu}(x),\, \bar{q}(0)\gamma_{\alpha}(1-\gamma_5)b(0) \} |B(p_B)\rangle,\\
\Pi_{\mu\alpha}^{\parallel,\mathrm{T}}(n\cdot p,\bar{n}\cdot p)
&= \sqrt{2}\int d^4x\, e^{ip\cdot x}
\langle 0| T\{ J^{\parallel}_{\mu}(x),\, \bar{q}(0)\sigma_{\alpha\beta}q^{\beta}(1+\gamma_5)b(0) \} |B(p_B)\rangle,\\
\Pi_{\mu\alpha}^{\perp,\mathrm{V}}(n\cdot p,\bar{n}\cdot p)
&= \sqrt{2}\int d^4x\, e^{ip\cdot x}
\langle 0| T\{ J_{\mu}^{\perp}(x),\, \bar{q}(0)\gamma_{\alpha}(1-\gamma_5)b(0) \} |B(p_B)\rangle,\\
\Pi_{\mu\alpha}^{\perp,\mathrm{T}}(n\cdot p,\bar{n}\cdot p)
&= \sqrt{2}\int d^4x\, e^{ip\cdot x}
\langle 0| T\{ J_{\mu}^{\perp}(x),\, \bar{q}(0)\sigma_{\alpha\beta}q^{\beta}(1+\gamma_5)b(0) \} |B(p_B)\rangle.
\end{aligned}
\end{equation}
For the tensor weak current, we choose the chiral structure $(1+\gamma_5)$ so that the light-quark field is left-handed in both weak currents. For $B^-$ ($\bar B^0$), the light-quark flavor in the weak current is $q=u$ ($q=d$), so only the corresponding flavor component of Eq.~\eqref{eq:f2-current} contributes to the connected contractions. The prefactor $\sqrt{2}$ cancels the flavor normalization factor $1/\sqrt{2}$, allowing us to perform all subsequent quark-level calculations with the corresponding single-flavor current $\frac{1}{2}[\bar q\gamma_\mu i\overset{\leftrightarrow}{D}_\nu q+\bar q\gamma_\nu i\overset{\leftrightarrow}{D}_\mu q]$ without an additional flavor factor.
%
 To derive the sum rules, these correlation functions are evaluated at both the hadronic and quark levels. At the hadronic level, we isolate the pole contribution of the lowest-lying tensor meson $f_2(1270)$, while the contributions from higher resonances and continuum states are described by a hadronic spectral density. The latter contributions are approximated by the perturbative spectral density above the threshold $s_0$, according to quark-hadron duality. Schematically, the hadronic representation of these correlation functions can be written as
\begin{equation}
\Pi_{\mu\nu\alpha}(p^2)=-i\sqrt{2}\,\frac{\langle 0|J_{\mu\nu}|f_2\rangle\langle f_2|J_{\alpha}^{\rm EW}|\bar{B}\rangle}{m_{f_2}^2-p^2-i0}
+\frac{1}{2\pi i}\int_{s_0}^{\infty}ds\frac{{\rm Disc}_s\,\Pi_{\mu\nu\alpha}^{\rm pert}(s)}{s-p^2-i0},
\label{eq:hadronic-dispersion}
\end{equation}
 The factor $-i\sqrt{2}$ in the pole term follows from our definition of the correlation functions with a prefactor $\sqrt{2}$ instead of the conventional $i$. Here ${\rm Disc}_s\,\Pi(s)\equiv\Pi(s+i0)-\Pi(s-i0)$ denotes the discontinuity across the physical cut. We use this discontinuity instead of taking the imaginary part to avoid potential confusion arising from the overall phases of the correlation functions. Further, $s_0$ denotes the effective continuum threshold introduced through the quark-hadron duality approximation, under which the hadronic contributions from higher resonances and continuum states, starting from the physical threshold $s_h^0$, are replaced by the perturbatively calculable spectral density of the quark-level correlation function above $s_0$ \cite{Colangelo:2000dp}. At the quark level, the correlation functions are computed through the light-cone OPE and expressed in terms of the $B$-meson LCDAs up to twist three~\cite{Wang:2015vgv}.

By matching the two representations and performing the Borel transformation to suppress the continuum contribution, we finally extract the desired LCSRs for the $B \to T$ transition form factors $V(q^2)$, $A_0(q^2)$, $A_1(q^2)$, $A_2(q^2)$, $T_1(q^2)$, $T_2(q^2)$, and $T_3(q^2)$ from the corresponding Lorentz structures.
\subsection{\texorpdfstring{The LCSR for $B\to f_2(1270)$ form factors at tree level}{The LCSR for B to f2(1270) form factors at tree level}}
\label{sec:tree-lcsr}
\begin{figure}[thpb]
    \centering
    \includegraphics[width=0.5\textwidth]{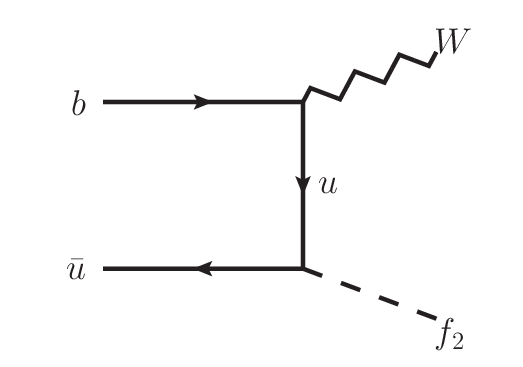}
    \caption{ Feynman diagrams for the partonic correlation function relevant to the $B\to f_2(1270)$ transition at tree level. The vertex associated with the $f_2(1270)$ state denotes the tensor-meson interpolating current, while that connected to the $W$ boson denotes the weak transition current.}
    \label{fig:tree-level-feynmandiagram}
\end{figure}
 We will work in the rest frame of the $ B $-meson, the four-momentum of the $B$-meson is indicated as $p_{B}\equiv m_{B}\,v$, where the four-velocity satisfies $ n \cdot v = \bar{n} \cdot v = 1 $ and the perpendicular component satisfies $ v_\perp = 0 $. In this kinematic setup, the power counting scheme of the relevant momentum projections are
\begin{equation}
    n\cdot p \simeq \frac{m_B^2+m_f^2-q^2}{m_B}=2E_f \sim \mathcal{O}(m_b), \quad \bar n \cdot p \simeq \mathcal{O}(\Lambda_{\mathrm{QCD}}) \, .
\end{equation}
We define the transverse antisymmetric tensor as
\begin{equation}
    \epsilon^{\mu\nu}_\perp
    =\frac{1}{2}\epsilon^{\mu\nu\alpha\beta}
    n_\alpha\bar n_\beta  .
\end{equation}
 The correlation function can be decomposed in terms of the following scalar functions
\begin{equation}
  \begin{aligned}
  \Pi^{\parallel,\mathrm{V}}_{\mu\alpha}(n\cdot p,\bar n\cdot p)
  &= \sqrt{2}\int d^4x\, e^{ip\cdot x}
     \langle 0|T\{J^{\parallel}_{\mu}(x),\,\bar q(0)\gamma_\alpha(1-\gamma_5)b(0)\}|B(p_B)\rangle \\
  &= \Pi^{\parallel,\mathrm{V}}(n\cdot p,\bar n\cdot p)\,\frac{\bar{n}_{\mu} n_\alpha}{2}
   + \widetilde\Pi^{\parallel,\mathrm{V}}(n\cdot p,\bar n\cdot p)\,\frac{\bar{n}_{\mu} \bar n_\alpha}{2}, \\
  \Pi^{\parallel,\mathrm{T}}_{\mu\alpha}(n\cdot p,\bar n\cdot p)
  &= \sqrt{2}\int d^4x\, e^{ip\cdot x}
     \langle 0|T\{J^{\parallel}_{\mu}(x),\,\bar q(0)\sigma_{\alpha\beta}q^\beta(1+\gamma_5)b(0)\}|B(p_B)\rangle \\
  &= \Pi^{\parallel,\mathrm{T}}(n\cdot p,\bar n\cdot p)\,\frac{\bar{n}_{\mu} n_\alpha}{2}
   + \widetilde\Pi^{\parallel,\mathrm{T}}(n\cdot p,\bar n\cdot p)\,\frac{\bar{n}_{\mu} \bar n_\alpha}{2}, \\
  \Pi^{\perp,\mathrm{V}}_{\mu\alpha}(n\cdot p,\bar n\cdot p)
  &= \sqrt{2}\int d^4x\, e^{ip\cdot x}
     \langle 0|T\{J^{\perp}_{\mu}(x),\,\bar q(0)\gamma_\alpha(1-\gamma_5)b(0)\}|B(p_B)\rangle \\
  &= \Pi^{\perp,\mathrm{V}}(n\cdot p,\bar n\cdot p)\,
     \big(g^{\perp}_{\alpha\mu}-i\,\epsilon^{\perp}_{\alpha\mu}\big), \\
  \Pi^{\perp,\mathrm{T}}_{\mu\alpha}(n\cdot p,\bar n\cdot p)
  &= \sqrt{2}\int d^4x\, e^{ip\cdot x}
     \langle 0|T\{J^{\perp}_{\mu}(x),\,\bar q(0)\sigma_{\alpha\beta}q^\beta(1+\gamma_5)b(0)\}|B(p_B)\rangle \\
  &= \Pi^{\perp,\mathrm{T}}(n\cdot p,\bar n\cdot p)
\big(g^{\perp}_{\alpha\mu}-i\,\epsilon^{\perp}_{\alpha\mu}\big) .
  \end{aligned}
  \label{decomposed correlator}
  \end{equation}
Since the light-quark field is left-handed in both weak currents, the two transverse correlation functions share the same chiral structure. For the tensor current, $q^\alpha\sigma_{\alpha\beta}q^\beta=0$ implies $n\cdot q\,\Pi^{\parallel,\mathrm{T}}+\bar n\cdot q\,\widetilde\Pi^{\parallel,\mathrm{T}}=0$, so that at leading power $\Pi^{\parallel,\mathrm{T}}_{\mu\alpha}$ is proportional to $m_B\,n_\alpha+(n\cdot p-m_B)\,\bar n_\alpha$. Since the hard-scattering kernel is independent of the soft dynamics, it can be extracted by replacing the physical $B$-meson state $|B(p_B)\rangle$ with a free two-particle partonic state $|b(p_B-k)\,\bar q(k)\rangle$, with $k\sim\mathcal{O}(\Lambda_{\rm QCD})$. In performing the matching, we introduce the three bilocal HQET soft operators defined as follows:
\begin{align}
    O_{1,\parallel}(\omega) &\equiv \int \frac{d\tau}{2\pi} e^{i\omega\tau} \bar{q}(\tau\, \bar{n})[\tau\,\bar{n},0]\slashed{n}(\gamma_5 - 1) h_v(0) \,, \nonumber\\
    O_{2,\parallel}(\omega) &\equiv \int \frac{d\tau}{2\pi} e^{i\omega\tau} \bar{q}(\tau\, \bar{n})[\tau\,\bar{n},0]\slashed{\bar{n}}(\gamma_5 - 1) h_v(0) \,, \nonumber \\
    O_{2,L}^{\mu\nu}(\omega)
    &\equiv-\int \frac{d\tau}{2\pi} e^{i\omega\tau}
    \bar q(\tau\bar n)[\tau\bar n,0]\slashed{\bar n}
    \gamma_\perp^\mu\gamma_\perp^\nu(1-\gamma^5)h_v(0)
    =P_{2,L}^{\mu\nu}(\omega)+E_{2,L}^{\mu\nu}(\omega).
\end{align}
Here the physical component is defined by
\begin{equation}
P_{2,L}^{\mu\nu}(\omega)
\equiv O_{2,\parallel}(\omega)
\left(g_\perp^{\mu\nu}+i\epsilon_\perp^{\mu\nu}\right).
\label{eq:physical-component-O2L}
\end{equation}
 And the light-like Wilson line appearing in these non-local operators is
\begin{equation}
[\tau\bar n,0]
=\mathcal P\exp\left[ig_s\int_0^\tau d\lambda\,
\bar n\cdot A(\lambda\bar n)\right],
\label{eq:Wilson_line}
\end{equation}
where $\mathcal P$ denotes path ordering. The structure
$E_{2,L}^{\mu\nu}$ is an evanescent operator,
which vanishes in four dimensions. At tree level, since no ultraviolet divergences are present, the evanescent operator contributes only at $\mathcal{O}(\epsilon)$ in $D=4-2\epsilon$ dimensions. We may therefore safely set $D=4$ and neglect its effects. The contributions of the evanescent operators in the one-loop matching will be examined explicitly below. The two independent
physical operators $O_{1,\parallel}$ and $O_{2,\parallel}$ define the
$B$-meson LCDAs through
\begin{align}
    \langle 0|O_{1,\parallel}(\omega)|B\rangle
    &=i\tilde f_B m_B\phi_B^-(\omega),
    &
    \langle 0|O_{2,\parallel}(\omega)|B\rangle
    &=i\tilde f_B m_B\phi_B^+(\omega).
    \label{eq:operator-lcda-identification}
\end{align}
Here $\tilde f_B(\mu)$ denotes the HQET decay constant, which is related to the QCD decay constant $f_B$ through the one-loop matching relation~\cite{Wang:2015vgv}
	\begin{equation}
		f_B=\tilde f_B(\mu)\left[1+\frac{\alpha_s(\mu)C_F}{4\pi}
		\left(3\ln\frac{m_b}{\mu}-2\right)\right]
		+\mathcal O(\alpha_s^2).
\end{equation}
For the matching calculation, we evaluate the full correlation function with on-shell partonic external states and match it onto the corresponding soft operators, whose tree-level matrix elements are denoted by $\langle O_{j,\parallel}(\omega)\rangle^{(0)}$. At tree level, the partonic correlation functions admit a factorized representation in terms of the hard-scattering kernels $T^{i}_{j}$ and the matrix elements of the soft operators,
\begin{align}
	\Pi^{(0),i}_{b\bar q}
	= \sum_{j=1}^{2} \int d\omega\,
	T^{i,(0)}_{j}(n\cdot p,\bar n\cdot p,\omega)
	\langle O_{j,\parallel}(\omega) \rangle^{(0)},
	\qquad
	i=\mathrm{V}\parallel,\mathrm{V}\perp,
	\mathrm{T}\parallel,\mathrm{T}\perp.
\end{align}

Since both spin-2 projection tensors are transverse to $p$, the momentum $P=p-2k$ entering the tree-level interpolating-current vertex $(\gamma_\rho P_\nu+\gamma_\nu P_\rho)/2$ can be replaced by $-2k$ after projection. Evaluating the diagram in Fig.~\ref{fig:tree-level-feynmandiagram} at leading-power, after reducing the Dirac structures, we obtain

\begin{align}
	\Pi^{(0),\parallel,\mathrm{V}}_{b\bar q,\mu\alpha}
	&=2i\,n\cdot p\int_0^\infty d\omega\,\omega
	\left[
	\langle O_{2,\parallel}(\omega)\rangle^{(0)}
	\frac{\bar n_\mu n_\alpha}{2}
	+\frac{\omega+\frac{D}{D-2}\bar n\cdot p}{\omega-\bar n\cdot p}
	\langle O_{1,\parallel}(\omega)\rangle^{(0)}
	\frac{\bar n_\mu\bar n_\alpha}{2}
	\right],\nonumber\\
	\Pi^{(0),\parallel,\mathrm{T}}_{b\bar q,\mu\alpha}
	&=n\cdot p\int_0^\infty d\omega\,\omega
	\left[
	\frac{\omega+\frac{D}{D-2}\bar n\cdot p}{\omega-\bar n\cdot p}
	\langle O_{1,\parallel}(\omega)\rangle^{(0)}
	-\langle O_{2,\parallel}(\omega)\rangle^{(0)}
	\right]\nonumber\\
	&\quad\times
	\left[m_B\frac{\bar n_\mu n_\alpha}{2}
	+(n\cdot p-m_B)\frac{\bar n_\mu\bar n_\alpha}{2}\right],
	\nonumber\\
	\Pi^{(0),\perp,\mathrm{V}}_{b\bar q,\mu\alpha}
	&=\frac{i\,n\cdot p}{2}\int_0^\infty
	\frac{d\omega\,\omega}{\omega-\bar n\cdot p}
	\langle O_{2,L}^{\mu\alpha}(\omega)\rangle^{(0)},
	\nonumber\\
	\Pi^{(0),\perp,\mathrm{T}}_{b\bar q,\mu\alpha}
	&=-\frac{m_B\,n\cdot p}{2}\int_0^\infty
	\frac{d\omega\,\omega}{\omega-\bar n\cdot p}
	\langle O_{2,L}^{\mu\alpha}(\omega)\rangle^{(0)}.
	\label{eq:tree-level-partonic-correlator}
\end{align}
The $D$-dependence of the tree-level kernels is retained for consistency with the subsequent one-loop matching and renormalization. In Eq.~\eqref{eq:tree-level-partonic-correlator}, the four-dimensional limit $D\to4$ can be safely taken. At tree level, the helicity-0 projection receives contributions from both $\langle O_{1,\parallel}\rangle$ and $\langle O_{2,\parallel}\rangle$, whereas the helicity-$\pm1$ projections are governed by $\langle O_{2,\parallel}\rangle$ alone.

Taking the external state to be the physical $B$-meson, the matrix elements of the soft operators are naturally parameterized in terms of the corresponding $B$-meson LCDAs according to \eqref{eq:operator-lcda-identification}, and the corresponding correlation functions become

	\begin{align}
		\Pi^{(0),\parallel,\mathrm{V}}_{\mu\alpha}
		&=-2\tilde f_B\,m_B\,n\cdot p
		\int_0^\infty d\omega\,\omega\left[
		\phi_B^+(\omega)\frac{\bar n_\mu n_\alpha}{2}
		+\frac{\omega+\frac{D}{D-2}\bar n\cdot p}{\omega-\bar n\cdot p}\,
		\phi_B^-(\omega)\frac{\bar n_\mu\bar n_\alpha}{2}\right],
		\nonumber\\
		\Pi^{(0),\parallel,\mathrm{T}}_{\mu\alpha}
		&=i\tilde f_B\,m_B\,n\cdot p
		\int_0^\infty d\omega\,\omega\left[
		\frac{\omega+\frac{D}{D-2}\bar n\cdot p}{\omega-\bar n\cdot p}\,
		\phi_B^-(\omega)-\phi_B^+(\omega)\right]
		\nonumber\\
		&\quad\times\left[m_B\frac{\bar n_\mu n_\alpha}{2}
		+(n\cdot p-m_B)\frac{\bar n_\mu\bar n_\alpha}{2}\right],
		\nonumber\\
		\Pi^{(0),\perp,\mathrm{V}}_{\mu\alpha}
		&=-\frac{1}{2}\tilde f_B\,m_B\,n\cdot p
		\int_0^\infty\frac{d\omega\,\omega}{\omega-\bar n\cdot p}\,
		\phi_B^+(\omega)
		\left(g^\perp_{\alpha\mu}-i\epsilon^\perp_{\alpha\mu}\right),
		\nonumber\\
		\Pi^{(0),\perp,\mathrm{T}}_{\mu\alpha}
		&=-\frac{i}{2}\tilde f_B\,m_B^2\,n\cdot p
		\int_0^\infty\frac{d\omega\,\omega}{\omega-\bar n\cdot p}\,
		\phi_B^+(\omega)
		\left(g^\perp_{\alpha\mu}-i\epsilon^\perp_{\alpha\mu}\right).
		\label{eq:tree-level-B-meson-correlator}
\end{align}
For convenience in organizing the subsequent one-loop contributions, the kernels multiplying $\phi_B^-$ in the longitudinal correlation functions and those entering the transverse correlation functions can be decomposed into a pole term and a polynomial in $\bar n\cdot p$:
\begin{equation}
    \frac{\omega\,(\omega+2\,\bar n\cdot p)}{\omega-\bar n\cdot p}
    =\omega+3\,\bar n\cdot p+\frac{3\,(\bar n\cdot p)^2}{\omega-\bar n\cdot p},
    \qquad
    \frac{\omega}{\omega-\bar n\cdot p}
    =1+\frac{\bar n\cdot p}{\omega-\bar n\cdot p},
    \label{eq:tree-kernel-decomposition}
\end{equation}
whereas the kernel of the $\phi_B^+$ terms of the longitudinal correlation functions is $\omega$ itself. The terms polynomial in $\bar n\cdot p$ are referred to as contact terms, since they arise from the cancellation of the hard-collinear propagator and are therefore local in coordinate space.

The coefficients of the contact terms are given by moments of the $B$-meson LCDAs, which become ultraviolet divergent owing to the radiatively generated large-$\omega$ tail~\cite{Lange:2003ff,Lee:2005gza}. Since these divergences affect only the coefficients of the polynomials in $\bar n\cdot p$, they leave the pole structure of the correlation functions unchanged. The contact terms thus enter the dispersion relations as subtraction terms, which are eliminated by the subsequent Borel transformation and hence do not contribute to the LCSRs. In contrast, the pole terms in Eq.~\eqref{eq:tree-kernel-decomposition} yield ultraviolet-convergent convolutions with the LCDAs and account for the entire tree-level discontinuity. At tree level, the longitudinal and transverse sum rules are therefore governed by $\phi_B^-$ and $\phi_B^+$, respectively.

To extract the $f_2(1270)$ pole residues in the hadronic representation, we replace $\bar n\cdot p$ in the projection tensors of Eq.~\eqref{eq:spin2-projectors} by its on-shell value $m_{f_2}^2/(n\cdot p)$ at fixed $n\cdot p$. All remaining terms polynomial in $\bar n\cdot p$ are eliminated by the Borel transformation. Using the form-factor definitions and the polarization sum in Eq.~\eqref{eq:polarsum}, we obtain the following polarization-summed hadronic matrix elements:
{
    \allowdisplaybreaks
    \begin{align}
        &\langle 0|J^\|_{\mu}n^\mu|f_2\rangle\langle f_2 | \bar{q} \gamma_\alpha(1-\gamma_5) b | B\rangle \nonumber\\
        &\quad= \frac{i}{2} f_{f_2} m_{f_2}^2 \Big(n\cdot p-\frac{m_{f_2}^2}{n\cdot p}\Big)^2 \bigg\{\bigg(\frac{n_\alpha}{m_B-n\cdot p}-\frac{\bar n_\alpha}{m_B-m_{f_2}^2/n\cdot p}\bigg) \nonumber\\
        &\qquad\times\bigg[\frac{(m_B+m_{f_2})(m_B^2-m_{f_2}^2-q^2)}{n\cdot p-m_{f_2}^2/n\cdot p}\,A_1-\frac{m_B^2\,(n\cdot p-m_{f_2}^2/n\cdot p)}{m_B+m_{f_2}}\,A_2\bigg] \nonumber\\
        &\qquad-2 m_B m_{f_2} A_0\bigg(\frac{n_\alpha}{m_B-n\cdot p}+\frac{\bar n_\alpha}{m_B-m_{f_2}^2/n\cdot p}\bigg)\bigg\},\nonumber\\
        &\langle 0|J^\perp_{\mu}|f_2\rangle\langle f_2 | \bar{q} \gamma_\alpha(1-\gamma_5) b | B\rangle \nonumber\\
        &\quad= -\frac{i}{2} f_{f_2} m_{f_2}^2 \Big(n\cdot p-\frac{m_{f_2}^2}{n\cdot p}\Big) \bigg[(m_B+m_{f_2})\,A_1 \, g^{\perp}_{\alpha\mu} - i\,\frac{m_B\,(n\cdot p-m_{f_2}^2/n\cdot p)}{m_B+m_{f_2}}\, V \, \epsilon^{\perp}_{\alpha\mu}\bigg] ,\nonumber\\
        &\langle 0|J^\|_{\mu}n^\mu|f_2\rangle\langle f_2 | \bar{q} \sigma_{\alpha\beta}q^\beta(1+\gamma_5)b| B\rangle \nonumber\\
        &\quad= -\frac{1}{2} f_{f_2} m_{f_2}^2 \Big(n\cdot p-\frac{m_{f_2}^2}{n\cdot p}\Big) \bigg[(m_B^2+3m_{f_2}^2-q^2)\,T_2-\frac{m_B^2\,(n\cdot p-m_{f_2}^2/n\cdot p)^2}{m_B^2-m_{f_2}^2}\,T_3\bigg] \nonumber\\
        &\qquad\times\Big[\Big(m_B-\frac{m_{f_2}^2}{n\cdot p}\Big) n_\alpha +(n\cdot p-m_B) \bar{n}_\alpha\Big],\nonumber\\
        &\langle 0|J^\perp_{\mu}|f_2\rangle\langle f_2 | \bar{q} \sigma_{\alpha\beta}q^\beta(1+\gamma_5)b| B\rangle \nonumber\\
        &\quad= \frac{1}{2} f_{f_2} m_{f_2}^2 \Big(n\cdot p-\frac{m_{f_2}^2}{n\cdot p}\Big) \Big[(m_B^2-m_{f_2}^2)\, T_2 \, g^\perp_{\alpha\mu}-i\, m_B\,\Big(n\cdot p-\frac{m_{f_2}^2}{n\cdot p}\Big)\, T_1 \, \epsilon^\perp_{\alpha\mu}\Big] .
        \label{eq:perpHadronTree}
    \end{align}
}
Here $n\cdot p$ is related to $q^2$ through $q^2=(m_B-n\cdot p)(m_B-m_{f_2}^2/n\cdot p)$. At $q^2=0$, where $n\cdot p=m_B$, the coefficient of $n_\alpha/(m_B-n\cdot p)$ in the first matrix element is proportional to $(m_B+m_{f_2})A_1-(m_B-m_{f_2})A_2-2m_{f_2}A_0$, so the apparent singularity in the $n_\alpha$ term is removed by the first relation in Eq.~\eqref{eq:kinematic-constraints}.

By matching the hadronic and quark-level representations, implementing quark--hadron duality and performing the Borel transformation $\bar n\cdot p\to\omega_M$, we obtain the following tree-level LCSRs:
{
    \allowdisplaybreaks
    \begin{align}
        V(q^2)&=\frac{\tilde{f}_B\, (m_B+m_{f_2})}{\sqrt{2}\,f_{f_2} m_{f_2}^2}\,\frac{(n\cdot p)^2}{(n\cdot p-m_{f_2}^2/n\cdot p)^2}\,e^{m_{f_2}^2/(n\cdot p \, \omega_M)}\int_0^{\omega_s} \mathrm{d}\omega^\prime\, \omega^\prime e^{-\omega^\prime/\omega_M} \phi_B^+(\omega^\prime)\, , \nonumber\\
        A_0(q^2)&= \frac{3 \tilde{f}_B\, (m_B-m_{f_2}^2/n\cdot p)}{\sqrt{2}\,f_{f_2} m_{f_2}^3}\,\frac{(n\cdot p)^2}{(n\cdot p-m_{f_2}^2/n\cdot p)^2}\,e^{m_{f_2}^2/(n\cdot p \, \omega_M)} \nonumber\\
        &\quad\times\int_0^{\omega_s} \mathrm{d}\omega^\prime\, \omega^{\prime\, 2} e^{-\omega^\prime/\omega_M} \phi_B^-(\omega^\prime)\, ,\nonumber\\
        A_1(q^2)&=\frac{\tilde{f}_B \, m_B\, n\cdot p}{\sqrt{2}\,f_{f_2} m_{f_2}^2\,(m_B+m_{f_2})}\,\frac{n\cdot p}{n\cdot p-m_{f_2}^2/n\cdot p}\, e^{m_{f_2}^2/(n\cdot p \, \omega_M)}\int_0^{\omega_s} \mathrm{d}\omega^\prime\, \omega^\prime e^{-\omega^\prime/\omega_M} \phi_B^+(\omega^\prime)\, ,\nonumber\\
        A_2(q^2)&=\frac{\tilde{f}_B\, (m_B+m_{f_2})}{\sqrt{2}\,f_{f_2} m_{f_2}^2 \, m_B}\,\frac{(n\cdot p)^2}{(n\cdot p-m_{f_2}^2/n\cdot p)^3}\, e^{m_{f_2}^2/(n\cdot p \, \omega_M)}\int_0^{\omega_s} \mathrm{d}\omega^\prime e^{-\omega^\prime/\omega_M} \nonumber\\
        &\quad\times\left[(m_B^2-m_{f_2}^2-q^2)\,\omega^\prime\phi_B^+(\omega^\prime)-6\,(m_B-m_{f_2}^2/n\cdot p)\,\omega^{\prime\, 2}\phi_B^-(\omega^\prime)\right] \, ,\nonumber\\
        T_1(q^2)&=\frac{\tilde{f}_B m_B}{\sqrt{2}\,f_{f_2} m_{f_2}^2}\,\frac{(n\cdot p)^2}{(n\cdot p-m_{f_2}^2/n\cdot p)^2}\, e^{m_{f_2}^2/(n\cdot p \, \omega_M)}\int_0^{\omega_s} \mathrm{d}\omega^\prime\, \omega^\prime e^{-\omega^\prime/\omega_M} \phi_B^+(\omega^\prime)\, ,\nonumber\\
        T_2(q^2)&=\frac{\tilde{f}_B \, m_B^2\, n\cdot p}{\sqrt{2}\,f_{f_2} m_{f_2}^2\,(m_B^2-m_{f_2}^2)}\,\frac{n\cdot p}{n\cdot p-m_{f_2}^2/n\cdot p}\, e^{m_{f_2}^2/(n\cdot p \, \omega_M)}\int_0^{\omega_s} \mathrm{d}\omega^\prime\, \omega^\prime e^{-\omega^\prime/\omega_M} \phi_B^+(\omega^\prime)\, ,\nonumber\\
        T_3(q^2)&=\frac{\tilde{f}_B}{\sqrt{2}\,f_{f_2} m_{f_2}^2}\,\frac{(n\cdot p)^2}{(n\cdot p-m_{f_2}^2/n\cdot p)^3}\, e^{m_{f_2}^2/(n\cdot p \, \omega_M)}\int_0^{\omega_s} \mathrm{d}\omega^\prime e^{-\omega^\prime/\omega_M} \nonumber\\
        &\quad\times\left[(m_B^2+3m_{f_2}^2-q^2)\,\omega^\prime\phi_B^+(\omega^\prime)-\frac{6\,(m_B^2-m_{f_2}^2)}{m_B}\,\omega^{\prime\, 2}\phi_B^-(\omega^\prime)\right] \, ,
    \end{align}
}
where $\omega_{s} \equiv \frac{s_0}{n \cdot p}$ and $\omega_M\equiv\frac{M^2}{n\cdot p}$. At tree level and leading power, the LCSRs satisfy
\begin{align}
    T_1&=\frac{m_B}{m_B+m_{f_2}}\,V, &
    A_1&=\frac{m_B\,(n\cdot p-m_{f_2}^2/n\cdot p)}{(m_B+m_{f_2})^2}\,V,
    \nonumber\\
    T_2&=\frac{m_B\,(n\cdot p-m_{f_2}^2/n\cdot p)}{m_B^2-m_{f_2}^2}\,T_1, &
    A_2&=\frac{(m_B^2-m_{f_2}^2-q^2)\,V-2m_{f_2}(m_B+m_{f_2})\,A_0}{m_B\,(n\cdot p-m_{f_2}^2/n\cdot p)} .
    \label{eq:tree-level-form-factor-relations}
\end{align}
In particular, these relations reproduce the kinematic constraints in Eq.~\eqref{eq:kinematic-constraints} at $q^2=0$.

\section{\texorpdfstring{Factorization of the correlation function at $\mathcal{O}(\alpha_s)$}{Factorization of the correlation function at O(alphas)}}
\label{sec:one-loop-calculation}
At leading power in the expansion of $\Lambda_{\rm QCD}/m_b$, the long-distance dynamics of the correlation function is encoded in the $B$-meson LCDAs, whereas the hard and hard-collinear fluctuations are described by perturbatively calculable hard and jet functions, respectively. The purpose of this section is to determine these short-distance functions at $\mathcal{O}(\alpha_s)$ by matching the partonic QCD correlation function onto its factorized representation in HQET. In this work, we restrict the one-loop matching to the two-particle sector of the $B$-meson LCDAs. Throughout the remainder of this section, calligraphic symbols $\mathcal C$ and $\mathcal J$ denote bare hard and jet functions, respectively, whereas ordinary symbols $C$ and $J$ denote their renormalized
counterparts. A diagram label in the superscript of $\mathcal C$ or $\mathcal J$ identifies
that diagram's contribution to the bare hard or jet function extracted by the method of regions. For illustrative purposes, we denote the partonic correlation function in the full theory and its factorized counterpart in HQET by $\Pi_{b\bar q}$ and $\Pi_{\mathrm{HQET}}$, respectively.

At the level of bare quantities, the factorized HQET correlation takes the form
\begin{equation}
    \Pi_{\mathrm{HQET}}
    = \mathcal C_j\cdot \mathcal J_j\otimes\langle O_j\rangle ,
\end{equation}
 where $\langle O_j\rangle$ denotes the partonic matrix element of the corresponding bilocal HQET soft operator, with the index $j$ labeling the associated Dirac structure. The symbol ``$\cdot$'' denotes multiplication that is local in the relevant light-cone momentum variable, whereas ``$\otimes$'' represents convolution over the corresponding light-cone momentum variables.

To one-loop accuracy, the perturbative expansions of the QCD and HQET
expressions are
\begin{align}
\Pi_{b\bar q}
&=
\left(A_j^{(0)}+A_j^{(1)}\right)
\otimes \langle O_j\rangle^{(0)},
\\
\Pi_{\mathrm{HQET}}
&=
\left(\mathcal C_j^{(0)}\cdot \mathcal J_j^{(0)}\right)
\otimes\langle O_j\rangle^{(0)}
\nonumber\\
&\quad {}+{}
\left(\mathcal C_j^{(0)}\cdot \mathcal J_j^{(0)}\right)
\otimes\langle O_j\rangle^{(1)}
\nonumber\\
&\quad {}+{}
\left(
\mathcal C_j^{(0)}\cdot \mathcal J_j^{(1)}
+\mathcal C_j^{(1)}\cdot \mathcal J_j^{(0)}
\right)
\otimes\langle O_j\rangle^{(0)},
\end{align}
Here $A_j^{(n)}$ denotes the coefficient multiplying
$\langle O_j\rangle^{(0)}$ at $\mathcal{O}(\alpha_s^n)$, while
$\mathcal C_j^{(n)}$ and $\mathcal J_j^{(n)}$ are the corresponding
perturbative contributions to the bare hard and jet functions.

\begin{figure}[thpb]
    \centering
    \subfigure[]{\includegraphics[width=0.24\textwidth]{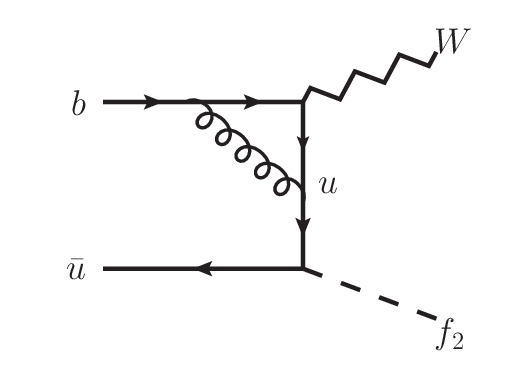}}
    \subfigure[]{\includegraphics[width=0.24\textwidth]{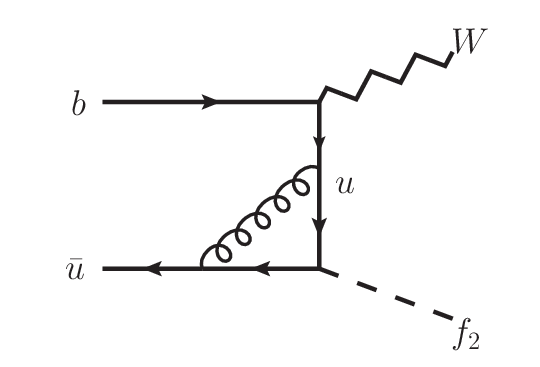}}
    \subfigure[]{\includegraphics[width=0.24\textwidth]{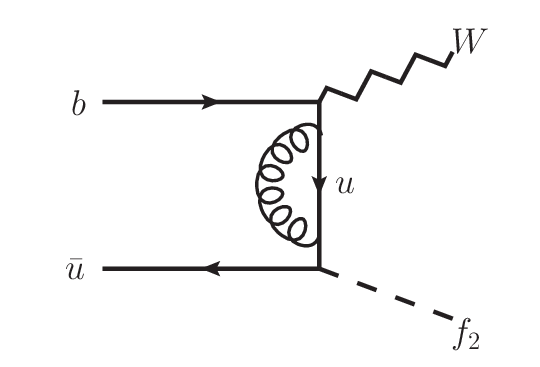}}
    \subfigure[]{\includegraphics[width=0.24\textwidth]{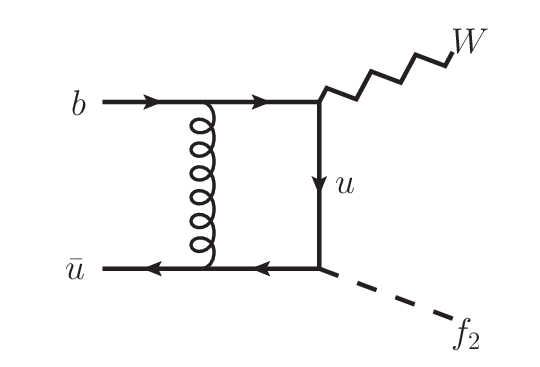}}
    \subfigure[]{\includegraphics[width=0.24\textwidth]{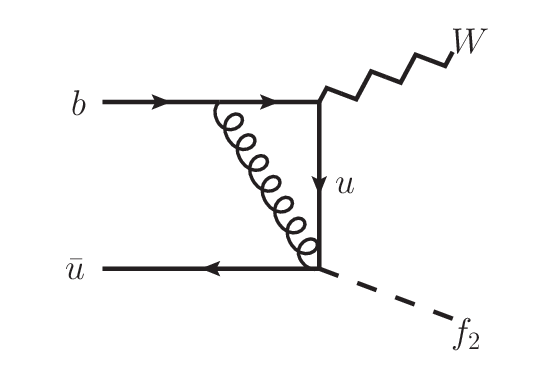}}
    \subfigure[]{\includegraphics[width=0.24\textwidth]{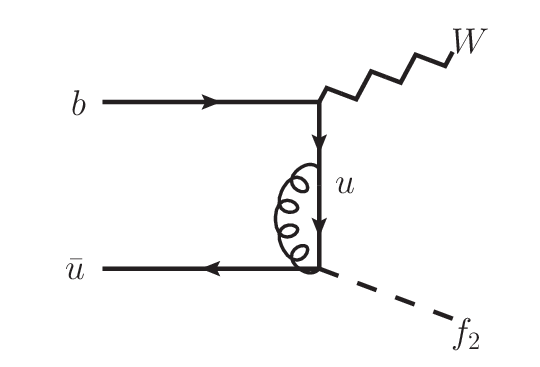}}
    \subfigure[]{\includegraphics[width=0.24\textwidth]{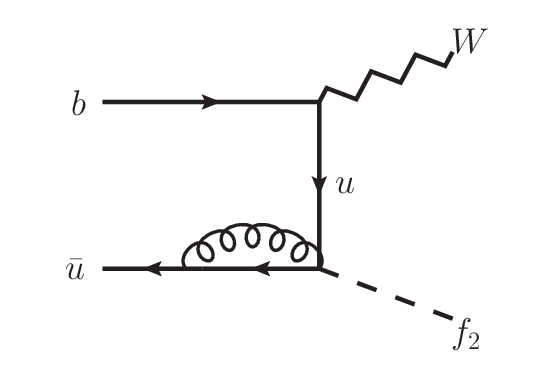}}
    \caption{One-loop QCD diagrams contributing to the correlation functions for the $B\to f_2(1270)$ transition.}
    \label{fig:loopfeynmandiagram}
\end{figure}

The hard and jet functions are insensitive to the long-distance dynamics associated with the external states and can therefore be extracted using suitable partonic external states. We choose an on-shell light-quark momentum, $k^2=0$, for which the self-energy corrections to the external light-quark line are scaleless in dimensional regularization. We then apply the method of regions to the QCD diagrams and decompose the one-loop coefficient into hard, hard-collinear, and soft contributions,
\begin{equation}
A_j^{(1)} = A_{h,j}^{(1)} + A_{hc,j}^{(1)} + A_{s,j}^{(1)}\, .
\end{equation}
In the soft region, the hard-collinear light-quark propagators reduce to eikonal propagators, which build up the light-like Wilson lines of the soft operators, and the $b$-quark propagators reduce to HQET propagators. For the on-shell matching kinematics, only diagrams~(a), (d) and (e) in Fig.~\ref{fig:loopfeynmandiagram} yield nonvanishing soft contributions at leading power. Diagrams~(a) and (e), together with part of diagram~(d) for the longitudinal projections, reproduce the gluon exchange between the Wilson line and the heavy quark, while diagram~(d) also accounts for the direct heavy-light exchange. These contributions collectively reproduce the infrared subtraction term, namely the convolution of the tree-level kernels with the one-loop corrections to the soft-operator matrix elements:
\begin{equation}
A_{s,j}^{(1)}\otimes\langle O_j\rangle^{(0)}
=A_j^{(0)}\otimes\langle O_j\rangle^{(1)}
=\left(\mathcal C_j^{(0)}\cdot\mathcal J_j^{(0)}\right)\otimes\langle O_j\rangle^{(1)},
\label{eq:infrared-subtraction}
\end{equation}
which confirms that the soft dynamics of the correlation functions is consistently encoded in the $B$-meson LCDAs at one loop. After canceling the soft contributions through infrared subtraction, we match the QCD and HQET expressions order by order in $\alpha_s$ and region by region, obtaining
\begin{align}
    A_j^{(0)}
    &=\mathcal C_j^{(0)}\cdot \mathcal J_j^{(0)}\, , \qquad
    A_{h,j}^{(1)}=\mathcal C_j^{(1)}\cdot \mathcal J_j^{(0)}\, , \qquad
    A_{hc,j}^{(1)}=\mathcal C_j^{(0)}\cdot \mathcal J_j^{(1)}\, .
    \label{eq:match_h_hc}
\end{align}
Thus, the hard region of the loop diagrams calculated in full QCD determines the one-loop bare hard function, whereas the
hard-collinear region determines the one-loop bare jet function. The
hard-scattering kernel consequently admits the refactorized representation
\begin{equation}
\Pi_{b\bar q}
=T\otimes\langle O\rangle
= \mathcal C\cdot \mathcal J\otimes \langle O\rangle\,.
\label{eq:refactorized-kernel}
\end{equation}
Both $\mathcal C$ and $\mathcal J$ are separately well defined in dimensional
regularization, and no additional analytic regulator is required. The bare hard and jet functions are extracted directly from the hard and hard-collinear regions, respectively. By explicitly evaluating the soft contributions, we reproduce the infrared subtraction term and thereby verify Eq.~\eqref{eq:infrared-subtraction}. The corresponding finite hard and jet functions are obtained through the ultraviolet renormalization of the weak and interpolating currents and the infrared subtraction of the renormalized matrix elements of the soft operators. The cancellation of the poles in $\epsilon$ relevant to the sum rules is explicitly verified in Sec.~\ref{sec:hard-scattering-kernel}, providing a further consistency check of Eq.~\eqref{eq:infrared-subtraction}.

For each one-loop diagram, we proceed as follows:
\begin{enumerate}
    \item identify the leading momentum regions of the scalar integrals;
    \item expand the Dirac propagators and determine the scaling of the loop integration measure according to the power counting of the momentum components in each region, counting the numerator together with the scalar integral, and retain only the leading-power contributions;
    \item evaluate the soft-region contribution, which is canceled by the infrared subtraction term in Eq.~\eqref{eq:infrared-subtraction} upon summing over all diagrams;

    \item perform the matching according to \eqref{eq:match_h_hc}, thereby extracting the one-loop bare hard and jet functions from the hard and hard-collinear contributions, respectively, normalized to the $D$-dimensional tree-level kernels specified below.
\end{enumerate}

At one loop, diagrams involving a closed quark loop at the isoscalar interpolating current vanish owing to the color factor $\mathrm{Tr}(T^a)=0$. After summing over all diagrams, the $\epsilon$ poles in the bare hard and jet functions are canceled by the ultraviolet renormalization of the relevant currents and the infrared subtraction involving the renormalized soft operators.

For a uniform presentation of the four cases, we introduce
\begin{equation}
    \chi\in\{\parallel,\perp\},\qquad X\in\{\mathrm{V},\mathrm{T}\},
\end{equation}
and define the Dirac structures associated with the interpolating and weak
currents by
\begin{equation}
\begin{aligned}
    \mathcal{I}_\mu^\parallel(P)
    &=\frac{\bar n_\mu}{2}\left[ \slashed{\hat{e}}\;\hat e\cdot P+\frac{4p^2}{D-2}\,\slashed P_\perp\right],
    &\qquad
    \mathcal{I}_\mu^\perp(P)
    &=\frac{1}{2}\left(\gamma_\mu^\perp\,\hat e\cdot P+ \slashed{\hat{e}}\,P^\perp_\mu\right),
    \\
    \mathcal{W}_\alpha^\mathrm{V}(q)
    &=\gamma_\alpha(1-\gamma_5),
    &
    \mathcal{W}_\alpha^\mathrm{T}(q)
    &=\sigma_{\alpha\beta}q^\beta(1+\gamma_5).
\end{aligned}
\label{eq:current-Dirac-structures}
\end{equation}
Here $P$ denotes the momentum combination entering the derivative vertex, with $P=p-2k$ at tree level. The structures $\mathcal I_\mu^\parallel$ and $\mathcal I_\mu^\perp$ are obtained by contracting the interpolating-current vertex $\frac{1}{2}(\gamma_\rho P_\nu+\gamma_\nu P_\rho)$ with $\hat{\mathcal L}^{\rho\nu}\bar n_\mu/2$ and $\hat{\mathcal V}_{\mu}^{\ \rho\nu}$, respectively. We have used $ \slashed{\hat{e}}\equiv\gamma_\rho\hat e^{\rho}=n\cdot p\,\slashed{\bar n}-\bar n\cdot p\,\slashed n$ and $\slashed P_\perp\equiv\gamma_\rho\, g_\perp^{\rho\nu}P_\nu$, with $\hat e$ and $p^2$ determined by the external momentum $p$. The labels $X$ and $\chi$ are not summed over. In our notation for the longitudinal correlation functions, $\mathcal C$, $\mathcal J$ and $\widetilde{\mathcal C}$, $\widetilde{\mathcal J}$ denote the coefficients of the $n_\alpha$ and $\bar n_\alpha$ structures, respectively. Since the two longitudinal tensor amplitudes $\Pi^{\parallel,\mathrm{T}}$ and $\widetilde\Pi^{\parallel,\mathrm{T}}$ are related through the Lorentz structure $m_B\,n_\alpha+(n\cdot p-m_B)\,\bar n_\alpha$, their normalized hard and jet functions coincide and are denoted by $\widetilde{\mathcal C}_{\parallel,T}$ and $\widetilde{\mathcal J}_{\parallel,T}$, respectively. The superscripts $(-)$ and $(+)$ refer to the contributions proportional to $\langle O_{1,\parallel}\rangle$ and $\langle O_{2,\parallel}\rangle$, i.e., to $\phi_B^-$ and $\phi_B^+$; for the transverse correlation functions, the superscript $(+)$ labels contributions proportional to $\langle O_{2,L}^{\mu\alpha}\rangle$.

As can be seen from Eq.~\eqref{eq:tree-level-partonic-correlator}, the spin-2 projections suppress the tree-level correlation functions relative to their unprojected counterparts, which scale as $\mathcal O(\lambda^{-2})$. The leading powers of the projected correlation functions are
\begin{equation}
	\Pi^{(0),\parallel,X}_{b\bar q,\mu\alpha}\sim\lambda^2,
	\qquad
	\Pi^{(0),\perp,X}_{b\bar q,\mu\alpha}\sim\lambda^0.
\end{equation}
Consequently, the power counting at one loop must be performed at the level of the complete integrands, including their Dirac numerators. As we demonstrate below, all nonvanishing one-loop contributions that are power enhanced relative to the corresponding tree-level correlation functions are contact terms and hence do not contribute to the LCSRs.

We first specify the factorization formulae in terms of bare hard and jet functions. In the subsequent subsections, we identify the contributions to these functions diagram by diagram:
	\begin{align}
		\Pi_{\rm bare}^{\parallel,\mathrm V}
		&=2i\,n\cdot p
		\bigg[
		\mathcal C^{(+)}_{\parallel,V}
		\int_0^\infty d\omega\,\omega\,
		\mathcal J^{(+)}_{\parallel,V}
		 \, \langle O_{2,\parallel}(\omega)\rangle
		\nonumber\\
		&\hspace{52pt}+\mathcal C^{(-)}_{\parallel,V}
		\int_0^\infty d\omega\,
		\frac{\omega(\omega+\frac{D}{D-2}\bar n\cdot p)}{\omega-\bar n\cdot p}\,
		 \, \langle O_{1,\parallel}(\omega)\rangle
		\bigg],\nonumber\\
		\widetilde\Pi_{\rm bare}^{\parallel,\mathrm V}
		&=2i\,n\cdot p
		\bigg[
		\widetilde{\mathcal C}^{(-)}_{\parallel,V}
		\int_0^\infty d\omega\,
		\frac{\omega(\omega+\frac{D}{D-2}\bar n\cdot p)}{\omega-\bar n\cdot p}\,
		\widetilde{\mathcal J}^{(-)}_{\parallel,V}
		 \, \langle O_{1,\parallel}(\omega)\rangle
		\nonumber\\
		&\hspace{52pt}+\widetilde{\mathcal C}^{(+)}_{\parallel,V}
		\int_0^\infty d\omega\,\omega\,
		 \, \langle O_{2,\parallel}(\omega)\rangle
		+\int_0^\infty d\omega\,\omega\,
		\widetilde{\mathcal J}^{(+)}_{\parallel,V}
		 \, \langle O_{2,\parallel}(\omega)\rangle
		\bigg],\nonumber\\
		\Pi_{\rm bare}^{\parallel,\mathrm T}
		=\frac{m_B\,\widetilde\Pi_{\rm bare}^{\parallel,\mathrm T}}{n\cdot p-m_B}
		&=m_B\,n\cdot p
		\bigg[
		\widetilde{\mathcal C}^{(-)}_{\parallel,T}
		\int_0^\infty d\omega\,
		\frac{\omega(\omega+\frac{D}{D-2}\bar n\cdot p)}{\omega-\bar n\cdot p}\,
		\widetilde{\mathcal J}^{(-)}_{\parallel,T}
		 \, \langle O_{1,\parallel}(\omega)\rangle
		\nonumber\\
		&\hspace{60pt}-\widetilde{\mathcal C}^{(+)}_{\parallel,T}
		\int_0^\infty d\omega\,\omega\,
		\widetilde{\mathcal J}^{(+)}_{\parallel,T}
		 \, \langle O_{2,\parallel}(\omega)\rangle
		\bigg],\nonumber\\
		\Pi_{\mu\alpha,\rm bare}^{\perp,\mathrm V}
		&=\frac{i}{2}\,n\cdot p\,\mathcal C^{(+)}_{\perp,V}
		\int_0^\infty\frac{d\omega\,\omega}{\omega-\bar n\cdot p}\,
		\mathcal J^{(+)}_{\perp,V}
		 \, \langle O_{2,L,\mu\alpha}(\omega)\rangle,\nonumber\\
		\Pi_{\mu\alpha,\rm bare}^{\perp,\mathrm T}
		&=-\frac{1}{2}\,m_B\,n\cdot p\,\mathcal C^{(+)}_{\perp,T}
		\int_0^\infty\frac{d\omega\,\omega}{\omega-\bar n\cdot p}\,
		\mathcal J^{(+)}_{\perp,T}
		 \, \langle O_{2,L,\mu\alpha}(\omega)\rangle.
		\label{eq:bare-factorization-formulae}
	\end{align}
Here $\langle O(\omega)\rangle\equiv\langle 0|O(\omega)|B\rangle$ denotes the matrix element of the corresponding bare soft operator. Since $\mathcal C^{(-)}_{\parallel,V}$ starts at $\mathcal O(\alpha_s)$, the corresponding jet function $\mathcal J^{(-)}_{\parallel,V}$ can be set to its tree-level value of unity at the accuracy considered here and is therefore omitted.

The contribution proportional to $\langle O_{2,\parallel}(\omega)\rangle$ in $\widetilde\Pi_{\rm bare}^{\parallel,\mathrm V}$ involves the sum of $\widetilde{\mathcal C}^{(+)}_{\parallel,V}$ and $\widetilde{\mathcal J}^{(+)}_{\parallel,V}$, both starting at $\mathcal O(\alpha_s)$. Since we employ the method of regions without explicitly constructing the intermediate effective-theory operator basis, the decomposition into individual products of hard and jet functions is not uniquely determined by the one-loop calculation. Nevertheless, their sum constitutes the complete contribution at $\mathcal O(\alpha_s)$.
\subsection{Weak vertex correction}
\label{Weak vertex correction}
The QCD correction to the weak vertex is shown in
Fig.~\ref{fig:loopfeynmandiagram}(a). Its contribution to the partonic
correlation function at $\mathcal{O}(\alpha_s)$ is
\begin{align}
    \Pi^{\mathrm{a},\chi,X}_{b\bar{q},\mu\alpha}
    ={}&\frac{C_F g_s^2 \mu^{2\epsilon}}
    {n\cdot p\,\bigl[\bar n\cdot(p-k)\bigr]}
    \int\frac{\mathrm{d}^{D}l}{(2\pi)^D}
    \frac{1}
    {\bigl[(p-k+l)^2+i0\bigr]
     \!\!\bigl[(p_B-k+l)^2-m_b^2+i0\bigr]
     \!
     \bigl[l^2+i0\bigr]}
    \nonumber\\
    &\times u(k)\,
    \mathcal{I}_\mu^\chi(p-2k)
    (\slashed p-\slashed k)\gamma_\tau
    (\slashed p-\slashed k+\slashed l)
    \mathcal{W}_\alpha^X(q)
    (m_b\slashed v+\slashed l+m_b)
    \gamma^\tau b(v).
    \label{eq:weak_vertex_correction}
\end{align}
 We mention that all loop calculations are performed in dimensional regularization with $D=4-2\epsilon$. The scalar integral associated with this diagram is
\begin{equation}
    I_1 = \int \frac{\mathrm{d}^D l}{(2\pi)^D} \frac{1}{[(p-k+l)^2+i0] [(p_B-k+l)^2-m_b^2+i0] [l^2+i0]} \, .
    \label{3.8}
\end{equation}
The hard, hard-collinear, and soft regions of $I_1$ all scale as $\lambda^0$. As discussed above, the infrared subtraction cancels the soft region together with those of Figs.~\ref{fig:loopfeynmandiagram}(d) and (e), so that Fig.~\ref{fig:loopfeynmandiagram}(a) contributes through its hard and hard-collinear regions. To extract the hard function, we take the loop momentum to scale as a hard mode and factor out the tree-level jet function and partonic operator matrix element from the leading-power result of the hard-region integral. It is convenient to introduce
\begin{equation}
    r \equiv \frac{n\cdot p}{m_b}, \qquad
    \bar r \equiv 1-r.
    \label{eq:rrbar}
\end{equation}
Matching the leading-power hard-region contribution of diagram~(a) onto the factorization formulae in Eq.~\eqref{eq:bare-factorization-formulae}, we obtain the following contributions to the bare hard functions:
{
\allowdisplaybreaks
\begin{align}
\widetilde{\mathcal{C}}^{a,(-)}_{\parallel,V} ={}&
    - \frac{\alpha_s C_F}{4\pi} \Bigg[
        \frac{1}{\epsilon^2}
        +\frac{1}{\epsilon}\left(2\ln\frac{\mu}{n\cdot p}+1\right)
        +2\ln^2\frac{\mu}{n\cdot p}
        +2\ln\frac{\mu}{m_b}
        -\ln^2 r
        \nonumber\\
        &\hspace{50pt}
        -2\mathrm{Li}_2\left(-\frac{\bar r}{r}\right)
        +\frac{2-r}{r-1}\ln r
        +\frac{\pi^2}{12}+3
    \Bigg] ,
\nonumber\\[0.4em]
\mathcal{C}^{a,(-)}_{\parallel,V} ={}& \frac{\alpha_s C_F}{4\pi}\, \frac{1}{\bar{r}} \left[
        1
        +\frac{r}{\bar{r}}\ln{r}
    \right] ,
\nonumber\\[0.4em]
\mathcal{C}^{a,(+)}_{\parallel,V} ={}& \frac{\alpha_s C_F}{4\pi}\left[
        \frac{1}{\epsilon}
        +2\ln\frac{\mu}{m_b}
        +\frac{2-r}{r-1}\ln r
        +1
    \right] ,
\nonumber\\[0.4em]
\widetilde{\mathcal{C}}^{a,(+)}_{\parallel,V} ={}& \frac{\alpha_s C_F}{4\pi}\left[
        r\left(\frac{1}{\epsilon}+2\ln\frac{\mu}{n\cdot p}+\ln r+1\right)
        +1
    \right] ,
\nonumber\\[0.4em]
\widetilde{\mathcal{C}}^{a,(-)}_{\parallel,T} ={}& -\frac{\alpha_s C_F}{4\pi} \Bigg[
        \frac{1}{\epsilon^2}
        +\frac{1}{\epsilon}\left(2\ln\frac{\mu}{n\cdot p}+2\right)
        +2\ln^2\frac{\mu}{n\cdot p}
        +4\ln\frac{\mu}{m_b}
        -\ln^2 r
        \nonumber\\
        &\hspace{50pt}
        -2\mathrm{Li}_2\left(-\frac{\bar r}{r}\right)
        +\frac{2-4r}{r-1}\ln r
        +\frac{\pi^2}{12}+4
    \Bigg] ,
\nonumber\\[0.4em]
\widetilde{\mathcal{C}}^{a,(+)}_{\parallel,T} ={}& -\frac{\alpha_s C_F}{4\pi}\,2\ln r ,
\nonumber\\[0.4em]
\mathcal{C}^{a,(+)}_{\perp,V} ={}& -\frac{\alpha_s C_F}{4\pi} \Bigg[
        \frac{1}{\epsilon^2}
        +\frac{1}{\epsilon}\left(2\ln\frac{\mu}{n\cdot p}+1\right)
        +2\ln^2\frac{\mu}{n\cdot p}
        +2\ln\frac{\mu}{m_b}
        -\ln^2 r
        \nonumber\\
        &\hspace{50pt}
        -2\mathrm{Li}_2\left(-\frac{\bar r}{r}\right)
        +\frac{2-3r}{r-1}\ln r
        +\frac{\pi^2}{12}+4
    \Bigg] ,
\nonumber\\[0.4em]
\mathcal{C}^{a,(+)}_{\perp,T} ={}& -\frac{\alpha_s C_F}{4\pi} \Bigg[
        \frac{1}{\epsilon^2}
        +\frac{1}{\epsilon}\left(2\ln\frac{\mu}{n\cdot p}+2\right)
        +2\ln^2\frac{\mu}{n\cdot p}
        +4\ln\frac{\mu}{m_b}
        -\ln^2 r
        \nonumber\\
        &\hspace{50pt}
        -2\mathrm{Li}_2\left(-\frac{\bar r}{r}\right)
        -2\ln r
        +\frac{\pi^2}{12}+4
    \Bigg] .
\label{eq:diagram-a-bare-hard}
\end{align}
}

To extract the contributions to the bare jet functions, we match the leading-power hard-collinear result onto Eq.~\eqref{eq:bare-factorization-formulae}. For convenience, we introduce
\begin{equation}
    \hat{\mu}_{hc}^2
    \equiv\frac{\mu^2}{n\cdot p\,(\omega-\bar n\cdot p)}\, ,\qquad
    \eta\equiv-\frac{\omega}{\bar n\cdot p}\, .
    \label{eq:hc-variables}
\end{equation}
The hard-collinear contribution from diagram~(a) yields identical corrections to $\widetilde{\mathcal J}^{(-)}_{\parallel,X}$ and $\mathcal J^{(+)}_{\perp,X}$ for both weak currents. An additional contribution arises from the $\langle O_{2,\parallel}\rangle$ term in the $\bar n_\alpha$ structure of the longitudinal vector correlation function. We obtain
\begin{align}
\widetilde{\mathcal J}_{\parallel,V}^{a,(-)}
={}&\widetilde{\mathcal J}_{\parallel,T}^{a,(-)}
=\mathcal J_{\perp,V}^{a,(+)}
=\mathcal J_{\perp,T}^{a,(+)}
\nonumber\\
={}&\frac{\alpha_s C_F}{4\pi}\left[
        \frac{2}{\epsilon^2}
        +\frac{2}{\epsilon}\left(1+\ln{\hat{\mu}_{hc}^2}\right)
        +\ln^2{\hat{\mu}_{hc}^2}
        +2\ln{\hat{\mu}_{hc}^2}
        -\frac{\pi^2}{6}+4
    \right],
\nonumber\\[0.4em]
\widetilde{\mathcal J}_{\parallel,V}^{a,(+)}
={}&-\frac{\alpha_s C_F}{4\pi}\,r\left[
        \frac{1}{\epsilon}+\ln{\hat{\mu}_{hc}^2}+1
    \right].
\label{eq:diagram-a-bare-jet}
\end{align}
\subsection{Interpolating current vertex correction}
\label{Interpolating current vertex correction}
The $\mathcal{O}(\alpha_s)$ contribution from the interpolating current vertex correction, corresponding to Fig.~\ref{fig:loopfeynmandiagram}(b), is obtained by the same procedure and reads
\begin{align}
    \Pi^{\mathrm{b},\chi,X}_{\mu\alpha}
    ={}&-\frac{g_s^2 C_F \mu^{2\epsilon}}
    {n\cdot p\,\bigl[\bar n\cdot(p-k)\bigr]}
    \int\frac{\mathrm{d}^{D}l}{(2\pi)^D}
    \frac{1}
    {\bigl[(l+k)^2+i0\bigr]
     \bigl[(p-k-l)^2+i0\bigr]
     \bigl[l^2+i0\bigr]}
    \nonumber\\
    &\times u(k)\gamma_\tau(\slashed l+\slashed k)\,
    \mathcal{I}_\mu^\chi(p-2k-2l)
    (\slashed p-\slashed k-\slashed l)\gamma^\tau
    (\slashed p-\slashed k)
    \mathcal{W}_\alpha^X(q)b(v).
\end{align}
Using the power-counting rules introduced earlier, we find that the scalar integral
\begin{equation}
    I_2=\int{\frac{\mathrm{d}^{D}l}{(2\pi)^D}} \frac{1}{[(l+k)^2+i0] [(p-k-l)^2+i0] [l^2+i0]},
\end{equation}
scales in each region as
\begin{equation}
I_2^{h} \sim \lambda^0, \quad I_2^{hc}\sim \lambda^{-2}, \quad I_2^{s} \sim \lambda^{-2}.
\end{equation}
Compared with the tree-level scaling, $I_2$ is power enhanced in both the hard-collinear and soft regions. However, the hard and soft contributions are
scaleless in dimensional regularization and therefore vanish. In the hard-collinear region, the nonvanishing numerator at leading power supplies a compensating $\lambda^2$ suppression, leaving a contribution of the same power as the tree-level result. Following a matching procedure similar to that for Fig.~\ref{fig:loopfeynmandiagram}(a), Fig.~\ref{fig:loopfeynmandiagram}(b) yields the following result:
\begin{align}
\widetilde{\mathcal J}_{\parallel,V}^{b,(-)}
=\widetilde{\mathcal J}_{\parallel,T}^{b,(-)}
={}&\frac{\alpha_s C_F}{4\pi}\Bigg[
    \left(\frac{1}{3}+\frac{3}{\eta}+\frac{6\ln(1+\eta)}{\eta^2(\eta-2)}\right)
    \left(\frac{1}{\epsilon}+\ln{\hat{\mu}_{hc}^2}\right)
    \nonumber\\
    &\hspace{30pt}
    +\frac{(\eta^2+18\eta-34)\ln(1+\eta)}{\eta^2(\eta-2)^2}
    +\frac{3\ln^2(1+\eta)}{\eta^2(\eta-2)}
    +\frac{2\eta^2+59\eta-153}{9\eta(\eta-2)}
\Bigg],
\nonumber\\[0.4em]
\mathcal J_{\parallel,V}^{b,(+)}
=\widetilde{\mathcal J}_{\parallel,T}^{b,(+)}
={}&\frac{\alpha_s C_F}{4\pi}\left[
    \frac{1}{3}\left(\frac{1}{\epsilon}+\ln{\hat{\mu}_{hc}^2}\right)
    +\frac{2}{9}-\frac{1}{\eta}+\frac{\ln(1+\eta)}{\eta^2}
\right],
\nonumber\\[0.4em]
\mathcal J_{\perp,V}^{b,(+)}
=\mathcal J_{\perp,T}^{b,(+)}
={}&-\frac{\alpha_s C_F}{4\pi}\Bigg[
    2\left(\frac{1}{3}-\frac{1}{\eta}+\frac{\ln(1+\eta)}{\eta^2}\right)
    \left(\frac{1}{\epsilon}+\ln{\hat{\mu}_{hc}^2}\right)
    \nonumber\\
    &\hspace{47pt}
    +\frac{\ln^2(1+\eta)}{\eta^2}
    +\frac{17\ln(1+\eta)}{3\eta^2}
    -\frac{17}{3\eta}
    +\frac{19}{9}
\Bigg].
\label{eq:diagram-b-bare-jets}
\end{align}
Although the longitudinal $\langle O_{2,\parallel}\rangle$ terms are purely polynomial in $\bar n\cdot p$ at tree level, the logarithms in $\mathcal J_{\parallel,V}^{b,(+)}$ and $\widetilde{\mathcal J}_{\parallel,T}^{b,(+)}$ generate nonvanishing discontinuities at one loop.

\subsection{Wave function renormalization}
The self energy correction to the intermediate quark propagator, corresponding to Fig.~\ref{fig:loopfeynmandiagram}(c), yields the following contribution to the correlation function:
\begin{align}
    \Pi^{\mathrm{c},\chi,X}_{\mu\alpha}
    ={}&\frac{g_s^2 C_F \mu^{2\epsilon}}
    {(n\cdot p)^2\bigl[\bar n\cdot(p-k)\bigr]^2}
    \int\frac{\mathrm{d}^{D}l}{(2\pi)^D}
    \frac{1}
    {\bigl[(p-k+l)^2+i0\bigr]\bigl[l^2+i0\bigr]}
    \nonumber\\
    &\times u(k)\,
    \mathcal{I}_\mu^\chi(p-2k)
    (\slashed p-\slashed k)\gamma_\tau
    (\slashed p-\slashed k+\slashed l)\gamma^\tau
    (\slashed p-\slashed k)
    \mathcal{W}_\alpha^X(q)b(v).
    \label{diagram c: expression}
\end{align}

At leading power, the loop correction preserves the tree-level Dirac structures and yields identical corrections to the bare jet functions for both projections and both weak currents:
\begin{align}
\widetilde{\mathcal J}_{\parallel,V}^{c,(-)}
={}&\widetilde{\mathcal J}_{\parallel,T}^{c,(-)}
=\mathcal J_{\parallel,V}^{c,(+)}
=\widetilde{\mathcal J}_{\parallel,T}^{c,(+)}
=\mathcal J_{\perp,V}^{c,(+)}
=\mathcal J_{\perp,T}^{c,(+)}
=-\frac{\alpha_s C_F}{4\pi}\left[
    \frac{1}{\epsilon}+\ln{\hat{\mu}_{hc}^2}+1
\right].
\label{eq:diagram-c-bare-jet}
\end{align}
The hard and soft region contributions of diagram~(c) in Fig.~\ref{fig:loopfeynmandiagram} are scaleless and therefore vanish in dimensional regularization.

For the $b$-quark field, the on-shell wave function renormalization constant in full QCD yields
\begin{align}
    \Pi_{\mu\alpha, bwf}^{(1),\chi,X} &= -\frac{\alpha_s C_F}{8\pi}\,
    \bigg[ \frac{3}{\epsilon} + 3\ln\frac{\mu^2}{m_b^2} + 4 \bigg]\, \Pi_{\mu\alpha}^{(0),\chi,X} ,
\label{b-quark wf in QCD}
\end{align}
where $\Pi_{\mu\alpha}^{(0)}$ is the tree-level partonic correlator given in Eq.~\eqref{eq:tree-level-partonic-correlator}. The corresponding HQET self-energy integral is scaleless and vanishes in dimensional regularization. Consequently, the $b$-quark wave-function contribution entering the hard matching coefficient is
\begin{equation}
\Delta\Pi_{\mu\alpha,\mathrm{bwf}}^{(1),\chi,X}
=-\frac{\alpha_s C_F}{8\pi}\,
\left[\frac{3}{\epsilon}+3\ln\frac{\mu^2}{m_b^2}+4\right]
\Pi_{\mu\alpha}^{(0),\chi,X}.
\label{matching coefficient from b-quark wf}
\end{equation}

\subsection{Box diagram}
\label{sec:box-diagram}
An additional one-loop contribution arises from the box diagram in Fig.~\ref{fig:loopfeynmandiagram}(d), with the compact representation
\begin{align}
    \Pi^{\mathrm{d},\chi,X}_{\mu\alpha}
    ={}&C_F g_s^2 \mu^{2\epsilon}
    \int\frac{\mathrm{d}^{D}l}{(2\pi)^D}
    \frac{1}
    {\bigl[(l-k)^2+i0\bigr]
     \bigl[(p-k+l)^2+i0\bigr]}
    \nonumber\\
    &\times
    \frac{1}
    {
     \bigl[(m_bv+l)^2-m_b^2+i0\bigr]
     \bigl[l^2+i0\bigr]}
    u(k)\gamma_\tau(\slashed l-\slashed k)\,
    \mathcal{I}_\mu^\chi(p-2k+2l)
    \nonumber\\
    &\quad\times
    (\slashed p-\slashed k+\slashed l)
    \mathcal{W}_\alpha^X(q)(m_b\slashed v+\slashed l+m_b)\gamma^\tau b(v).
\end{align}
 The box diagram differs from the vertex corrections in Secs.~\ref{Weak vertex correction} and \ref{Interpolating current vertex correction} by containing four propagators and by the absence of the prefactor $1/[n\cdot p\,\bar n\cdot(p-k)]$, which modifies its power counting. The absence of this $\mathcal{O}(\lambda^{-2})$ prefactor requires the scalar integral itself to provide an additional $\lambda^{-2}$ enhancement in order to contribute at the same power as the tree-level result. The scalar box integral
\begin{equation}
    I_4 = \int{\frac{\mathrm{d}^{D}l}{(2\pi)^D}} \frac{1}{[(l-k)^2+i0] [(p-k+l)^2+i0] [(m_b v + l)^2-m_b^2+i0] [l^2+i0]} \, ,
\end{equation}
scales as
\begin{equation}
    I_4^{h} \sim \lambda^0, \qquad I_4^{hc} \sim \lambda^{-2}, \qquad I_4^{s} \sim \lambda^{-4}.
\end{equation}
Taking the Dirac numerators into account, the soft contribution is of the same power as the corresponding tree-level result, since $\slashed l-\slashed k\sim\lambda^2$ compensates the additional $\lambda^{-2}$ enhancement of $I_4^s$. The hard-collinear contribution survives at leading power only for the longitudinal projection. The hard-region contribution is polynomial in $\bar n\cdot p$ and therefore does not contribute to the LCSRs.

The infrared subtraction cancels the soft region together with those of Figs.~\ref{fig:loopfeynmandiagram}(a) and (e). For the sum rules, the box diagram therefore contributes only through its hard-collinear region, which yields the following contributions to the jet functions:
\begin{align}
\widetilde{\mathcal J}_{\parallel,V}^{d,(-)}
=\widetilde{\mathcal J}_{\parallel,T}^{d,(-)}
={}&\frac{\alpha_s C_F}{4\pi}\,
\frac{1+\eta}{\eta\,(\eta-2)}
\Bigg[
    \frac{4}{\epsilon^2}
    +\frac{4}{\epsilon}\ln{\hat{\mu}_{hc}^2}
    +2\ln^2{\hat{\mu}_{hc}^2}
    \nonumber\\
    &\hspace{1.4cm}
    +\left(12+\eta+\frac{4}{\eta-2}-\frac{6\ln(1+\eta)}{\eta}\right)
    \left(\frac{1}{\epsilon}+\ln{\hat{\mu}_{hc}^2}\right)
    \nonumber\\
    &\hspace{1.4cm}
    -\left(14+\frac{6}{\eta-2}\right)\frac{\ln(1+\eta)}{\eta}
    -\frac{3\ln^2(1+\eta)}{\eta}
    \nonumber\\
    &\hspace{1.4cm}
    +27+2\eta+\frac{18}{\eta-2}+\frac{4}{(\eta-2)^2}-\frac{\pi^2}{3}
\Bigg],
\nonumber\\[0.4em]
\widetilde{\mathcal J}_{\parallel,V}^{d,(+)}
={}&\frac{\alpha_s C_F}{4\pi}\,
r\left[
    \frac{1}{3}\left(\frac{1}{\epsilon}+\ln{\hat{\mu}_{hc}^2}\right)
    +\frac{2}{9}-\frac{1}{\eta}+\frac{\ln(1+\eta)}{\eta^2}
\right].
\label{eq:diagram-d-bare-jets}
\end{align}
In the hard-collinear region, the box diagram contributes neither to the transverse correlation functions nor to $\widetilde{\mathcal J}_{\parallel,T}^{(+)}$.

\subsection{Vertex emission diagram}
\label{sec:vertex-emission}

 Since the interpolating current contains a covariant derivative, a gluon can be emitted from this vertex, giving rise to the three additional diagrams shown in Fig.~\ref{fig:loopfeynmandiagram}(e), (f), and (g). The computational procedure is identical to that in the preceding subsection, with the only difference arising from the Feynman rule for the interpolating-current vertex. The contributions of the three diagrams are discussed in turn.\par
 For these diagrams, gluon emission from the interpolating current gives rise to the following Dirac-Lorentz structures at the vertex Feynman rules, obtained by contracting $\gamma_\rho g_{\nu\tau}+\gamma_\nu g_{\rho\tau}$ with $\hat{\mathcal L}^{\rho\nu}\bar n_\mu/2$ and $\hat{\mathcal V}_{\mu}^{\ \rho\nu}$, respectively:
\begin{equation}
\begin{aligned}
    \mathcal{E}_{\mu\tau}^\parallel
    &=\bar n_\mu\left[\slashed{\hat{e}}\;\hat e_\tau+\frac{4p^2}{D-2}\,\gamma^\perp_\tau\right],
    &\qquad
    \mathcal{E}_{\mu\tau}^\perp
    &=\gamma_\mu^\perp\,\hat e_\tau+\slashed{\hat{e}}\,g^\perp_{\mu\tau} .
\end{aligned}
\label{eq:interpolating-current-emission-structure}
\end{equation}
 In diagram (e), where the gluon radiated from the interpolating current vertex is attached to the $b$-quark line, we obtain
\begin{align}
    \Pi^{\mathrm{e},\chi,X}_{\mu\alpha}
    ={}&-C_F g_s^2\mu^{2\epsilon}
    \int\frac{\mathrm{d}^{D}l}{(2\pi)^D}
    \frac{1}
    {\bigl[(p-k+l)^2+i0\bigr]
     \bigl[(m_bv+l)^2-m_b^2+i0\bigr]
     \bigl[l^2+i0\bigr]}
    \nonumber\\
    &\times u(k)\,
    \mathcal{E}_{\mu\tau}^\chi
    (\slashed p-\slashed k+\slashed l)
    \mathcal{W}_\alpha^X(q)
    (m_b\slashed v+\slashed l+m_b)
    \gamma^\tau b(v) \, .
\end{align}
 The scalar integral
\begin{equation}
        I_5 =  \int{ \frac{\mathrm{d}^{D}l}{(2\pi)^D}}\frac{1}{[(p-k+l)^2+i0] [(m_b v + l)^2-m_b^2+i0] [l^2+i0]}
\end{equation}
has the same propagators as $I_1$ and scales in the hard, hard-collinear, and soft regions as
\begin{equation}
    I_5^h \sim \lambda^{0}, \quad I_5^{hc} \sim \lambda^{0}, \quad I_5^s \sim \lambda^{0}.
\end{equation}
At the level of the scalar integrals, diagram~(e) is suppressed by $\lambda^2$ relative to diagram~(a)$\,,$ owing to the absence of the prefactor $1/(p-k)^2$. This suppression is compensated by the numerator. Using $(m_b\slashed v+\slashed l+m_b)\gamma^\tau b(v)=2m_b v^\tau b(v)+\slashed l\gamma^\tau b(v)$, we find that contracting the emission vertex $\mathcal E^\chi_{\mu\tau}$ with the heavy-quark line introduces the factor $\hat e\cdot v\simeq n\cdot p$ instead of the power-suppressed factor $\hat e\cdot P=-2\,\hat e\cdot k$ appearing at tree level. Consequently, the hard-collinear and soft regions contribute at leading power, while, as in the box diagram, the hard-region contribution starts at $\mathcal O(\lambda^0)$.

The hard-collinear region contributes to the jet functions of all four correlation functions. Matching the hard-collinear contribution onto Eq.~\eqref{eq:bare-factorization-formulae}, we obtain
\begin{align}
\widetilde{\mathcal J}_{\parallel,V}^{e,(-)}
=\widetilde{\mathcal J}_{\parallel,T}^{e,(-)}
={}&\frac{\alpha_s C_F}{4\pi}\,
\frac{1+\eta}{\eta\,(\eta-2)}
\Bigg[
    -(\eta-1)\left(
    \frac{2}{\epsilon^2}
    +\frac{2}{\epsilon}\ln{\hat{\mu}_{hc}^2}
    +\ln^2{\hat{\mu}_{hc}^2}
    -\frac{\pi^2}{6}\right)
    \nonumber\\
    &\hspace{80pt}
    -\frac{2}{\eta-2}\left(\frac{1}{\epsilon}+\ln{\hat{\mu}_{hc}^2}\right)
    +2-\frac{2}{\eta-2}-\frac{2}{(\eta-2)^2}
\Bigg],
\nonumber\\[0.4em]
\mathcal J_{\parallel,V}^{e,(+)}
=\widetilde{\mathcal J}_{\parallel,T}^{e,(+)}
={}&\frac{\alpha_s C_F}{4\pi}\,\frac{2\,(1+\eta)}{\eta}\left(\frac{1}{\epsilon}+\ln{\hat{\mu}_{hc}^2}+2\right),
\nonumber\\[0.4em]
\widetilde{\mathcal J}_{\parallel,V}^{e,(+)}
={}&\frac{\alpha_s C_F}{4\pi}\,r\,\frac{2+\eta}{\eta}\left(\frac{1}{\epsilon}+\ln{\hat{\mu}_{hc}^2}+2\right),
\nonumber\\[0.4em]
\mathcal J_{\perp,V}^{e,(+)}
=\mathcal J_{\perp,T}^{e,(+)}
={}&-\frac{\alpha_s C_F}{4\pi}\,\frac{1+\eta}{\eta}\left[
        \frac{2}{\epsilon^2}
        +\frac{2}{\epsilon}\left(1+\ln{\hat{\mu}_{hc}^2}\right)
        +\ln^2{\hat{\mu}_{hc}^2}
        +2\ln{\hat{\mu}_{hc}^2}
        -\frac{\pi^2}{6}+4
    \right].
\label{eq:diagram-e-bare-jets}
\end{align}

The contribution from diagram~(e) is essential for obtaining the correct Sudakov double-pole structure of the bare jet functions, as will be discussed in Sec.~\ref{sec:hard-scattering-kernel}. As in the box diagram, the hard-region contribution is a contact term and therefore does not contribute to the LCSRs. Its soft contribution, together with those of diagrams~(a) and (d), is canceled by the infrared subtraction term.

For Fig.~\ref{fig:loopfeynmandiagram}(f), application of the Feynman rules gives
\begin{align}
    \Pi^{\mathrm{f},\chi,X}_{\mu\alpha}
    ={}&-\frac{C_Fg_s^2\mu^{2\epsilon}}{(p-k)^2}
    \int\frac{\mathrm{d}^{D}l}{(2\pi)^D}
    \frac{1}
    {\bigl[(p-k+l)^2+i0\bigr]\bigl[l^2+i0\bigr]}
    \nonumber\\
    &\times u(k)\,
    \mathcal{E}_{\mu\tau}^\chi
    (\slashed p-\slashed k+\slashed l)\gamma^\tau
    (\slashed p-\slashed k)
    \mathcal{W}_\alpha^X(q)b(v).
\end{align}
The coefficient $1/(p-k)^2$ behaves as $\lambda^{-2}$ in the power counting. And its scalar integral
\begin{equation}
        I_6=\int{\frac{\mathrm{d}^{D}l}{(2\pi)^D}}\frac{1}{[(p-k+l)^2+i0] [l^2+i0]},
\end{equation}
scales as
\begin{equation}
        I_6^{h} \sim \lambda^0, \quad I_6^{hc} \sim \lambda^0, \quad I_6^{s} \sim \lambda^2.
\end{equation}
The hard-collinear region contributes at the same power as the tree-level amplitude, while the soft region is power suppressed. In the hard region, the loop momentum is not suppressed, and this region would even be power enhanced relative to tree level. The hard integral, however, is scaleless and vanishes in dimensional regularization. As in diagram~(c), the remaining hard-collinear contribution yields identical corrections to the bare jet functions for both projections and both weak currents:
\begin{align}
\widetilde{\mathcal J}_{\parallel,V}^{f,(-)}
={}&\widetilde{\mathcal J}_{\parallel,T}^{f,(-)}
=\mathcal J_{\parallel,V}^{f,(+)}
=\widetilde{\mathcal J}_{\parallel,T}^{f,(+)}
=\mathcal J_{\perp,V}^{f,(+)}
=\mathcal J_{\perp,T}^{f,(+)}
=-\frac{\alpha_s C_F}{4\pi}\left[
    \frac{1}{\epsilon}+\ln{\hat{\mu}_{hc}^2}+2
\right].
\label{eq:diagram-f-bare-jet}
\end{align}
Finally, we consider Fig.~\ref{fig:loopfeynmandiagram}(g), in which the gluon emitted from the interpolating current vertex attaches to the light-quark line. Applying the Feynman rules, we obtain
\begin{align}
    \Pi^{\mathrm{g},\chi,X}_{\mu\alpha}
    ={}&\frac{C_Fg_s^2\mu^{2\epsilon}}{(p-k)^2}
    \int\frac{\mathrm{d}^{D}l}{(2\pi)^D}
    \frac{1}
    {\bigl[(k+l)^2+i0\bigr]\bigl[l^2+i0\bigr]}
    \nonumber\\
    &\times u(k)\gamma^\tau(\slashed k+\slashed l)\,
    \mathcal{E}_{\mu\tau}^\chi
    (\slashed p-\slashed k)
    \mathcal{W}_\alpha^X(q)b(v).
\end{align}
 The scalar integral
\begin{equation}
    I_7 = \int{ \frac{\mathrm{d}^{D}l}{(2\pi)^D}} \frac{1}{[(k+l)^2+i0] [l^2+i0]},
\end{equation}
scales as
\begin{equation}
    I_7^h \sim \lambda^0, \quad I_7^{hc} \sim \lambda^0, \quad I_7^s \sim \lambda^0 .
\end{equation}
 Thus, after taking into account the prefactor $1/(p-k)^2$, naive power counting suggests that all three regions contribute at leading power. However, the hard, hard-collinear, and soft contributions are all scaleless for the on-shell matching kinematics $k^2=0$ and therefore vanish in dimensional regularization. Consequently, Fig.~\ref{fig:loopfeynmandiagram}(g) gives no leading-power contribution.

\subsection{\texorpdfstring{The hard-scattering kernel at $\mathcal{O}(\alpha_s)$}{The hard-scattering kernel at O(αs)}}
\label{sec:hard-scattering-kernel}
The one-loop hard-scattering kernels of the correlation functions follow from the matching conditions in Eqs.~\eqref{eq:infrared-subtraction} and \eqref{eq:match_h_hc} by collecting the contributions of the individual diagrams. Suppressing the labels $\chi$ and $X$ and the Lorentz indices, we have
\begin{align}
T_j^{(1)}\otimes\langle O_j\rangle^{(0)}
={}&\Bigl[\Pi^{\mathrm a}+\Pi^{\mathrm b}+\Pi^{\mathrm c}+\Pi^{\mathrm d}+\Pi^{\mathrm e}+\Pi^{\mathrm f}+\Pi^{\mathrm g}+\Pi^{(1)}_{\mathrm{bwf}}\Bigr]
-T_j^{(0)}\otimes\langle O_j\rangle^{(1)}
\nonumber\\
={}&\Bigl[\Pi^{\mathrm a,h}+\Delta\Pi^{(1)}_{\mathrm{bwf}}\Bigr]
+\Bigl[\Pi^{\mathrm a,hc}+\Pi^{\mathrm b,hc}+\Pi^{\mathrm c,hc}+\Pi^{\mathrm d,hc}+\Pi^{\mathrm e,hc}+\Pi^{\mathrm f,hc}\Bigr]
\nonumber\\
&+\Bigl[\Pi^{\mathrm d,h}+\Pi^{\mathrm e,h}\Bigr],
\label{eq:one-loop-kernel-collection}
\end{align}
where $T_j=\mathcal C_j\cdot\mathcal J_j$, and the superscripts $h$ and $hc$ denote the hard and hard-collinear regions, respectively. The infrared subtraction term in the first equality cancels the soft contributions of diagrams~(a), (d) and (e), while the remaining omitted regions are either scaleless or power suppressed. In the second equality, the first two brackets determine the one-loop bare hard and jet functions entering Eq.~\eqref{eq:bare-factorization-formulae}, respectively, whereas the third bracket contains only contact terms that do not contribute to the LCSRs. After renormalization and taking the four-dimensional limit $D\to4$, we obtain the following factorization formulae:
\begin{align}
	\Pi^{\parallel,\mathrm V}
	&=-2\tilde f_B(\mu)\,m_B\,n\cdot p
	\bigg[
	C^{(+)}_{\parallel,V}
	\int_0^\infty d\omega\,\omega\,J^{(+)}_{\parallel,V}\,\phi_B^+(\omega,\mu)
	\nonumber\\
	&\hspace{102pt}+C^{(-)}_{\parallel,V}
	\int_0^\infty d\omega\,
	\frac{\omega(\omega+2\,\bar n\cdot p)}{\omega-\bar n\cdot p}\,
	\phi_B^-(\omega,\mu)
	\bigg],\nonumber\\
	\widetilde\Pi^{\parallel,\mathrm V}
	&=-2\tilde f_B(\mu)\,m_B\,n\cdot p
	\bigg[
	\widetilde C^{(-)}_{\parallel,V}
	\int_0^\infty d\omega\,
	\frac{\omega(\omega+2\,\bar n\cdot p)}{\omega-\bar n\cdot p}\,
	\widetilde J^{(-)}_{\parallel,V}\,\phi_B^-(\omega,\mu)
	\nonumber\\
	&\hspace{65pt}+\widetilde C^{(+)}_{\parallel,V}
	\int_0^\infty d\omega\,\omega\,\phi_B^+(\omega,\mu)
	+\int_0^\infty d\omega\,\omega\,
	\widetilde J^{(+)}_{\parallel,V}\,\phi_B^+(\omega,\mu)
	\bigg],\nonumber\\
	\Pi^{\parallel,\mathrm T}
	=\frac{m_B\,\widetilde\Pi^{\parallel,\mathrm T}}{n\cdot p-m_B}
	&=i\tilde f_B(\mu)\,m_B^2\,n\cdot p
	\bigg[
	\widetilde C^{(-)}_{\parallel,T}
	\int_0^\infty d\omega\,
	\frac{\omega(\omega+2\,\bar n\cdot p)}{\omega-\bar n\cdot p}\,
	\widetilde J^{(-)}_{\parallel,T}\,\phi_B^-(\omega,\mu)
	\nonumber\\
	&\hspace{92pt}-\widetilde C^{(+)}_{\parallel,T}
	\int_0^\infty d\omega\,\omega\,
	\widetilde J^{(+)}_{\parallel,T}\,\phi_B^+(\omega,\mu)
	\bigg],\nonumber\\
	\Pi^{\perp,\mathrm V}
	&=-\frac{1}{2}\tilde f_B(\mu)\,m_B\,n\cdot p\,C^{(+)}_{\perp,V}
	\int_0^\infty\frac{d\omega\,\omega}{\omega-\bar n\cdot p}\,
	J^{(+)}_{\perp,V}\,\phi_B^+(\omega,\mu),\nonumber\\
	\Pi^{\perp,\mathrm T}
	&=-\frac{i}{2}\tilde f_B(\mu)\,m_B^2\,n\cdot p\,C^{(+)}_{\perp,T}
	\int_0^\infty\frac{d\omega\,\omega}{\omega-\bar n\cdot p}\,
	J^{(+)}_{\perp,T}\,\phi_B^+(\omega,\mu).
	\label{eq:renormalized-factorization-formulae}
\end{align}
At tree level these expressions reduce to Eq.~\eqref{eq:tree-level-B-meson-correlator}. Here and below, the hard functions depend on $(n\cdot p,\mu)$, the jet functions depend on $\omega$ through the variables $\eta$ and $\hat\mu_{hc}^2$ of Eq.~\eqref{eq:hc-variables}, and the LCDAs on $(\omega,\mu)$. The renormalized hard functions $C$ and jet functions $J$ are given in Eqs.~\eqref{eq:hardFunctions} and \eqref{eq:jetFunctions}. They are obtained from the bare functions $\mathcal C$ and $\mathcal J$ by applying the renormalization factors associated with the hard matching, the interpolating and weak currents, and the soft operators.

We first quote the bare hard functions, using the variables $r$ and $\bar r$ introduced
in Eq.~\eqref{eq:rrbar}. According to the first bracket of Eq.~\eqref{eq:one-loop-kernel-collection}, they consist of the hard contributions of Fig.~\ref{fig:loopfeynmandiagram}(a) in Eq.~\eqref{eq:diagram-a-bare-hard} and of the $b$-quark wave-function contribution in Eq.~\eqref{matching coefficient from b-quark wf}. Keeping the $\epsilon$ poles explicit for the subsequent renormalization, we obtain
{
    \allowdisplaybreaks
\begin{align}
\widetilde{\mathcal C}^{(-)}_{\parallel,V}
={}&1-\frac{\alpha_s C_F}{4\pi}\Bigg[
    \frac{1}{\epsilon^2}
    +\frac{1}{\epsilon}\left(2\ln\frac{\mu}{n\cdot p}+\frac{5}{2}\right)
    +2\ln^2\frac{\mu}{n\cdot p}
    +5\ln\frac{\mu}{m_b}
    -\ln^2 r
    \nonumber\\
    &\hspace{5.5em}
    -2\mathrm{Li}_2\left(-\frac{\bar r}{r}\right)
    +\frac{2-r}{r-1}\ln r
    +\frac{\pi^2}{12}+5
\Bigg],
\nonumber\\[0.4em]
\mathcal C^{(-)}_{\parallel,V}
={}&\frac{\alpha_s C_F}{4\pi}\,\frac{1}{\bar r}\left[1+\frac{r}{\bar r}\ln r\right],
\nonumber\\[0.4em]
\mathcal C^{(+)}_{\parallel,V}
={}&1-\frac{\alpha_s C_F}{4\pi}\left[
    \frac{1}{2\epsilon}
    +\ln\frac{\mu}{m_b}
    -\frac{2-r}{r-1}\ln r
    +1
\right],
\nonumber\\[0.4em]
\widetilde{\mathcal C}^{(+)}_{\parallel,V}
={}&\frac{\alpha_s C_F}{4\pi}\left[
    r\left(\frac{1}{\epsilon}+2\ln\frac{\mu}{n\cdot p}+\ln r+1\right)+1
\right],
\nonumber\\[0.4em]
\widetilde{\mathcal C}^{(-)}_{\parallel,T}
={}&1-\frac{\alpha_s C_F}{4\pi}\Bigg[
    \frac{1}{\epsilon^2}
    +\frac{1}{\epsilon}\left(2\ln\frac{\mu}{n\cdot p}+\frac{7}{2}\right)
    +2\ln^2\frac{\mu}{n\cdot p}
    +7\ln\frac{\mu}{m_b}
    -\ln^2 r
    \nonumber\\
    &\hspace{5.5em}
    -2\mathrm{Li}_2\left(-\frac{\bar r}{r}\right)
    +\frac{2-4r}{r-1}\ln r
    +\frac{\pi^2}{12}+6
\Bigg],
\nonumber\\[0.4em]
\widetilde{\mathcal C}^{(+)}_{\parallel,T}
={}&1-\frac{\alpha_s C_F}{4\pi}\left[
    \frac{3}{2\epsilon}
    +3\ln\frac{\mu}{m_b}
    +2\ln r
    +2
\right],
\nonumber\\[0.4em]
\mathcal C^{(+)}_{\perp,V}
={}&1-\frac{\alpha_s C_F}{4\pi}\Bigg[
    \frac{1}{\epsilon^2}
    +\frac{1}{\epsilon}\left(2\ln\frac{\mu}{n\cdot p}+\frac{5}{2}\right)
    +2\ln^2\frac{\mu}{n\cdot p}
    +5\ln\frac{\mu}{m_b}
    -\ln^2 r
    \nonumber\\
    &\hspace{5.5em}
    -2\mathrm{Li}_2\left(-\frac{\bar r}{r}\right)
    +\frac{2-3r}{r-1}\ln r
    +\frac{\pi^2}{12}+6
\Bigg],
\nonumber\\[0.4em]
\mathcal C^{(+)}_{\perp,T}
={}&1-\frac{\alpha_s C_F}{4\pi}\Bigg[
    \frac{1}{\epsilon^2}
    +\frac{1}{\epsilon}\left(2\ln\frac{\mu}{n\cdot p}+\frac{7}{2}\right)
    +2\ln^2\frac{\mu}{n\cdot p}
    +7\ln\frac{\mu}{m_b}
    -\ln^2 r
    \nonumber\\
    &\hspace{5.5em}
    -2\mathrm{Li}_2\left(-\frac{\bar r}{r}\right)
    -2\ln r
    +\frac{\pi^2}{12}+6
\Bigg].
\label{eq:bare-hard-functions}
\end{align}
}

For a fixed weak current $X$, the coefficients $\widetilde{\mathcal C}^{(-)}_{\parallel,X}$ and $\mathcal C^{(+)}_{\perp,X}$ have identical pole terms; their difference is confined to the finite terms. The vector and tensor weak currents, on the other hand, differ in the finite terms and by a single pole, which is the ultraviolet pole of the QCD tensor current discussed in Sec.~\ref{Weak vertex correction}. The coefficients $\mathcal C^{(+)}_{\parallel,V}$, $\widetilde{\mathcal C}^{(+)}_{\parallel,V}$ and $\widetilde{\mathcal C}^{(+)}_{\parallel,T}$ associated with $\langle O_{2,\parallel}\rangle$ have no double poles. Their one-loop hard contributions to the correlation functions are independent of $\bar n\cdot p$ and hence do not contribute to the spectral densities.

The complete bare jet functions follow from the second bracket of Eq.~\eqref{eq:one-loop-kernel-collection} by summing the diagrammatic
contributions in Eqs.~\eqref{eq:diagram-a-bare-jet},
\eqref{eq:diagram-b-bare-jets}, \eqref{eq:diagram-c-bare-jet},
\eqref{eq:diagram-d-bare-jets}, \eqref{eq:diagram-e-bare-jets} and \eqref{eq:diagram-f-bare-jet}. The $\langle O_{1,\parallel}\rangle$ functions receive contributions from Figs.~\ref{fig:loopfeynmandiagram}(a)--(f) and the transverse functions from Figs.~\ref{fig:loopfeynmandiagram}(a), (b), (c), (e) and (f). The $\langle O_{2,\parallel}\rangle$ functions in the $n_\alpha$ structure of $\Pi^{\parallel,\mathrm V}$ and in $\Pi^{\parallel,\mathrm T}$ originate from Figs.~\ref{fig:loopfeynmandiagram}(b), (c), (e) and (f), and the one in the $\bar n_\alpha$ structure of $\Pi^{\parallel,\mathrm V}$ from Figs.~\ref{fig:loopfeynmandiagram}(a), (d) and (e). In terms of the variables in Eq.~\eqref{eq:hc-variables}, this gives
{
    \allowdisplaybreaks
\begin{align}
\widetilde{\mathcal J}^{(-)}_{\parallel,V}
=\widetilde{\mathcal J}^{(-)}_{\parallel,T}
={}&1+\frac{\alpha_s C_F}{4\pi}\Bigg\{
    \frac{3}{\eta\,(\eta-2)}
    \left[
        \frac{2}{\epsilon^2}
        +\frac{2}{\epsilon}\ln\hat\mu_{hc}^2
        +\ln^2\hat\mu_{hc}^2
        -\frac{\pi^2}{6}
    \right]
    \nonumber\\
    &
    +\left[
        \frac{2\,(2\eta^3+19\eta^2-34\eta-15)}{3\eta\,(\eta-2)^2}
        \! -\! \frac{6\ln(1+\eta)}{\eta\,(\eta-2)}
    \right]\!
    \left(\frac{1}{\epsilon}+\ln\hat\mu_{hc}^2\right)
    \!-\! \frac{3\ln^2(1+\eta)}{\eta\,(\eta-2)}
    \nonumber\\
    &
    -\frac{(13\eta^2-26\eta+12)\ln(1+\eta)}{\eta^2(\eta-2)^2}
    +\frac{29\eta^4+204\eta^3-912\eta^2+722\eta+162}{9\eta\,(\eta-2)^3}
\Bigg\},
\nonumber\\[0.4em]
\mathcal J^{(-)}_{\parallel,V}
={}&1,
\nonumber\\[0.4em]
\mathcal J^{(+)}_{\parallel,V}
=\widetilde{\mathcal J}^{(+)}_{\parallel,T}
={}&1+\frac{\alpha_s C_F}{4\pi}\left[
    \left(\frac{2}{\eta}+\frac{1}{3}\right)\left(\frac{1}{\epsilon}+\ln\hat\mu_{hc}^2\right)
    +\frac{\ln(1+\eta)}{\eta^2}
    +\frac{3}{\eta}
    +\frac{11}{9}
\right],
\nonumber\\[0.4em]
\widetilde{\mathcal J}^{(+)}_{\parallel,V}
={}&\frac{\alpha_s C_F}{4\pi}\,r\left[
    \left(\frac{2}{\eta}+\frac{1}{3}\right)\left(\frac{1}{\epsilon}+\ln\hat\mu_{hc}^2\right)
    +\frac{\ln(1+\eta)}{\eta^2}
    +\frac{3}{\eta}
    +\frac{11}{9}
\right],
\nonumber\\[0.4em]
\mathcal J^{(+)}_{\perp,V}
=\mathcal J^{(+)}_{\perp,T}
={}&1+\frac{\alpha_s C_F}{4\pi}\Bigg\{
    -\frac{1}{\eta}
    \left[
        \frac{2}{\epsilon^2}
        +\frac{2}{\epsilon}\ln\hat\mu_{hc}^2
        +\ln^2\hat\mu_{hc}^2
        -\frac{\pi^2}{6}
    \right]
    \nonumber\\
    &\hspace{1.4cm}
    -2\left(\frac{\ln(1+\eta)}{\eta^2}+\frac{4}{3}\right)
    \left(\frac{1}{\epsilon}+\ln\hat\mu_{hc}^2\right)
    -\frac{\ln^2(1+\eta)}{\eta^2}
    \nonumber\\
    &\hspace{1.4cm}
    -\frac{17\ln(1+\eta)}{3\eta^2}
    +\frac{5}{3\eta}
    -\frac{46}{9}
\Bigg\}.
\label{eq:bare-jet-functions}
\end{align}
}

The Sudakov double poles originate from diagrams~(a), (d) and (e), with diagram~(d) contributing only to the longitudinal projection. At leading power, the equalities above reflect the universality of the hard-collinear contributions with respect to the choice of the weak current for a given projection of the interpolating current. In addition, $\mathcal J^{(-)}_{\parallel,V}$ receives no one-loop correction. Including the corresponding renormalization factors in the factorized partonic correlation functions, we write
\begin{align}
	\Pi_{b\bar{q}}^{\|,V}={}&\bigl[\mathcal{C}_{\|,V}^{(-)}\bigr]\bigl[Z_{f_2}\mathcal J_{\parallel,V}^{(-)}Z_{s,1}\bigr]\bigl[Z_{s,1}^{-1}\langle O_{1,\parallel}\rangle\bigr]\nonumber\\
	&+\bigl[\mathcal C_{\parallel,V}^{(+)}Z_{h}'\bigr]\bigl[Z_{h}'^{-1}Z_{f_2}\mathcal J_{\parallel,V}^{(+)}Z_{s,2}\bigr]\bigl[Z_{s,2}^{-1}\langle O_{2,\parallel}\rangle\bigr],\nonumber\\
	\widetilde{\Pi}_{b\bar{q}}^{\|,V}={}&\bigl[\widetilde{\mathcal{C}}_{\|,V}^{(-)}Z_{h}\bigr]\bigl[Z_{h}^{-1}Z_{f_2}\widetilde{\mathcal J}_{\parallel,V}^{(-)}Z_{s,1}\bigr]\bigl[Z_{s,1}^{-1}\langle O_{1,\parallel}\rangle\bigr]+\bigl[\widetilde{\mathcal C}_{\parallel,V}^{(+)}+\widetilde{\mathcal J}_{\parallel,V}^{(+)}\bigr]\langle O_{2,\parallel}\rangle,\nonumber\\
	\Pi_{b\bar{q}}^{\|,T}={}&\bigl[Z_{\mathrm T}\widetilde{\mathcal{C}}_{\|,T}^{(-)}Z_{h}\bigr]\bigl[Z_{h}^{-1}Z_{f_2}\widetilde{\mathcal J}_{\parallel,T}^{(-)}Z_{s,1}\bigr]\bigl[Z_{s,1}^{-1}\langle O_{1,\parallel}\rangle\bigr]\nonumber\\
	&+\bigl[Z_{\mathrm T}\widetilde{\mathcal C}_{\parallel,T}^{(+)}Z_{h}'\bigr]\bigl[Z_{h}'^{-1}Z_{f_2}\widetilde{\mathcal J}_{\parallel,T}^{(+)}Z_{s,2}\bigr]\bigl[Z_{s,2}^{-1}\langle O_{2,\parallel}\rangle\bigr],\nonumber\\
	\Pi_{b\bar{q},\mu\alpha}^{\perp,V}={}&\bigl[\mathcal{C}_{\perp,V}^{(+)}Z_{h}\bigr]\bigl[Z_{h}^{-1}Z_{f_2}\mathcal J_{\perp,V}^{(+)}Z_{s,2}\bigr]\bigl[Z_{s,2}^{-1}\langle O_{2,L,\mu\alpha}\rangle\bigr],\nonumber\\
	\Pi_{b\bar{q},\mu\alpha}^{\perp,T}={}&\bigl[Z_{\mathrm T}\mathcal{C}_{\perp,T}^{(+)}Z_{h}\bigr]\bigl[Z_{h}^{-1}Z_{f_2}\mathcal J_{\perp,T}^{(+)}Z_{s,2}\bigr]\bigl[Z_{s,2}^{-1}\langle O_{2,L,\mu\alpha}\rangle\bigr],
	\label{eq:bare-factorized-correlators}
\end{align}
where the tree-level kernels and the convolution symbol have been suppressed for simplicity, and $\Pi_{b\bar q}^{\|,T}$ denotes the coefficient of $m_B\,n_\alpha+(n\cdot p-m_B)\,\bar n_\alpha$. Here $Z_{f_2}$ and $Z_{\mathrm T}$ are the renormalization factors of the tensor-meson interpolating current and the QCD tensor weak current, respectively. The factor $Z_h$ renormalizes the effective-theory heavy-to-light current, while $Z_h'$ removes the remaining single poles in the longitudinal hard coefficients multiplying $\langle O_{2,\parallel}\rangle$. The $Z_{s,i}$ are the convolution kernels for the bilocal HQET operators, with $i=1,2$. The $\langle O_{2,\parallel}\rangle$ contribution to $\widetilde\Pi_{b\bar q}^{\parallel,V}$ starts at $\mathcal O(\alpha_s)$, so the corresponding multiplicative renormalization factors affect it only beyond NLO. The complete $D$-dimensional operator $O_{2,L}^{\mu\nu}$ is retained in this equation; its evanescent component will be treated below. Suppressing the remaining labels and convolution variables, and writing $Z_h$ also for $Z_h'$, the finite hard and jet functions are defined order by order by
\begin{equation}
\begin{alignedat}{2}
C
&\equiv Z_X\,\mathcal{C} Z_h,
&\qquad
C^{(1)}
&= \mathcal{C}^{(1)}
  + \bigl(Z_X^{(1)}+Z_h^{(1)}\bigr)\mathcal{C}^{(0)},
\\
J_i
&\equiv Z_h^{-1} Z_{f_2}
  \left( \mathcal{J}_i\otimes Z_{s,i} \right),
&
J_i^{(1)}
&= \mathcal{J}_i^{(1)}
  + \bigl(Z_{f_2}^{(1)}-Z_h^{(1)}\bigr)\mathcal{J}_i^{(0)}
  + \mathcal{J}_i^{(0)}\otimes Z_{s,i}^{(1)} ,
\end{alignedat}
\label{eq:hard-jet-renormalization}
\end{equation}
with $Z_X=Z_{\mathrm T}$ for the tensor weak current and $Z_X=1$ for the vector weak current, which requires no UV renormalization in the scheme adopted here.

In evaluating the convolution with $Z_{s,i}^{(1)}$ in Eq.~\eqref{eq:hard-jet-renormalization}, the explicit $D$-dependence of the factorization formulae in Eq.~\eqref{eq:bare-factorization-formulae} must be retained, since the $\epsilon$-dependent terms can combine with the renormalization poles to generate finite contributions.

For the hard functions containing Sudakov double poles, the renormalization factor $Z_h$ is independent of the Dirac structure of the heavy-to-light current at one loop and is given by
\begin{equation}
Z_{h}
=
1+\frac{\alpha_s C_F}{4\pi}
\left[
\frac{1}{\epsilon^2}
+\frac{1}{\epsilon}
\left(
\frac{5}{2}
+2\ln\frac{\mu}{n\cdot p}
\right)
\right].
\label{eq:Zh}
\end{equation}
The additional single poles of the tensor-current coefficients in Eq.~\eqref{eq:bare-hard-functions} arise from the UV divergence of the QCD tensor weak current, as discussed in Sec.~\ref{Weak vertex correction}, and are removed by the $\overline{\mathrm{MS}}$ renormalization factor
\begin{equation}
Z_{\mathrm T}=1+\frac{\alpha_s C_F}{4\pi}\,\frac{1}{\epsilon}.
\label{eq:ZT}
\end{equation}
Renormalizing the tensor current at the scale $\nu$ gives rise to the terms $\ln(\nu/m_b)$ in the corresponding hard functions. Together, $Z_h$ and $Z_X$ cancel the poles of $\widetilde{\mathcal C}^{(-)}_{\parallel,X}$ and $\mathcal C^{(+)}_{\perp,X}$. For the coefficients $\mathcal C^{(+)}_{\parallel,V}$ and $\widetilde{\mathcal C}^{(+)}_{\parallel,T}$ of $\langle O_{2,\parallel}\rangle$, the remaining single poles in Eq.~\eqref{eq:bare-hard-functions} are removed by $Z_h'=1+\frac{\alpha_sC_F}{4\pi}\frac{1}{2\epsilon}$. The renormalization factors in Eq.~\eqref{eq:hard-jet-renormalization} cancel all poles of the jet functions that contribute to the spectral densities. Upon inserting the jet functions into the factorization formulae, all residual poles are polynomial in $\bar n\cdot p$. For example, the double poles associated with $\widetilde{\mathcal J}^{(-)}_{\parallel,X}$ and $\mathcal J^{(+)}_{\perp,X}$ take the forms $-(\alpha_sC_F/4\pi)\,2(\omega+3\,\bar n\cdot p)/\epsilon^2$ and $-(\alpha_sC_F/4\pi)\,2/\epsilon^2$, respectively. These contact terms do not contribute to the LCSRs.

The one-loop evolution of the first Gegenbauer moment associated with the
tensor-meson interpolating current~\cite{Cheng:2010hn} fixes the multiplicative counterterm $Z_{f_2}$. Since $J^{\parallel}_\mu$ and $J^{\perp}_\mu$ are projections of the same local operator $J_{\rho\nu}$, both projections share the $\overline{\mathrm{MS}}$ factor
\begin{equation}
Z_{f_2}
=1+\frac{\alpha_s C_F}{4\pi}\frac{8}{3\epsilon}
+\mathcal O(\alpha_s^2).
\label{eq:Zf2}
\end{equation}

The soft renormalization factors appearing in the factorized expressions above are nonlocal kernels in the light-cone momentum. With the convention
\begin{equation}
O_{i,\parallel}^{\mathrm{bare}}(\omega)
=\int_0^\infty d\omega'\,
Z_{s,i}(\omega,\omega';\mu)
O_{i,\parallel}(\omega',\mu),
\qquad i=1,2,
\label{eq:soft-renormalization-convention}
\end{equation}
 the renormalization kernels within the two-particle sector in the $\overline{\mathrm{MS}}$ scheme read~\cite{Lange:2003ff,Bell:2008er,Descotes-Genon:2009jif}
\begin{align}
Z_{s,1}(\omega,\omega';\mu)
={}&\delta(\omega-\omega')
+\frac{\alpha_s C_F}{4\pi}
\Bigg\{
-\left[
\frac{1}{\epsilon^2}
+\frac{1}{\epsilon}
\left(2\ln\frac{\mu}{\omega}-\frac{5}{2}\right)
\right]\delta(\omega-\omega')
\nonumber\\
&\hspace{3.3cm}
+\frac{2}{\epsilon}\,\mathcal F(\omega,\omega')
+\frac{2}{\epsilon}\,
\frac{\theta(\omega'-\omega)}{\omega'}
\Bigg\},
\label{eq:Zs1}\\
Z_{s,2}(\omega,\omega';\mu)
={}&\delta(\omega-\omega')
+\frac{\alpha_s C_F}{4\pi}
\Bigg\{
-\left[
\frac{1}{\epsilon^2}
+\frac{1}{\epsilon}
\left(2\ln\frac{\mu}{\omega}-\frac{5}{2}\right)
\right]\delta(\omega-\omega')
\nonumber\\
&\hspace{3.3cm}
+\frac{2}{\epsilon}\,\mathcal F(\omega,\omega')
\Bigg\},
\label{eq:Zs2}
\end{align}
where
\begin{equation}
\mathcal F(\omega,\omega')
\equiv
\left[
\frac{\omega}{\omega'}
\frac{\theta(\omega'-\omega)}{\omega'-\omega}
+\frac{\theta(\omega-\omega')}{\omega-\omega'}
\right]_{\oplus} .
\label{eq:soft-plus-kernel}
\end{equation}
The $\oplus$-prescription used here and below is defined by
\begin{equation}
\int_0^{\infty} d\omega'\,
\left[f(\omega,\omega')\right]_{\oplus}g(\omega')
=\int_0^{\infty}d\omega'\,
f(\omega,\omega')\left[g(\omega')-g(\omega)\right].
\label{eq:oplus-prescription}
\end{equation}
With the operator--LCDA identification in Eq.~\eqref{eq:operator-lcda-identification}, the two kernels have the same diagonal and Lange--Neubert terms \cite{Lange:2003ff}, while $Z_{s,1}$ contains the additional last term in Eq.~\eqref{eq:Zs1}.

 We finally verify explicitly that the evanescent operator does not contribute, rather than imposing this condition from the outset. Using an anticommuting $\gamma_5$ for the open Dirac chains and retaining the full $D$-dimensional structure in $O_{2,L}^{\mu\nu}$, we find that its one-loop two-particle UV counterterm is proportional to the corresponding uncontracted tree-level structure. The associated renormalization kernel is independent of the Dirac structure and coincides with $Z_{s,2}$~\cite{Descotes-Genon:2009jif,Knodlseder:2011gc}. To make the possible mixing explicit, we define the two-particle renormalization matrix by
\begin{equation}
\begin{pmatrix}
P_{2,L}^{\mu\nu}\\[2pt]
E_{2,L}^{\mu\nu}
\end{pmatrix}_{\!\mathrm{bare}}(\omega)
=\int_0^\infty d\omega'\,
\begin{pmatrix}
Z_{PP} & Z_{PE}\\
Z_{EP} & Z_{EE}
\end{pmatrix}\!(\omega,\omega';\mu)
\begin{pmatrix}
P_{2,L}^{\mu\nu}\\[2pt]
E_{2,L}^{\mu\nu}
\end{pmatrix}\!(\omega',\mu).
\label{eq:physical-evanescent-renormalization-matrix}
\end{equation}
The physical component $P_{2,L}^{\mu\nu}$ and the complete operator $O_{2,L}^{\mu\nu}=P_{2,L}^{\mu\nu}+E_{2,L}^{\mu\nu}$ acquire the same kernel $Z_{s,2}$. Subtracting their counterterms therefore shows directly that the evanescent component is renormalized by the same kernel, which allows us to choose a renormalization scheme in which the off-diagonal entries of the renormalization matrix vanish. Explicitly,
\begin{equation}
\begin{pmatrix}
Z_{PP} & Z_{PE}\\
Z_{EP} & Z_{EE}
\end{pmatrix}
=
\begin{pmatrix}
Z_{s,2}(\omega,\omega';\mu) & 0\\
0 & Z_{s,2}(\omega,\omega';\mu)
\end{pmatrix}
+\mathcal O(\alpha_s^2),
\label{eq:physical-evanescent-renormalization-result}
\end{equation}
within the two-particle sector. In particular, no $1/\epsilon$ evanescent-to-physical mixing counterterm is present that could combine with the $\mathcal O(\epsilon)$ tree-level matrix element of the evanescent operator to generate a finite physical contribution. After completing the renormalization in $D$ dimensions, we then take the four-dimensional limit according to this prescription
\begin{equation}
\lim_{D\to4}\langle E_{2,L}^{\mu\nu}(\omega,\mu)\rangle=0.
\label{eq:renormalized-evanescent-condition}
\end{equation}
Consequently,
\begin{equation}
\lim_{D\to4}\langle O_{2,L}^{\mu\nu}(\omega,\mu)\rangle
=\lim_{D\to4}\left[
\langle P_{2,L}^{\mu\nu}(\omega,\mu)\rangle
+\langle E_{2,L}^{\mu\nu}(\omega,\mu)\rangle
\right]
=\langle P_{2,L}^{\mu\nu}(\omega,\mu)\rangle.
\label{eq:evanescent-no-contribution}
\end{equation}
The evanescent component of the complete operator retained in
Eq.~\eqref{eq:bare-factorized-correlators} therefore does not contribute to the physical correlation functions at $\mathcal O(\alpha_s)$. This conclusion is obtained from the explicit one-loop renormalization in $D$ dimensions, rather than by imposing four-dimensional Dirac identities before extracting the UV poles.

Combining the renormalized hard and hard-collinear contributions, we arrive at
the factorization formulae in Eq.~\eqref{eq:renormalized-factorization-formulae}.
The finite hard functions entering them are
{
    \allowdisplaybreaks
\begin{align}
    \widetilde C^{(-)}_{\parallel,V}={}&1 - \frac{\alpha_s C_F}{4\pi}\left[ 2\ln^2{\frac{\mu}{n\cdot p}}+5\ln{\frac{\mu}{m_b}}-\ln^2{r}-2\mathrm{Li}_2{\left(-\frac{\bar{r}}{r}\right)} + \frac{2-r}{r-1}\ln{r}+\frac{\pi^2}{12}+5 \right] ,
    \nonumber\\
    C^{(-)}_{\parallel,V}={}&\frac{\alpha_s C_F}{4 \pi}\frac{1}{\bar{r}}\left[ \frac{r}{\bar{r}} \ln{r}+1 \right] ,
    \nonumber\\
    C^{(+)}_{\parallel,V}={}&1-\frac{\alpha_s C_F}{4\pi}\left[\ln\frac{\mu}{m_b}-\frac{2-r}{r-1}\ln r+1\right] ,
    \nonumber\\
    \widetilde C^{(+)}_{\parallel,V}={}&\frac{\alpha_s C_F}{4\pi}\left[r\left(2\ln\frac{\mu}{n\cdot p}+\ln r+1\right)+1\right] ,
    \nonumber\\
    \widetilde C^{(-)}_{\parallel,T} ={}& 1 - \frac{\alpha_s C_F}{4\pi} \Bigg[
        2 \ln^2 \frac{\mu}{n \cdot p}
        \!+\!5 \ln \!\frac{\mu}{m_b}
        \!+\!2 \ln \!\frac{\nu}{m_b}
        \!-\!\ln^2 r
        \!-\!2 \mathrm{Li}_2\left(\!-\frac{\bar r}{r}\right)
        \!+\!\frac{2\!-\!4r}{r\!-\!1}\ln r
        \!+\!\frac{\pi^2}{12}
        \!+\!6
    \Bigg] ,
    \nonumber\\
    \widetilde C^{(+)}_{\parallel,T}={}&1-\frac{\alpha_s C_F}{4\pi}\left[\ln\frac{\mu}{m_b}+2\ln\frac{\nu}{m_b}+2\ln r+2\right] ,
    \nonumber\\
    C^{(+)}_{\perp,V} ={}& 1 - \frac{\alpha_s C_F}{4\pi} \left[
        2 \ln^2 \frac{\mu}{n \cdot p}
        +5 \ln \frac{\mu}{m_b}
        -\ln^2 r
        -2 \mathrm{Li}_2\left(\!-\frac{\bar r}{r}\right)
        +\frac{2-3r}{r-1}\ln r
        +\frac{\pi^2}{12}
        +6
    \right] ,
    \nonumber\\
    C^{(+)}_{\perp,T} ={}& 1 - \frac{\alpha_s C_F}{4\pi} \Bigg[
        2 \ln^2 \frac{\mu}{n \cdot p}
        +5 \ln \frac{\mu}{m_b}
        +2 \ln \frac{\nu}{m_b}
        -\ln^2 r
        -2 \mathrm{Li}_2\left(-\frac{\bar r}{r}\right)
        -2\ln r
        +\frac{\pi^2}{12}
        +6
    \Bigg] ,
\label{eq:hardFunctions}
\end{align}
}%
where the dependence on the renormalization scale $\nu$ arises from the tensor weak current, which has a nonzero anomalous dimension; for $\nu=\mu$, Eq.~\eqref{eq:hardFunctions} coincides with the $\overline{\mathrm{MS}}$ finite parts of Eq.~\eqref{eq:bare-hard-functions}. The corresponding QCD evolution factor $U_3(\nu_h,\nu)$ \cite{Lu:2018cfc} is given in Appendix~\ref{appendix:evolution-factors}. The hard functions depend only on the hard scales $n\cdot p$ and $m_b$ and are local in the spectator momentum. Since the suppressed light-cone component of a hard-collinear momentum has the same power counting as the soft momentum, the hard-collinear contribution remains sensitive to the light-cone variable $\omega$ introduced by the soft operators. Consequently, the finite jet functions depend on $\omega$ and enter the factorization formula through a convolution with the soft matrix elements, namely the $B$-meson LCDAs. The jet functions read
{
    \allowdisplaybreaks
\begin{align}
    \widetilde J^{(-)}_{\parallel,V}=\widetilde J^{(-)}_{\parallel,T}
    ={}&1+\frac{\alpha_s C_F}{4\pi}\,\frac{1}{\eta\,(\eta-2)}\Bigg\{
        3\left[\ln^2\hat\mu_{hc}^2-\frac{\pi^2}{6}\right]
        \nonumber\\
        &\hspace{1.4cm}
        +\left[\frac{4}{3}\left(\eta^2+13\eta+6\right)-6\ln(1+\eta)\right]\ln\hat\mu_{hc}^2
        -3\ln^2(1+\eta)
        \nonumber\\
        &\hspace{1.4cm}
        +\frac{2\eta^2-9\eta+6}{\eta}\,\ln(1+\eta)
        -2\,(1+\eta)\ln\eta
        +\frac{29\eta^2+302\eta+90}{9}
    \Bigg\},
    \nonumber\\
    J^{(-)}_{\parallel,V}={}&1,
    \nonumber\\
    J^{(+)}_{\parallel,V}=\widetilde J^{(+)}_{\parallel,T}
    ={}&1+\frac{\alpha_s C_F}{4\pi}\left[\left(\frac{2}{\eta}+\frac{1}{3}\right)\ln\hat\mu_{hc}^2+\frac{\ln(1+\eta)}{\eta^2}+\frac{3}{\eta}+\frac{11}{9}\right],
    \nonumber\\
    \widetilde J^{(+)}_{\parallel,V}={}&\frac{\alpha_s C_F}{4\pi}\,r\left[\left(\frac{2}{\eta}+\frac{1}{3}\right)\ln\hat\mu_{hc}^2+\frac{\ln(1+\eta)}{\eta^2}+\frac{3}{\eta}+\frac{11}{9}\right],
    \nonumber\\
    J^{(+)}_{\perp,V}=J^{(+)}_{\perp,T}
    ={}&1+\frac{\alpha_s C_F}{4\pi}\Bigg[
        -\frac{1}{\eta}\left(\ln^2\hat\mu_{hc}^2-\frac{\pi^2}{6}\right)
        -2\left(\frac{\ln(1+\eta)}{\eta^2}+\frac{4}{3}\right)\ln\hat\mu_{hc}^2
        \nonumber\\
        &\hspace{55pt}
        -\frac{\ln^2(1+\eta)}{\eta^2}
        -\frac{17\ln(1+\eta)}{3\eta^2}
        +\frac{5}{3\eta}
        -\frac{46}{9}
    \Bigg].
    \label{eq:jetFunctions}
\end{align}
}

With the exception of $\widetilde J^{(-)}_{\parallel,X}$, the jet functions are the $\overline{\mathrm{MS}}$ finite parts of Eq.~\eqref{eq:bare-jet-functions}; $\widetilde J^{(-)}_{\parallel,X}$ contains in addition the finite terms from the $\mathcal O(\epsilon)$ part of the $D$-dimensional kernel in Eq.~\eqref{eq:bare-factorization-formulae}. Up to contact terms, the absence of residual $1/\epsilon$ poles in these expressions verifies the factorization of the hard, hard-collinear and soft contributions at one loop.

The interpolating current is not conserved, so the correlation functions inherit its anomalous dimension. In accordance with Eq.~\eqref{eq:Zf2}, it is the same for both projections and reads at one loop~\cite{Cheng:2010hn}
\begin{equation}
    \gamma_{f_2}^{(0)}=\frac{16}{3}C_F .
\end{equation}
The hard functions with Sudakov double logarithms obey

	\begin{equation}
		\frac{d}{d\ln\mu}C_i
		=-\frac{\alpha_s}{4\pi}
		\left[\Gamma_{\rm cusp}^{(0)}\ln\frac{\mu}{n\cdot p}+5 C_{F}\right]C_i,
		\label{eq:hard-functions-rge}
	\end{equation}

where $C_i\in\{\widetilde C^{(-)}_{\parallel,V}(n\cdot p,\mu),C^{(+)}_{\perp,V}(n\cdot p,\mu),\widetilde C^{(-)}_{\parallel,T}(n\cdot p,\mu,\nu),C^{(+)}_{\perp,T}(n\cdot p,\mu,\nu)\}$. $\Gamma_{\rm cusp}^{(0)}=\Gamma_0=4C_F$ is the one-loop cusp anomalous dimension, with the conventions specified in Appendix~\ref{appendix:evolution-factors}. The scale dependence of the jet functions $\widetilde J^{(-)}_{\parallel,X}$ and $J^{(+)}_{\perp,X}$ at $\mathcal O(\alpha_s)$ is governed, up to contact terms, by the pole terms of Eq.~\eqref{eq:tree-kernel-decomposition},
\begin{align}
\frac{d}{d\ln\mu} \left [ \frac{\omega\,(\omega+2\,\bar n\cdot p)}{\omega-\bar n\cdot p}\,\widetilde J^{(-)}_{\parallel,X} \right ]
    ={}& \frac{\alpha_s}{4 \, \pi} \, 3\,(\bar n\cdot p)^2 \left\{ \left [ \Gamma_{\rm cusp}^{(0)} \ln \frac{\mu^2}{n \cdot p\, \omega}-\frac{16}{3}C_{F} \right ]
    \frac{1}{\omega-\bar n\cdot p} \right. \nonumber \\
    &\hspace{80pt} \left. +  \int_0^{\infty} \, d \omega^{\prime}  \,
    \frac{\omega^{\prime}\,\Gamma_-(\omega^{\prime},\omega,\mu)}{\omega^{\prime}-\bar n\cdot p} \right\}  \,,  \\
\frac{d}{d\ln\mu} \left [ \frac{\omega}{\omega-\bar n\cdot p}\,J^{(+)}_{\perp,X} \right ]
    ={}& \frac{\alpha_s}{4 \, \pi} \, \bar n\cdot p \left\{ \left [ \Gamma_{\rm cusp}^{(0)} \ln \frac{\mu^2}{n \cdot p\, \omega}-\frac{16}{3} C_{F}\right ]
    \frac{1}{\omega-\bar n\cdot p} \right. \nonumber \\
    &\hspace{58pt} \left. +  \int_0^{\infty} \, d \omega^{\prime}  \,
    \frac{\omega^{\prime}\,\Gamma_+(\omega^{\prime},\omega,\mu)}{\omega^{\prime}-\bar n\cdot p} \right\}  \,,
\end{align}
while, within the two-particle sector, the $B$-meson LCDAs obey~\cite{Lange:2003ff,Bell:2008er,Descotes-Genon:2009jif}
\begin{align}
\frac{d}{d\ln\mu} \left [ \tilde{f}_B(\mu) \, \phi_B^\mp(\omega, \mu) \right ] ={}&  - \frac{\alpha_s}{4 \, \pi}
\left [ \Gamma_{\rm cusp}^{(0)} \ln \frac{\mu}{\omega} - 5 C_{F}\right ] \left [ \tilde{f}_B(\mu) \, \phi_B^\mp(\omega, \mu) \right ]  \nonumber \\
&  -  \frac{\alpha_s}{4 \, \pi} \, \int_0^{\infty} \, d \omega^{\prime}  \, \omega \,\,
\Gamma_\mp(\omega,\omega^{\prime},\mu) \,\, \left [ \tilde{f}_B(\mu) \, \phi_B^\mp(\omega^{\prime}, \mu) \right ] \,,
\end{align}
where the nonlocal kernels are
\begin{eqnarray}
\Gamma_+(\omega,\omega^{\prime},\mu) &={}& -  \Gamma_{\rm cusp}^{(0)} \,
\left [ \frac{\theta(\omega^{\prime}-\omega)}{\omega^{\prime} \, (\omega^{\prime}-\omega)}
+ \frac{\theta(\omega-\omega^{\prime})}{\omega \, (\omega-\omega^{\prime})}  \right ]_{\oplus} \,, \nonumber \\
\Gamma_-(\omega,\omega^{\prime},\mu) &={}& \Gamma_+(\omega,\omega^{\prime},\mu) - \Gamma_{\rm cusp}^{(0)} \,
\frac{\theta(\omega^{\prime}-\omega)}{\omega \, \omega^{\prime}} \,,
\end{eqnarray}
and the $\oplus$-prescription is the one defined in Eq.~\eqref{eq:oplus-prescription}. The kernel $\Gamma_+$ is symmetric under $\omega\leftrightarrow\omega^{\prime}$, so that the same prescription applies with the arguments interchanged. The nonlocal terms cancel between the jet function and the LCDA under the convolution. Together with the local terms, the anomalous dimensions of the hard function, jet function, and $B$-meson LCDA combine to reproduce that of the correlation function, ensuring that the factorized expressions have the same $
\mu$ dependence as the corresponding correlation functions up to contact terms.

The logarithms in Eqs.~\eqref{eq:hardFunctions} and
\eqref{eq:jetFunctions} also make the hierarchy of natural scales explicit. The hard coefficients are matched at $\mu_{h1}\sim n\cdot p$, the HQET decay constant at $\mu_{h2}\sim m_b$, and the jet functions are evaluated at
$\mu_{hc}\sim\sqrt{m_b\Lambda_{\rm QCD}}$. The $B$-meson LCDAs are evolved from their reference scale $\mu_0 = 1\,\mathrm{GeV}$ to the common factorization scale $\mu \sim \mu_{hc}$ as described in Sec.~\ref{sec:numerical-analysis}, while the hard coefficients and $\widetilde f_B$ are evolved independently from their respective matching scales:
\begin{align}
    \widetilde{C}^{(-)}_{\parallel,V}(n\cdot p,\mu) &= U_1(n\cdot p, \mu_{h1}, \mu)\,\widetilde{C}^{(-)}_{\parallel,V}(n\cdot p, \mu_{h1}) \, ,
    \nonumber \\
    C^{(+)}_{\perp,V}(n\cdot p,\mu) &= U_1(n\cdot p, \mu_{h1}, \mu)\,C^{(+)}_{\perp,V}(n\cdot p, \mu_{h1}) \, , \nonumber\\
    \tilde{f}_B(\mu) &= U_2(\mu_{h2}, \mu)\,\tilde{f}_B(\mu_{h2})\,  ,
    \label{eq:evolved-hard-functions-decay-constant}
\end{align}
and the same evolution in $\mu$ applies to $\widetilde C^{(-)}_{\parallel,T}$ and $C^{(+)}_{\perp,T}$ at fixed $\nu$.
The evolution factors $U_1(n\cdot p,\mu_{h1},\mu)$ and
$U_2(\mu_{h2},\mu)$ are given in
Refs.~\cite{Beneke:2011nf,Wang:2015vgv} and collected in
Appendix~\ref{appendix:evolution-factors}. The factor $U_1$ resums the
logarithms between the hard and hard-collinear scales, while $U_2$ evolves the
HQET decay constant from $\mu_{h2}$ to the common factorization scale. The coefficients $C^{(+)}_{\parallel,V}$, $\widetilde C^{(+)}_{\parallel,V}$ and $\widetilde C^{(+)}_{\parallel,T}$ are set to their tree-level values, since their $\mathcal O(\alpha_s)$ terms multiply kernels independent of $\bar n\cdot p$ and therefore drop out of the sum rules.
With the evolved hard functions and decay constant and the fixed-order jet functions, Eq.~\eqref{eq:renormalized-factorization-formulae} then gives the
NLL-improved factorization formulae for the vector current,
\begin{align}
\Pi^{\parallel,\mathrm V}&= -2\tilde f_B(\mu)\,m_B\,n\cdot p \int_0^\infty \! d\omega\,\omega \biggl[ J^{(+)}_{\parallel,V}\,\phi_B^{+}(\omega, \mu)  + C^{(-)}_{\parallel,V}(n \cdot p, \mu)\,\frac{\omega+2\,\bar n\cdot p}{\omega-\bar n\cdot p}\,\phi_B^{-}(\omega, \mu)\biggr], \nonumber\\
\widetilde{\Pi}^{\parallel,\mathrm V}&= -2\tilde f_B(\mu)\,m_B\,n\cdot p \int_0^\infty \! d\omega\,\omega \biggl[ \widetilde{C}^{(-)}_{\parallel,V}(n \cdot p, \mu)\,\widetilde{J}^{(-)}_{\parallel,V}\,\frac{\omega+2\,\bar n\cdot p}{\omega-\bar n\cdot p}\,\phi_B^{-}(\omega, \mu) \nonumber \\
&\hspace{147pt} + \widetilde{J}^{(+)}_{\parallel,V}\,\phi_B^{+}(\omega, \mu)\biggr], \nonumber\\
\Pi^{\perp,\mathrm V}&= -\frac{1}{2}\tilde f_B(\mu)\,m_B \,n\cdot p\,C^{(+)}_{\perp,V}(n \cdot p, \mu) \int_0^\infty \frac{d\omega\,\omega}{\omega - \bar{n} \cdot p}\, J^{(+)}_{\perp,V}\, \phi_B^{+}(\omega, \mu),
\label{resummation improved factorization formula}
\end{align}
where $\tilde f_B(\mu)$, $\widetilde C^{(-)}_{\parallel,V}(n\cdot p,\mu)$ and $C^{(+)}_{\perp,V}(n\cdot p,\mu)$ are the evolved quantities of Eqs.~\eqref{eq:evolved-hard-functions-decay-constant}, and the common factorization scale $\mu$ is chosen near $\mu_{hc}$. We use
$\mu_{hc}\sim\sqrt{m_b\Lambda_{\rm QCD}}$. The tensor-current correlation functions follow in the same way, with the $\nu$ dependence evolved by $U_3$. These expressions provide the
short-distance input for the sum rules derived in the next section.

\section{\texorpdfstring{The LCSR for $B \to f_2(1270)$ form factors at $\mathcal{O}(\alpha_s)$}{The LCSR for B -> f2(1270) form factors at O(alphas)}}
\label{sec:nlo-lcsr}
We now proceed to construct the sum rules for the $B \to f_2(1270)$ form factors at $\mathcal{O}(\alpha_s)$. We use the hadronic representations in Eq.~\eqref{eq:perpHadronTree} and the factorization formulae in Eq.~\eqref{eq:renormalized-factorization-formulae} to construct the dispersion relations in $\bar n\cdot p$. The contact terms (see Sec.~\ref{sec:one-loop-calculation}) are polynomial in $\bar n\cdot p$ and do not contribute to the spectral densities. The expressions for the spectral densities are collected in Appendix~\ref{appendix:spectral-representations}. Applying the quark-hadron duality ansatz and performing the Borel transformation in $\bar n\cdot p$, we obtain the sum rules for the form factors:
{
    \allowdisplaybreaks
\begin{align}
    V(q^2)={}&\frac{\tilde f_B(\mu)\,(m_B+m_{f_2})}{\sqrt{2}\,f_{f_2}m_{f_2}^2}\,\frac{(n\cdot p)^2}{(n\cdot p-m_{f_2}^2/n\cdot p)^2}\,e^{m_{f_2}^2/(n\cdot p\,\omega_M)}\,C^{(+)}_{\perp,V}(n\cdot p,\mu)
    \nonumber\\
    &\times\int_0^{\omega_s}d\omega'\,e^{-\omega'/\omega_M}\,\omega'\phi_{B,\mathrm{eff}}^{+,\perp}(\omega',\mu),
    \nonumber\\
    A_0(q^2)={}&\frac{\tilde f_B(\mu)\,m_B}{\sqrt{2}\,f_{f_2}m_{f_2}^3}\,\frac{(n\cdot p)^2}{(n\cdot p-m_{f_2}^2/n\cdot p)^2}\,e^{m_{f_2}^2/(n\cdot p\,\omega_M)}\int_0^{\omega_s}d\omega'\,e^{-\omega'/\omega_M}
    \nonumber\\
    &\times\bigg\{3\,\omega'^{\,2}\Big[\Big(1-\frac{m_{f_2}^2}{m_B\,n\cdot p}\Big)\widetilde C^{(-)}_{\parallel,V}(n\cdot p,\mu)\,\phi_{B,\mathrm{eff}}^{-,\parallel}(\omega',\mu)
    \nonumber\\
    &+\Big(1-\frac{n\cdot p}{m_B}\Big)C^{(-)}_{\parallel,V}(n\cdot p,\mu)\,\phi_B^-(\omega',\mu)\Big]
    \nonumber\\
    &+\Big[\Big(1-\frac{m_{f_2}^2}{m_B\,n\cdot p}\Big)r+1-\frac{n\cdot p}{m_B}\Big]\,\omega'\phi_{B,\mathrm{eff}}^{+,\parallel}(\omega',\mu)\bigg\},
    \nonumber\\
    A_1(q^2)={}&\frac{\tilde f_B(\mu)\,m_B\,n\cdot p}{\sqrt{2}\,f_{f_2}m_{f_2}^2\,(m_B+m_{f_2})}\,\frac{n\cdot p}{n\cdot p-m_{f_2}^2/n\cdot p}\,e^{m_{f_2}^2/(n\cdot p\,\omega_M)}\,C^{(+)}_{\perp,V}(n\cdot p,\mu)
    \nonumber\\
    &\times\int_0^{\omega_s}d\omega'\,e^{-\omega'/\omega_M}\,\omega'\phi_{B,\mathrm{eff}}^{+,\perp}(\omega',\mu),
    \nonumber\\
    A_2(q^2)={}&\frac{\tilde f_B(\mu)\,(m_B+m_{f_2})}{\sqrt{2}\,f_{f_2}m_{f_2}^2}\,\frac{(n\cdot p)^2}{(n\cdot p-m_{f_2}^2/n\cdot p)^3}\,e^{m_{f_2}^2/(n\cdot p\,\omega_M)}\int_0^{\omega_s}d\omega'\,e^{-\omega'/\omega_M}
    \nonumber\\
    &\times\bigg\{\frac{m_B^2-m_{f_2}^2-q^2}{m_B}\,C^{(+)}_{\perp,V}(n\cdot p,\mu)\,\omega'\phi_{B,\mathrm{eff}}^{+,\perp}(\omega',\mu)
    \nonumber\\
    &-6\,\omega'^{\,2}\Big[\Big(1-\frac{m_{f_2}^2}{m_B\,n\cdot p}\Big)\widetilde C^{(-)}_{\parallel,V}(n\cdot p,\mu)\,\phi_{B,\mathrm{eff}}^{-,\parallel}(\omega',\mu)
    \nonumber\\
    &-\Big(1-\frac{n\cdot p}{m_B}\Big)C^{(-)}_{\parallel,V}(n\cdot p,\mu)\,\phi_B^-(\omega',\mu)\Big]
    \nonumber\\
    &-2\Big[\Big(1-\frac{m_{f_2}^2}{m_B\,n\cdot p}\Big)r-1+\frac{n\cdot p}{m_B}\Big]\,\omega'\phi_{B,\mathrm{eff}}^{+,\parallel}(\omega',\mu)\bigg\},
    \nonumber\\
    T_1(q^2)={}&\frac{\tilde f_B(\mu)\,m_B}{\sqrt{2}\,f_{f_2}m_{f_2}^2}\,\frac{(n\cdot p)^2}{(n\cdot p-m_{f_2}^2/n\cdot p)^2}\,e^{m_{f_2}^2/(n\cdot p\,\omega_M)}\,C^{(+)}_{\perp,T}(n\cdot p,\mu,\nu)
    \nonumber\\
    &\times\int_0^{\omega_s}d\omega'\,e^{-\omega'/\omega_M}\,\omega'\phi_{B,\mathrm{eff}}^{+,\perp}(\omega',\mu),
    \nonumber\\
    T_2(q^2)={}&\frac{\tilde f_B(\mu)\,m_B^2\,n\cdot p}{\sqrt{2}\,f_{f_2}m_{f_2}^2\,(m_B^2-m_{f_2}^2)}\,\frac{n\cdot p}{n\cdot p-m_{f_2}^2/n\cdot p}\,e^{m_{f_2}^2/(n\cdot p\,\omega_M)}\,C^{(+)}_{\perp,T}(n\cdot p,\mu,\nu)
    \nonumber\\
    &\times\int_0^{\omega_s}d\omega'\,e^{-\omega'/\omega_M}\,\omega'\phi_{B,\mathrm{eff}}^{+,\perp}(\omega',\mu),
    \nonumber\\
    T_3(q^2)={}&\frac{\tilde f_B(\mu)\,m_B}{\sqrt{2}\,f_{f_2}m_{f_2}^2}\,\frac{(n\cdot p)^2}{(n\cdot p-m_{f_2}^2/n\cdot p)^3}\,e^{m_{f_2}^2/(n\cdot p\,\omega_M)}\int_0^{\omega_s}d\omega'\,e^{-\omega'/\omega_M}
    \nonumber\\
    &\times\Big\{\frac{m_B^2+3m_{f_2}^2-q^2}{m_B}\,C^{(+)}_{\perp,T}(n\cdot p,\mu,\nu)\,\omega'\phi_{B,\mathrm{eff}}^{+,\perp}(\omega',\mu)
    \nonumber\\
    &-\Big(1-\frac{m_{f_2}^2}{m_B^2}\Big)\Big[6\,\omega'^{\,2}\,\widetilde C^{(-)}_{\parallel,T}(n\cdot p,\mu,\nu)\,\phi_{B,\mathrm{eff}}^{-,\parallel}(\omega',\mu)-2\,\omega'\phi_{B,\mathrm{eff}}^{+,\parallel}(\omega',\mu)\Big]\Big\},
    \label{eq:nlo-sum-rules}
\end{align}
}
where the effective DAs are defined as
{
\allowdisplaybreaks
\begin{align}
    \omega'\phi_{B,\mathrm{eff}}^{+,\perp}(\omega',\mu)={}&\omega'\phi_B^+(\omega',\mu)+\frac{\alpha_sC_F}{4\pi}\bigg\{\Big(2\ln\frac{\mu^2}{n\cdot p\,\omega'}+\frac{17}{3}\Big)\,\omega'\int_{\omega'}^\infty\frac{d\omega}{\omega}\,\phi_B^+(\omega,\mu)
    \nonumber\\
    &\hspace{30pt}+\int_0^{\omega'}d\omega\Big[\frac{2\,\omega'}{\omega}\ln\frac{\omega'-\omega}{\omega'}-\frac{8}{3}\Big]\phi_B^+(\omega,\mu)+\omega'\,\mathcal U\big[\phi_B^+\big](\omega',\mu)\bigg\},
    \nonumber\\
    \omega'^{\,2}\phi_{B,\mathrm{eff}}^{-,\parallel}(\omega',\mu)={}&\omega'^{\,2}\phi_B^-(\omega',\mu)+\frac{\alpha_sC_F}{4\pi}\bigg\{2\,\omega'^{\,2}\int_{\omega'}^\infty\frac{d\omega}{\omega}\,\phi_B^-(\omega,\mu)
    \nonumber\\
    &\hspace{30pt}+\int_0^{\omega'}d\omega\Big(\frac{4}{9}\,\omega-\frac{14}{3}\,\omega'\Big)\phi_B^-(\omega,\mu)
    +\omega'^{\,2}\,\mathcal U\big[\phi_B^-\big](\omega',\mu)\bigg\},
    \nonumber\\
    \omega'\phi_{B,\mathrm{eff}}^{+,\parallel}(\omega',\mu)={}&\frac{\alpha_sC_F}{4\pi}\bigg\{\omega'^{\,2}\int_{\omega'}^\infty\frac{d\omega}{\omega}\,\phi_B^+(\omega,\mu)+\int_0^{\omega'}d\omega\Big(\frac{\omega}{3}-2\,\omega'\Big)\phi_B^+(\omega,\mu)\bigg\},
    \label{eq:effective-distributions}
\end{align}
}
with the distribution
\begin{align}
    \mathcal U\big[\phi\big](\omega',\mu)={}&\Big[\ln^2\frac{\mu^2}{n\cdot p\,\omega'}-\frac{8}{3}\ln\frac{\mu^2}{n\cdot p\,\omega'}-\frac{\pi^2}{2}-\frac{61}{9}\Big]\,\phi(\omega',\mu)
    \nonumber\\
    &+\int_0^{\infty}d\omega\Big[\frac{2\,\theta(\omega'-\omega)}{\omega-\omega'}\Big(\ln\frac{\mu^2}{n\cdot p\,\omega'}-2\ln\frac{\omega'-\omega}{\omega'}-\frac{4}{3}\Big)\Big]_\oplus\,\phi(\omega,\mu)
    \nonumber\\
    &+\int_{\omega'}^\infty d\omega\Big[\Big(2\ln\frac{\mu^2}{n\cdot p\,\omega'}+\frac{17}{3}\Big)\ln\frac{\omega-\omega'}{\omega'}-\frac{2\pi^2}{3}\Big]\frac{d\phi(\omega,\mu)}{d\omega},
    \label{eq:universal-distribution}
\end{align}
where $\phi$ stands for $\phi_B^+$ or $\phi_B^-$. The distribution $\mathcal U$ collects the contributions from the one-loop structures proportional to $1/(\omega-\bar n\cdot p)$. As shown in Eq.~\eqref{eq:kernel-decomposition}, the corresponding contributions involving $J^{(+)}_{\perp,X}$ and $\widetilde J^{(-)}_{\parallel,X}$ share the common function $\mathcal K$, so that $\mathcal U$ enters both $\phi_{B,\mathrm{eff}}^{+,\perp}$ and $\phi_{B,\mathrm{eff}}^{-,\parallel}$. The remaining terms arise from the polynomials in $\bar n\cdot p$ multiplied by logarithms in Eq.~\eqref{eq:kernel-decomposition}. All integrals in Eqs.~\eqref{eq:effective-distributions} and \eqref{eq:universal-distribution} converge for the LL-evolved LCDAs in Eq.~\eqref{eq:phi-evolved}, which behave as $\omega^{-1-p}$ at large $\omega$.

\section{Numerical analysis}
\label{sec:numerical-analysis}
This section is devoted to the phenomenological analysis of the sum rule predictions for the $B\to f_2(1270)$ transition form factors $V$, $A_0$, $A_1$, $A_2$, $T_1$, $T_2$, and $T_3$. The numerical inputs used in our analysis are summarized in Table~\ref{tab:inputPara}. We specify the model parameters of the $B$-meson light-cone distribution amplitudes, the variation ranges of the effective continuum threshold $s_0$ and the Borel parameter $M^2$, as well as the numerical values of the $B$-meson decay constant $f_B$ and the tensor-meson decay constant $f_{f_2}$. The remaining physical input parameters are also collected in the table. On this basis, we evaluate the central values and theoretical uncertainties of each form factor in the large-recoil region, and subsequently employ the $z$-series expansion to systematically extrapolate the sum rule predictions to the full physical $q^2$ range. The resulting form factors provide the necessary input for predictions of the differential branching fractions, angular distributions, and other observables in $B\to f_2(1270)$ semileptonic decays.
\subsection{Theory input parameters}

\begin{table}[htbp]
\centering
\renewcommand{\arraystretch}{1.5}
\begin{tabular}{|w{l}{5em} w{l}{8em} w{r}{3.2em}|w{l}{5em} w{l}{8em} w{r}{3.2em}|}
\hline
Parameters & values & ref. & Parameters & values & ref. \\
\hline
$m_{B^-}$ & 5.27933 GeV & \cite{ParticleDataGroup:2020ssz} & $m_{f_2}$ & 1.2754 GeV & \cite{ParticleDataGroup:2020ssz} \\
\hline
 $\overline{m_b}(\overline{m_b})$ & $4.193^{+0.022}_{-0.035}$ GeV & \cite{Beneke:2014pta} & $f_{f_2}(1\,\text{GeV})$ & $102$ MeV$^{\,*}$ & \cite{Cheng:2010hn} \\
\hline
$f_B$ & $190.0(13)$ MeV & \cite{Aoki:2021kgd} & $\alpha_s(m_Z)$ & 0.1181 & \cite{ParticleDataGroup:2020ssz} \\
\hline
$\mu = \mu_{hc}$ & 1.5(5) GeV &  & $\mu_{h2}$ & $[m_b/2, 2m_b]$ & \\
\hline
$\mu_{h1}$ & $[m_b/2, 2m_b]$ &  & $\nu_{h}$ & $[m_b/2, 2m_b]$ & \\
\hline
$\nu$ & 1.5(5) GeV &  & $s_0$ & 2.53(47) GeV$^2$ & \\
\hline
$M^2$ & $1.5(3)$ GeV$^2$ & & $4\pi\langle\alpha_s G^2\rangle$ & $0.474(120)$ GeV$^4$ & \cite{Cheng:2010hn} \\
\hline
$\lambda_B$ & 0.35(15) GeV & \cite{Beneke:2018wjp} & $\langle\bar q q\rangle$ & $-[0.240(10)\,\text{GeV}]^3$ & \cite{Cheng:2010hn} \\
\hline
$\lambda_E^2/\lambda_H^2$ & 0.5(1) & \cite{Beneke:2018wjp} & & $\{0.7,\, 6.0\}$ & \\
\cline{1-3}
$2\lambda_E^2 + \lambda_H^2$ & 0.25(15) GeV$^2$ & \cite{Beneke:2018wjp} & $\{\widehat{\sigma}_1, \widehat{\sigma}_2\}$ & $\{0.0,\, \pi^2/6\}$ & \cite{Beneke:2018wjp,Gao:2021sav} \\
\cline{1-3}
$\alpha_s(1\,\text{GeV})$ & 0.497 & \cite{Cheng:2010hn} & & $\{-0.7,\, -6.0\}$ & \\
\hline
\end{tabular}
\caption{Input parameters for the numerical analysis. The bottom-quark mass is given in the $\overline{\rm MS}$ scheme evaluated at its own $\overline{\rm MS}$ mass. The quantities $\widehat{\sigma}_{1,2}$ denote the first two modified inverse logarithmic moments of the leading-twist $B$-meson DA defined in Eq.~\eqref{eq:log-moms-def}. The parameters $\lambda_E$ and $\lambda_H$ are nonperturbative parameters entering the higher-twist $B$-meson LCDAs, whose definitions in terms of local matrix elements are given in Eq.~\eqref{def:lambdaEH-main}. The parameters $\alpha_s(1\,\text{GeV})$, $\langle\alpha_s G^2\rangle$ and $\langle\bar q q\rangle$, all at $1\;\text{GeV}$, enter only the two-point sum rule~\eqref{eq:ff2-sum-rule}. The numbers in parentheses denote uncertainties in the last quoted digits, e.g., $190.0(13)=190.0\pm1.3$. $^*$The decay constant $f_{f_2}$ is evaluated from Eq.~\eqref{eq:ff2-sum-rule} with the same $M^2$ and $s_0$ as the LCSRs; the value shown corresponds to the central $M^2$ and $s_0$.}
\label{tab:inputPara}
\end{table}

The $b$-quark mass is taken in the $\overline{\rm MS}$ scheme, while the scale dependence of $\alpha_s(\mu)$ is evaluated numerically with \texttt{RunDec}~\cite{Chetyrkin:2000yt,Herren:2017osy} using five-loop running from the input value $\alpha_s(m_Z)=0.1181$, with flavor thresholds at $\mu=4.8\;\text{GeV}$ ($n_f=5\to4$) and $\mu=1.6\;\text{GeV}$ ($n_f=4\to3$). The $B$-meson decay constant $f_B$ is taken from the $N_f=2+1+1$ lattice QCD average reported in Ref.~\cite{Aoki:2021kgd}. The hard matching scale $\mu_{h_1}$, at which the hard function $\widetilde C^{(-)}(n\cdot p,\mu_{h_1})$ and $C_\perp^{(+)}(n\cdot p,\mu_{h_1})$ are evaluated, has a natural value $\mu_{h_1}\sim n\cdot p$. And the other hard scale $\mu_{h_2}$, at which the HQET decay constant $\widetilde f_B(\mu_{h_2})$ is matched onto the QCD decay constant $f_B$, has a natural value $\mu_{h_2}\sim m_b$. The factorization scale $\mu$ is identified with the hard-collinear scale and varied in the range $1.5\pm 0.5\;\text{GeV}$.

A central nonperturbative ingredient in our sum rules is the set of $B$-meson light-cone distribution amplitudes. Since the $B$-meson LCDAs are not yet sufficiently constrained by first-principles calculations or experimental data, we adopt the phenomenological models constructed in Refs.~\cite{Braun:2017liq,Beneke:2018wjp}. These models are designed to satisfy two classes of constraints: (i)~the classical QCD equations of motion relating $B$-meson LCDAs of different twist~\cite{Kawamura:2001jm,Braun:2017liq}, and (ii)~the correct asymptotic behavior at small quark and gluon momenta determined by the conformal spins of the soft fields.

Following Refs.~\cite{Braun:2017liq,Beneke:2018wjp}, we adopt a general ansatz in which all relevant $B$-meson LCDAs at the reference scale $\mu_0 = 1\;\text{GeV}$ are constructed from a single profile function $f(\omega)$ entering the leading-twist DA as
\begin{align}
\phi_B^+(\omega,\mu_0) = \omega\,f(\omega)\,,
\label{eq:phi+model}
\end{align}
 where $f(\omega)$ is normalized according to $\int_0^\infty d\omega\,\omega\,f(\omega)=1$ and is assumed to fall off sufficiently rapidly at large $\omega$ such that the moments $\int_0^\infty d\omega\,\omega^k f(\omega)$ relevant to the following analysis are finite. While the latter assumption cannot hold in general due to the radiatively generated large-momentum tail~\cite{Lange:2003ff}, it is consistent with tree-level calculations of higher-twist contributions~\cite{Beneke:2018wjp}. The subleading-twist two-particle DA $\phi_B^-(\omega,\mu_0)$, which enters the sum rules already at tree level, decomposes into a Wandzura--Wilczek (WW) contribution fully determined by $\phi_B^+$~\cite{Beneke:2000wa} and a genuine twist-three piece proportional to $(\lambda_E^2-\lambda_H^2)$~\cite{Braun:2017liq}:
\begin{align}
\phi_B^{-,\mathrm{WW}}(\omega,\mu_0) &= \int_\omega^\infty d\rho\, f(\rho)\,,
\nonumber\\
\phi_B^{-,\mathrm{t3}}(\omega,\mu_0) &= \frac{\varkappa}{6}\,(\lambda_E^2-\lambda_H^2)\left[\omega^2 f'(\omega)+4\omega\,f(\omega)-2\int_\omega^\infty d\rho\, f(\rho)\right],
\label{eq:phiminus-model}
\end{align}
where $f'(\omega) \equiv d f(\omega)/d\omega$. The three-particle DAs of twist three and four are likewise determined by $f(\omega)$ through the EOM constraints~\cite{Braun:2017liq,Beneke:2018wjp}:
\begin{align}
\phi_3(\omega_1,\omega_2) &= -\frac{\varkappa}{2}\,(\lambda_E^2-\lambda_H^2)\,\omega_1\,\omega_2^2\,f'(\omega_1+\omega_2)\,,
\nonumber\\
\phi_4(\omega_1,\omega_2) &= \frac{\varkappa}{2}\,(\lambda_E^2+\lambda_H^2)\,\omega_2^2\,f(\omega_1+\omega_2)\,,
\nonumber\\
[\psi_4+\widetilde\psi_4](\omega_1,\omega_2) &= \varkappa\,(\lambda_E^2+\lambda_H^2)\,\omega_1\,\omega_2\,f(\omega_1+\omega_2)\,.
\label{eq:3particle-model}
\end{align}
The normalization constant $\varkappa$ is fixed by the normalization conditions of the higher-twist DAs~\cite{Grozin:1996pq,Braun:2017liq} through
\begin{align}
\varkappa^{-1} = \frac{1}{2}\int_0^\infty d\omega\,\omega^3\,f(\omega)\,.
\label{eq:kappa-norm}
\end{align}

The parameters $\lambda_E^2$ and $\lambda_H^2$ characterize the matrix element of the local quark-gluon-quark operator~\cite{Grozin:1996pq}
\begin{align}
\langle 0|\bar q(0)\,g_s G_{\mu\nu}(0)\,\Gamma\, h_v(0)|\bar B(v)\rangle &= -\frac{i}{6}\,\widetilde f_B(\mu)\,m_B\,\lambda_H^2\,\mathrm{Tr}\!\left[\gamma_5\Gamma P_+\sigma_{\mu\nu}\right]
\nonumber\\
&\quad -\frac{1}{6}\,\widetilde f_B(\mu)\,m_B\left(\lambda_H^2-\lambda_E^2\right)\mathrm{Tr}\!\left[\gamma_5\Gamma P_+(v_\mu\gamma_\nu-v_\nu\gamma_\mu)\right].
\label{def:lambdaEH-main}
\end{align}
QCD sum rule estimates of these matrix elements~\cite{Grozin:1996pq,Nishikawa:2011qk,Rahimi:2021zmp} carry sizable uncertainties, but the ratio $\lambda_E^2/\lambda_H^2 \simeq 0.5$ is found to be stable across different analyses, as many systematic effects cancel~\cite{Beneke:2018wjp}. Following Ref.~\cite{Beneke:2018wjp}, we adopt $\lambda_E^2/\lambda_H^2 = 0.5\pm 0.1$ and $2\lambda_E^2+\lambda_H^2 = 0.25\pm 0.15\;\text{GeV}^2$, and both quoted at $\mu_0 = 1\;\text{GeV}$.

For the specific form of the profile function, we employ the three-parameter model of Ref.~\cite{Beneke:2018wjp}, in which
\begin{align}
f(\omega) = \frac{\Gamma(\beta)}{\Gamma(\alpha)\,\omega_0^2}\, U(\beta-\alpha,\,3-\alpha,\,\omega/\omega_0)\, e^{-\omega/\omega_0}\,,
\label{eq:fprofile-model}
\end{align}
with $U(a,b,z)$ denoting the confluent hypergeometric $U$ function, and $\{\alpha,\,\beta,\,\omega_0\}$ are the three shape parameters. Rather than treating $\{\alpha,\,\beta,\,\omega_0\}$ directly as inputs, we determine them from the physically more transparent set $\{\lambda_B(\mu_0),\,\widehat\sigma_1(\mu_0),\,\widehat\sigma_2(\mu_0)\}$. The inverse moment $\lambda_B$ and the logarithmic inverse moments $\widehat\sigma_{1,2}$ are defined by
\begin{align}
\frac{1}{\lambda_B(\mu)} &= \int_0^\infty \frac{d\omega}{\omega}\,\phi_B^+(\omega,\mu)\,,
\nonumber\\
\frac{\widehat\sigma_n(\mu)}{\lambda_B(\mu)} &= \int_0^\infty \frac{d\omega}{\omega}\,\ln^n\!\frac{e^{-\gamma_E}\lambda_B(\mu)}{\omega}\,\phi_B^+(\omega,\mu)\,,
\label{eq:log-moms-def}
\end{align}
and are related to the model parameters through~\cite{Beneke:2018wjp}
\begin{align}
\lambda_B(\mu_0) &= \frac{\alpha-1}{\beta-1}\,\omega_0\,,
\nonumber\\
\widehat\sigma_1(\mu_0) &= \psi(\beta-1)-\psi(\alpha-1)+\ln\frac{\alpha-1}{\beta-1}\,,
\nonumber\\
\widehat\sigma_2(\mu_0) &= \widehat\sigma_1^2(\mu_0)+\psi'(\alpha-1)-\psi'(\beta-1)+\frac{\pi^2}{6}\,,
\label{eq:hatsigma-relations}
\end{align}
with $\psi(x)$ denoting the digamma function. For the profile function~\eqref{eq:fprofile-model}, the normalization constant in Eq.~\eqref{eq:kappa-norm} evaluates to $\varkappa = \beta(\beta+1)/[3\,\alpha(\alpha+1)\,\omega_0^2]$, and is therefore determined once $\{\alpha,\beta,\omega_0\}$ are fixed by $\{\lambda_B(\mu_0),\widehat\sigma_1(\mu_0),\widehat\sigma_2(\mu_0)\}$.

For the inverse moment we adopt $\lambda_B(\mu_0) = 350\pm 150\;\text{MeV}$, consistent with the QCD sum rule determination $\lambda_B(\mu_0) = 383\pm 153\;\text{MeV}$~\cite{Khodjamirian:2020hob} and the extraction $\lambda_B(\mu_0)=360\pm 110\;\text{MeV}$ from $\bar B_u\to\gamma\ell\bar\nu_\ell$~\cite{Janowski:2021yvz}. Although updated analyses with reduced uncertainties are available, we retain the conservative range adopted in Ref.~\cite{Beneke:2018wjp}, keeping in mind that a robust model-independent determination of $\lambda_B$ is not yet at hand~\cite{Huang:2026fck,Wang:2018wfj,Wang:2016qii}. The three representative sets $\{\widehat\sigma_1(\mu_0),\,\widehat\sigma_2(\mu_0)\} = \{0.0,\,\pi^2/6\}$, $\{0.7,\,6.0\}$, and $\{-0.7,\,-6.0\}$ are adopted from Ref.~\cite{Gao:2021sav}.

 The $B$-meson LCDA specified at the reference scale $\mu_0$ by the parameters $\lambda_B(\mu_0)$ and $\widehat\sigma_{1,2}(\mu_0)$ is evolved to the common factorization scale $\mu$. In practice, this evolution is implemented directly at the level of the full LCDA using the analytic LL solution expressed in terms of Meijer~$G$ functions~\cite{Beneke:2018wjp}:
\begin{align}
\phi_B^+(\omega,\mu) &= U_\phi(\mu,\mu_0)\,\frac{1}{\omega^{p+1}}\,\frac{\Gamma(\beta)}{\Gamma(\alpha)}\,\mathcal{G}(\omega;0,2,1)\,,
\nonumber\\[0.2em]
\phi_B^{-,\mathrm{WW}}(\omega,\mu) &= U_\phi(\mu,\mu_0)\,\frac{1}{\omega^{p+1}}\,\frac{\Gamma(\beta)}{\Gamma(\alpha)}\,\mathcal{G}(\omega;0,1,1)\,,
\nonumber\\[0.2em]
\phi_B^{-,\mathrm{t3}}(\omega,\mu) &= -\frac{\varkappa}{6}\,(\lambda_E^2-\lambda_H^2)\,U_\phi^{\mathrm{t3}}(\mu,\mu_0)\,\frac{\omega_0^2}{\omega^{p+3}}\,\frac{\Gamma(\beta)}{\Gamma(\alpha)}
\nonumber\\
&\quad\times\bigg\{\mathcal{G}(\omega;0,3,3) + (\beta-\alpha)\bigg[\frac{\omega}{\omega_0}\,\mathcal{G}(\omega;0,2,2)
\nonumber\\
&\quad -\beta\,\frac{\omega}{\omega_0}\,\mathcal{G}(\omega;1,2,2)-\mathcal{G}(\omega;1,3,3)\bigg]\bigg\}\,,
\label{eq:phi-evolved}
\end{align}
where $p = \frac{\Gamma_{\rm cusp}^{(0)}}{2\beta_0}\ln[\alpha_s(\mu)/\alpha_s(\mu_0)]$ and
\begin{align}
\mathcal{G}(\omega;l,m,n) \equiv G^{21}_{23}\!\left(\frac{\omega}{\omega_0}\,\bigg|\,{}^{1,\,\beta+l}_{p+m,\,\alpha,\,p+n}\right) ,
\end{align}
denotes the Meijer~$G$ function \cite{Gao:2021sav}. The twist-two and twist-three evolution prefactors $U_\phi(\mu,\mu_0)$ and $U_\phi^{\mathrm{t3}}(\mu,\mu_0)$ are given explicitly in Refs.~\cite{Braun:2015pha,Braun:2017liq,Gao:2021sav}, with the two-loop cusp anomalous dimension included in the evolution exponent. The evolution of $\lambda_E^2$ and $\lambda_H^2$ is neglected numerically, as its effect is small at the scales considered here.

The LCSR-specific parameters --- the Borel mass $M^2$ and the effective threshold $s_0$ --- are determined by the standard criteria: stability of the sum rule prediction within the Borel window, adequate suppression of the continuum contribution, and convergence of the operator product expansion. Following the procedure described in Ref.~\cite{Wang:2015vgv}, we obtain the working intervals
\begin{align}
M^2 = (1.5\pm 0.3)\;\text{GeV}^2\,,\qquad s_0 = (2.53\pm 0.47)\;\text{GeV}^2\,.
\end{align}
The central threshold is that of the two-point QCD sum rule for the $f_2(1270)$ in Ref.~\cite{Cheng:2010hn}, which employs the same interpolating current. It is also consistent with the mass condition of our LCSRs: extracting the mass of the lowest state from the derivative of the logarithm of the Borel-transformed dispersion integral with respect to $-1/M^2$ reproduces $m_{f_2}$ for $s_0=2.56\;\text{GeV}^2$ at $M^2=1.5\;\text{GeV}^2$, while the same condition imposed on the two-point sum rule gives $s_0=2.55\;\text{GeV}^2$. These choices correspond to broader variation ranges than those adopted in previous $B\to f_2$ LCSR analyses~\cite{Wang:2010tz,Aliev:2019ojc}, providing a more conservative estimate of the associated sum-rule uncertainties.

\begin{figure}[htbp]
\centering
\includegraphics[width=.47\textwidth]{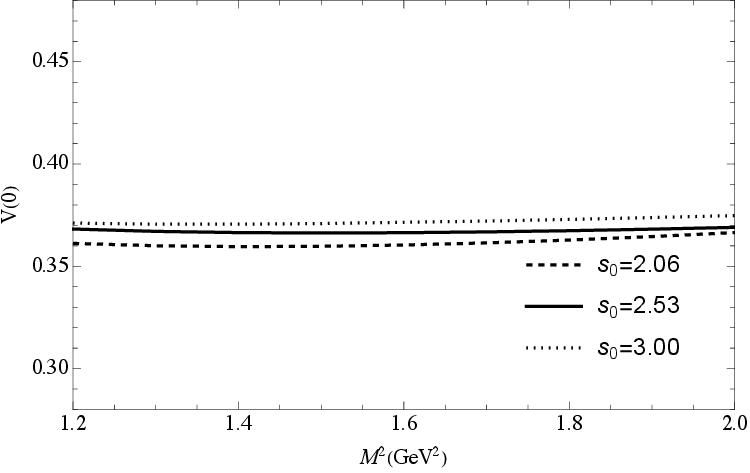}
\qquad
\includegraphics[width=.47\textwidth]{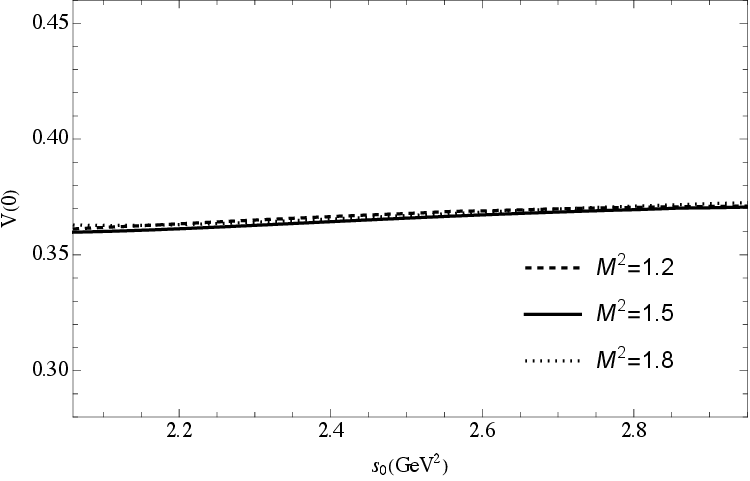}
\caption{Dependence of the NLO form factor $V(0)$ on the Borel parameter $M^2$ (left) and the effective threshold $s_0$ (right), with $f_{f_2}$ evaluated from Eq.~\eqref{eq:ff2-sum-rule} at the same $M^2$ and $s_0$ and all other inputs at their central values. In the left panel the dashed, solid, and dotted curves correspond to $s_0=2.06$, $2.53$, and $3.00\;\mathrm{GeV}^2$, respectively. In the right panel the dashed, solid, and dotted curves correspond to $M^2=1.2$, $1.5$, and $1.8\;\mathrm{GeV}^2$, respectively.}
\label{fig:M2s0Dependence}
\end{figure}

The decay constant $f_{f_2}$ enters all sum rules through the overall factor $1/f_{f_2}$, and its own sum rule is governed by the same continuum threshold. We therefore do not treat it as an independent input, but evaluate it for each choice of $M^2$ and $s_0$ from the two-point sum rule of Ref.~\cite{Cheng:2010hn},
\begin{align}
f_{f_2}^2(1\,\text{GeV})\, m_{f_2}^4\, e^{-m_{f_2}^2/M^2} ={}& \frac{3}{20\pi^2}\,M^6\left[1-\left(1+\frac{s_0}{M^2}+\frac{s_0^2}{2M^4}\right)e^{-s_0/M^2}\right]
\nonumber\\
&-\frac{2M^2}{9\pi}\,\langle\alpha_s G^2\rangle+\frac{32\pi}{9}\,\alpha_s\langle\bar q q\rangle^2\,,
\label{eq:ff2-sum-rule}
\end{align}
with the inputs of Table~\ref{tab:inputPara}; at the central values of $M^2$ and $s_0$ it yields $f_{f_2}(1\,\text{GeV})=102\;\text{MeV}$. The decay constant is then evolved to the common factorization scale $\mu$ according to
\begin{equation}
	f_{f_2}(\mu)=f_{f_2}(\mu_0) \left[ \frac{\alpha_s(\mu)}{\alpha_s(\mu_0)} \right]^{\frac{8C_F}{3\beta_0}},
\end{equation}
where $\mu_0=1\,\text{GeV}$ and $\beta_0=(11N_c-2n_f)/3$. This correlated treatment removes most of the threshold dependence. At $M^2=1.5\;\text{GeV}^2$, $V(0)$ changes by $-1.8\%$ and $+1.3\%$ when $s_0$ is lowered to $2.06\;\text{GeV}^2$ or raised to $3.00\;\text{GeV}^2$, whereas keeping $f_{f_2}(1\,\text{GeV})$ fixed at $102\;\text{MeV}$ would lead to changes of $-26\%$ and $+22\%$. The resulting dependence of $V(0)$ on $M^2$ and $s_0$ is displayed in Fig.~\ref{fig:M2s0Dependence}. At $s_0=2.53\;\text{GeV}^2$, $V(0)$ is minimal at $M^2\simeq 1.5\;\text{GeV}^2$ and varies by less than $1\%$ for $M^2\in[1.2,2.0]\;\text{GeV}^2$.

\subsection{Form factor results and \texorpdfstring{$z$}{z}-series parameterization}

\begin{figure}[htbp]
\centering
\includegraphics[width=.4\textwidth]{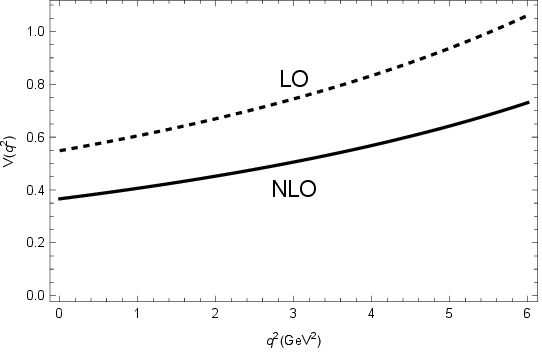}
\quad
\includegraphics[width=.4\textwidth]{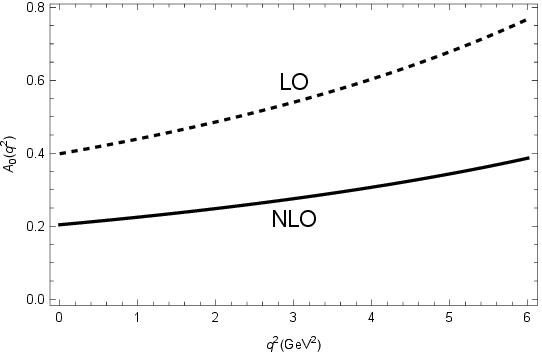}
\quad
\includegraphics[width=.4\textwidth]{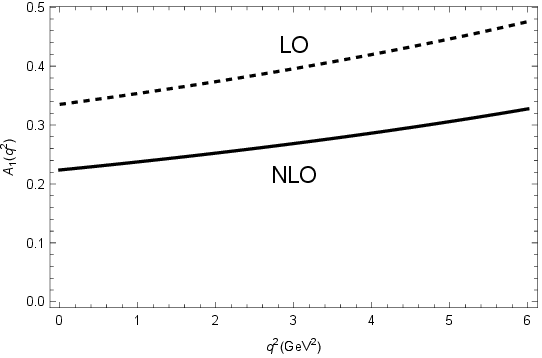}
\quad
\includegraphics[width=.4\textwidth]{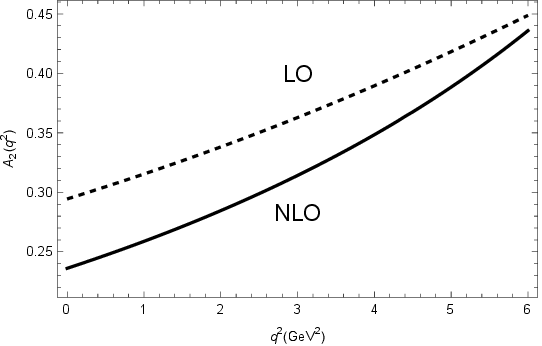}
\quad
\includegraphics[width=.4\textwidth]{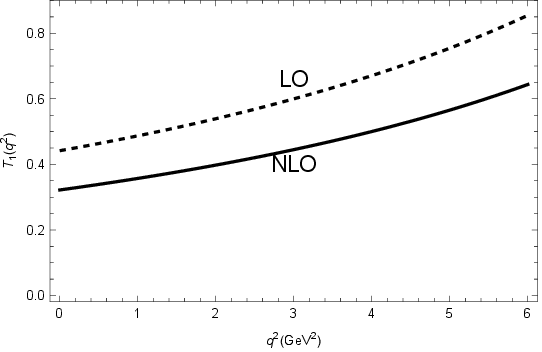}
\quad
\includegraphics[width=.4\textwidth]{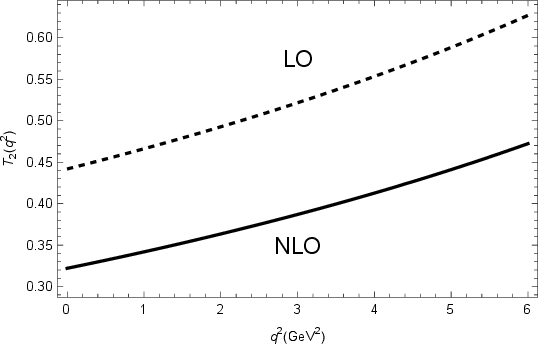}
\quad
\includegraphics[width=.4\textwidth]{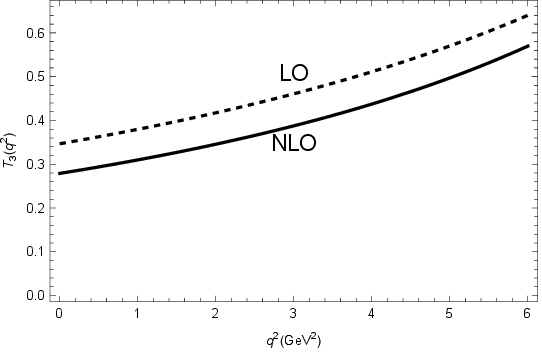}
\caption{Large-recoil predictions for the $B\to f_2(1270)$ form factors $V$, $A_0$, $A_1$, $A_2$, $T_1$, $T_2$, and $T_3$ in the range displayed in the panels, ordered from left to right and top to bottom. Dashed and solid curves denote the tree-level and NLO sum-rule results, respectively. The plots show that the NLO correction lowers all seven central curves over the displayed range.}
\label{fig:SumRuleResults}
\end{figure}

Using the input parameters specified above and the sum-rule expressions derived in the preceding sections, we evaluate the tree-level and NLO predictions for the seven $B\to f_2(1270)$ form factors in the large-recoil region. Table~\ref{tab:form-factor-comparison} collects our LO and NLO central values at maximum recoil, $q^2=0$, together with the corresponding results of previous calculations. The $q^2$ dependence of all seven form factors is subsequently shown in Fig.~\ref{fig:SumRuleResults}. The theoretical uncertainties of this work are evaluated from parameter-scan ensembles; at $q^2=0$ the resulting $0.16$ and $0.84$ quantiles define the lower and upper limits quoted in Table~\ref{tab:form-factor-comparison}. The dominant sources of uncertainty are the inverse moment $\lambda_B$, the LCDA shape parameters $\{\widehat\sigma_1,\,\widehat\sigma_2\}$, and the Borel threshold parameters $M^2$ and $s_0$, while the residual dependence on the hard matching scales $\mu_{h_1}$ and $\mu_{h_2}$ is mild.

Figure~\ref{fig:SumRuleResults} indicates that the NLO correction reduces all seven form factors relative to the tree-level curves over the plotted interval. At $q^2=0$, compared with the LO predictions, the reductions amount to $33\%$ for $V$ and $A_1$, $49\%$ for $A_0$, $20\%$ for $A_2$, $27\%$ for $T_1$ and $T_2$, and $19\%$ for $T_3$. For $V$, $A_0$, $A_1$, $T_1$ and $T_2$ the relative size of the correction hardly changes with $q^2$; at $q^2=6\;\text{GeV}^2$ it amounts to $31\%$, $50\%$, $31\%$, $25\%$ and $25\%$, respectively. For $A_2$ and $T_3$, in contrast, it decreases to $3\%$ and $11\%$ at $q^2=6\;\text{GeV}^2$. This behavior follows from the structure of the sum rules~\eqref{eq:nlo-sum-rules}. The tree-level relation among $A_2$, $V$ and $A_0$ in Sec.~\ref{sec:tree-lcsr} continues to hold at $\mathcal{O}(\alpha_s)$ up to terms proportional to $1-n\cdot p/m_B$, which vanish at $q^2=0$. The larger relative correction to the $\phi_B^-$-dominated term $A_0$ therefore partially compensates the correction to $V$, and the compensation becomes stronger at larger $q^2$ because the weight $2m_{f_2}(m_B+m_{f_2})/[m_B(n\cdot p-m_{f_2}^2/n\cdot p)]$ of this term increases. Similar cancellations between the transverse and longitudinal contributions occur for $T_3$.

The literature entries in Table~\ref{tab:form-factor-comparison} use the same effective polarization vector as Eq.~\eqref{eq:form-factor-definitions}. The two forms $\epsilon^{\mu\nu}q_\nu/m_B$ and $\epsilon^{\mu\nu}p_{B\nu}/m_B$ coincide by transversality, $\epsilon^{\mu\nu}p_\nu=0$. We retain the signs reported in the original references, noting that the conventions for the matrix-element decompositions may differ in their explicit signs and factors of $i$.

We use the published $B\to f_2(1270)$ entries of Refs.~\cite{Khosravi:2015jfa,Emmerich:2018rug,Yang:2010qd,Aliev:2019ojc,Wang:2010ni}, with the pQCD uncertainties taken from Table~V of Ref.~\cite{Wang:2010ni}.

For the earlier $B$-meson LCSR of Ref.~\cite{Wang:2010tz}, we use the $\omega_0=\widetilde\lambda_B$ entries of Table~1 and identify $A_0(0)=A_3(0)$. Equation~(24) of that reference obtains the $f_2$ sum rules by parameter substitutions in the charged $K_2^*$ sum rules. To check the flavor projection, we use the $\omega_0=2\widetilde\lambda_B$ fits selected there for the semileptonic rates and the helicity-rate expressions of Ref.~\cite{Wang:2010ni}. We obtain $\mathcal{B}(B^-\to f_2 e^-\bar\nu_e)/\mathcal{B}(\bar B^0\to a_2^+ e^-\bar\nu_e)\simeq1.05$ with the tabulated form factors and $0.53$ after multiplying the $f_2$ amplitudes by $1/\sqrt{2}$. The published branching fractions give $0.85/1.6\simeq0.53$, supporting the use of this projection in Table~\ref{tab:form-factor-comparison}.

\begin{table}[htbp]
\centering
\footnotesize
\renewcommand{\arraystretch}{1.2}
\setlength{\tabcolsep}{5pt}
\begin{tabular}{l|cccc}
\hline
\multicolumn{5}{c}{(a) Vector and axial-vector form factors} \\
Method & $V(0)$ & $A_0(0)$ & $A_1(0)$ & $A_2(0)$ \\
\hline
This work (LO) & $0.549^{+0.256}_{-0.133}$ & $0.399^{+0.015}_{-0.045}$ & $0.335^{+0.156}_{-0.081}$ & $0.294^{+0.264}_{-0.119}$ \\
This work (NLO) & $0.367^{+0.181}_{-0.108}$ & $0.204^{+0.010}_{-0.036}$ & $0.224^{+0.110}_{-0.066}$ & $0.236^{+0.193}_{-0.099}$ \\
$B$-meson LCSR, twist $\leq4$~\cite{Aliev:2019ojc}
 & $0.11^{+0.07}_{-0.05}$ & $0.20\pm0.04$ & $0.10^{+0.06}_{-0.04}$ & $0.04^{+0.05}_{-0.01}$ \\
3PSR~\cite{Khosravi:2015jfa}
 & $0.12\pm0.04$ & $0.24\pm0.06$ & $0.10\pm0.02$ & $0.09\pm0.02$ \\
$f_2$-meson LCSR~\cite{Emmerich:2018rug}
 & $0.30\pm0.03$ & $0.22\pm0.02$ & $0.17\pm0.01$ & $0.11\pm0.02$ \\
Tensor-meson LCSR~\cite{Yang:2010qd}
 & $0.18\pm0.02$ & $0.20\pm0.04$ & $0.14\pm0.02$ & $0.10\pm0.02$ \\
pQCD~\cite{Wang:2010ni}
 & $0.12^{+0.03}_{-0.03}$ & $0.13^{+0.04}_{-0.03}$ & $0.08^{+0.02}_{-0.02}$ & $0.04^{+0.01}_{-0.01}$ \\
$B$-meson LCSR~\cite{Wang:2010tz}
 & $0.403^{+0.184}_{-0.113}$ & $0.226^{+0.417}_{-0.262}$ & $0.247^{+0.120}_{-0.071}$ & $0.262^{+0.177}_{-0.120}$ \\
\hline
\end{tabular}

\vspace{1.2ex}

\begin{tabular}{l|ccc}
\hline
\multicolumn{4}{c}{(b) Tensor form factors} \\
Method & $T_1(0)$ & $T_2(0)$ & $T_3(0)$ \\
\hline
This work (LO) & $0.442^{+0.206}_{-0.107}$ & $0.442^{+0.206}_{-0.107}$ & $0.347^{+0.265}_{-0.122}$ \\
This work (NLO) & $0.322^{+0.163}_{-0.094}$ & $0.322^{+0.163}_{-0.094}$ & $0.279^{+0.207}_{-0.108}$ \\
$B$-meson LCSR, twist $\leq4$~\cite{Aliev:2019ojc}
 & $0.10^{+0.05}_{-0.04}$ & $0.10^{+0.05}_{-0.04}$ & $0.04^{+0.04}_{-0.02}$ \\
$f_2$-meson LCSR~\cite{Emmerich:2018rug}
 & $0.11\pm0.02$ & $0.12\pm0.01$ & $-0.02\pm0.04$ \\
Tensor-meson LCSR~\cite{Yang:2010qd}
 & $0.15\pm0.02$ & $0.14\pm0.02$ & $0.06\pm0.02$ \\
pQCD~\cite{Wang:2010ni}
 & $0.10^{+0.03}_{-0.02}$ & $0.10^{+0.03}_{-0.02}$ & $0.09^{+0.03}_{-0.02}$ \\
$B$-meson LCSR~\cite{Wang:2010tz}
 & $0.311^{+0.141}_{-0.092}$ & $0.311^{+0.141}_{-0.092}$ & $0.269^{+0.141}_{-0.092}$ \\
\hline
\end{tabular}
\caption{The seven $B\to f_2(1270)$ form factors at maximum recoil, $q^2=0$. Our LO and NLO central values are evaluated at the default inputs, and the quoted uncertainty intervals correspond to the central $68\%$ of the parameter-scan distributions. The entries of Ref.~\cite{Wang:2010tz} include the $1/\sqrt{2}$ flavor projection described in the text.}
\label{tab:form-factor-comparison}
\end{table}

Our NLO predictions agree with the earlier $B$-meson LCSR results~\cite{Wang:2010tz} within uncertainties, while the level of agreement with other approaches varies among the form factors. In particular, our prediction for $A_0(0)$ is consistent with the other determinations within uncertainties, whereas the other six form factors lie above most of them.

The LCSR predictions are most reliable in the large-recoil region $0 \leq q^2 \lesssim 8\;\text{GeV}^2$, where the light-cone expansion converges well and the quark--hadron duality assumption underlying the sum rules is expected to hold. To extend the form factor predictions to the full kinematical range $0\leq q^2 \leq (m_B-m_{f_2})^2$, we employ the Bourrely--Caprini--Lellouch (BCL) $z$-series parameterization~\cite{Bourrely:2008za}. The expansion coefficients are subject to the kinematic relations among the form factors in Eq.~\eqref{eq:kinematic-constraints}. The conformal variable $z$ is defined through
\begin{align}
z(q^2,t_0) = \frac{\sqrt{t_+ - q^2}-\sqrt{t_+ - t_0}}{\sqrt{t_+ - q^2}+\sqrt{t_+ - t_0}}\,,
\label{eq:zdef}
\end{align}
where $t_+ = (m_B + m_{f_2})^2$ is the $Bf_2$ pair-production threshold, which we use as a common parameter in the definition of $z$; the crossed-channel cuts of the individual form factors start at the lower $B\pi$ ($V$, $T_1$) and $B^*\pi$ ($A_0$, $A_1$, $A_2$, $T_2$, $T_3$) thresholds. The semileptonic region is mapped to a small interval $|z|\ll 1$. The free parameter $t_0 < t_+$ is chosen to minimize the range of $z$ over the physical region,
\begin{align}
t_0 = t_+ - \sqrt{t_+(t_+ - t_-)}\,,\qquad t_- = (m_B-m_{f_2})^2\,.
\end{align}
The form factors are then expanded as
\begin{align}
F_i(q^2) = \frac{1}{1-q^2/m_{{\rm pole},i}^2}\left\{b_0^{(i)}
+\sum_{k=1}^{N-1} b_k^{(i)}\left[z^k(q^2,t_0)-z^k(0,t_0)\right]\right\},
\label{eq:BCL}
\end{align}
where $m_{{\rm pole},i}$ is the mass of the lowest $B$-meson resonance with the appropriate quantum numbers for each form factor. In the numerical fits, we adopt the pole masses following Refs.~\cite{Bharucha:2015bzk,Gao:2019lta},
\begin{align*}
m_{{\rm pole},V}=m_{{\rm pole},T_1} &= 5.325\;\text{GeV}, && (J^P=1^-),\\
m_{{\rm pole},A_0} &= 5.279\;\text{GeV}, && (J^P=0^-),\\
m_{{\rm pole},A_1}=m_{{\rm pole},A_2}=m_{{\rm pole},T_2}=m_{{\rm pole},T_3}
&= 5.726\;\text{GeV}, && (J^P=1^+).
\end{align*}
We find that truncating the expansion at $N=3$ provides a satisfactory description of the LCSR data points. With the convention in Eq.~\eqref{eq:BCL}, the leading coefficient has the direct interpretation $b_0^{(i)}=F_i(0)$.

The BCL coefficients $b_k^{(i)}$ are determined from fits to replicas of the LCSR predictions at several values of $q^2$ in the range $-2\leq q^2\leq 3\;\text{GeV}^2$. The form factors $A_0$, $A_1$, $A_2$ are fitted jointly, and so are $T_1$, $T_2$, with $b_0^{(A_2)}$ and $b_0^{(T_2)}$ fixed by Eq.~\eqref{eq:kinematic-constraints}. In each replica the coefficients are obtained from a least-squares fit weighted by the variances of the LCSR points, so that the coefficient ensembles carry the full correlations of the input points, including those among the jointly fitted form factors. Table~\ref{tab:BCL-coefficients} collects the means and standard deviations of the resulting coefficient ensembles, together with the nontrivial entries of the corresponding correlation matrices. For compactness, we quote
$\rho_{mn}^{(i)}=\operatorname{Cov}(b_m^{(i)},b_n^{(i)})/[\sigma(b_m^{(i)})\sigma(b_n^{(i)})]$; the diagonal entries are unity and the remaining half of each symmetric matrix is implicit.

\begin{table}[htbp]
\centering
\small
\renewcommand{\arraystretch}{1.25}
\setlength{\tabcolsep}{6pt}
\begin{tabular}{c|ccc|ccc}
\hline
& \multicolumn{3}{c|}{BCL coefficients} & \multicolumn{3}{c}{Correlation coefficients} \\
$F_i$ & $b_0^{(i)}$ & $b_1^{(i)}$ & $b_2^{(i)}$
      & $\rho_{01}^{(i)}$ & $\rho_{02}^{(i)}$ & $\rho_{12}^{(i)}$ \\
\hline
$V$   & $0.401(138)$ & $-7.653(1329)$ & $28.964(5908)$ & $-0.538$ & $-0.091$ & $-0.785$ \\
$A_0$ & $0.191(24)$  & $-3.163(1198)$ & $11.109(5947)$ & $-0.510$ & $0.406$  & $-0.992$ \\
$A_1$ & $0.245(84)$  & $-1.133(611)$  & $1.239(3327)$  & $0.667$  & $-0.847$ & $-0.939$ \\
$A_2$ & $0.279(139)$ & $-4.826(2344)$ & $17.663(9339)$ & $-0.920$ & $0.846$  & $-0.986$ \\
\hline
$T_1$ & $0.354(123)$ & $-6.799(1203)$ & $25.660(5259)$ & $-0.556$ & $-0.064$ & $-0.789$ \\
$T_2$ & $0.354(123)$ & $-1.683(890)$  & $1.958(4914)$  & $0.657$  & $-0.844$ & $-0.937$ \\
$T_3$ & $0.325(152)$ & $-7.713(2947)$ & $32.686(12182)$ & $-0.922$ & $0.850$  & $-0.987$ \\
\hline
\end{tabular}
\caption{BCL fit results for the seven form factors. The correlation coefficients specify the upper-triangular part of each symmetric $3\times3$ coefficient correlation matrix.}
\label{tab:BCL-coefficients}
\end{table}

\begin{figure}[htbp]
\centering
\includegraphics[width=.4\textwidth]{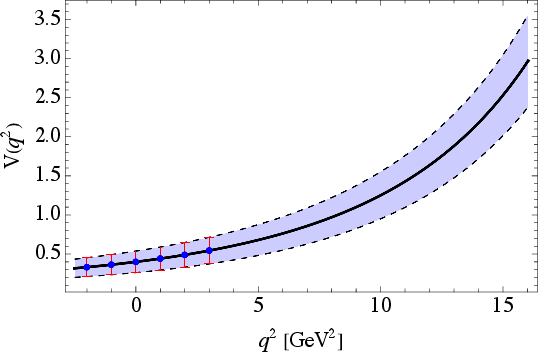}
\qquad
\includegraphics[width=.4\textwidth]{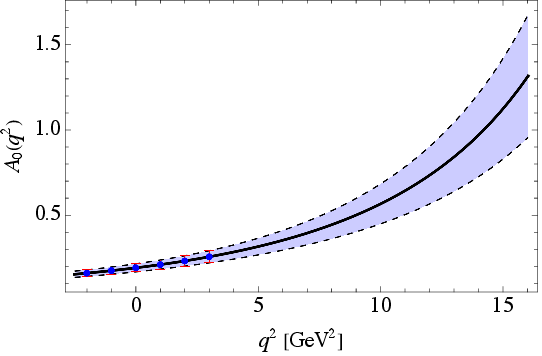}
\qquad
\includegraphics[width=.4\textwidth]{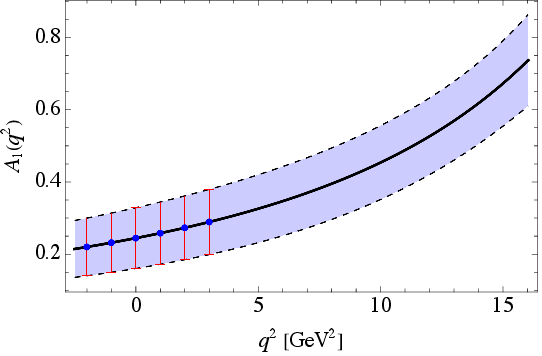}
\qquad
\includegraphics[width=.4\textwidth]{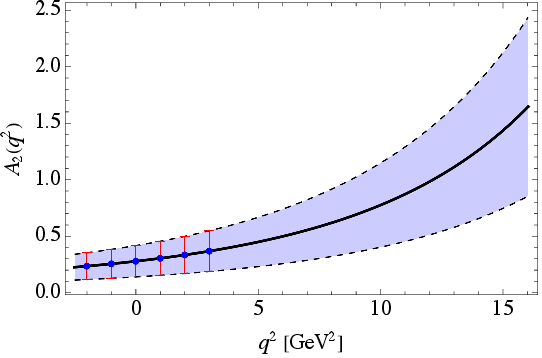}
\qquad
\includegraphics[width=.4\textwidth]{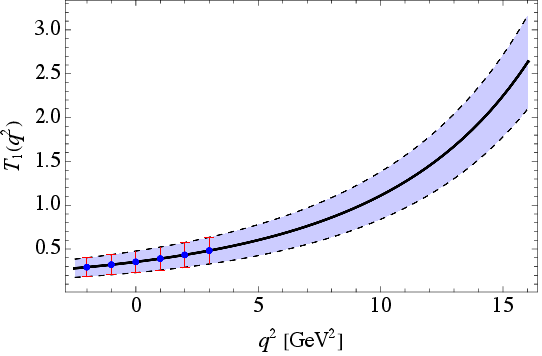}
\qquad
\includegraphics[width=.4\textwidth]{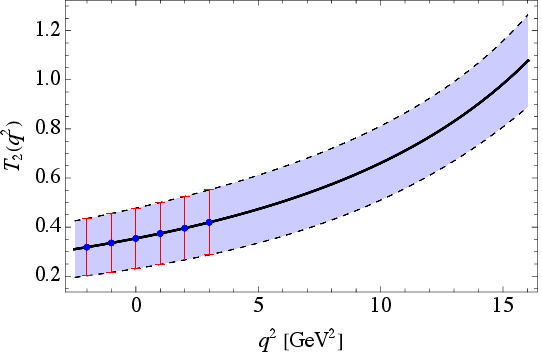}
\qquad
\includegraphics[width=.4\textwidth]{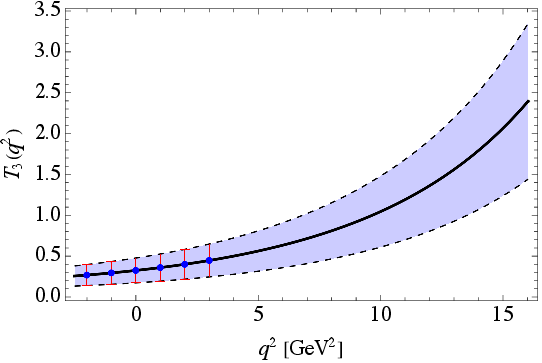}
\caption{The $B\to f_2(1270)$ form factors $V$, $A_0$, $A_1$, $A_2$, $T_1$, $T_2$, and $T_3$ as functions of $q^2$ at NLO accuracy, ordered from left to right and top to bottom. The solid curves show the BCL fits of Table~\ref{tab:BCL-coefficients}, and the shaded bands their one-standard-deviation uncertainties, which combine the variations of all inputs. The points with error bars are the means and standard deviations of the LCSR predictions used in the fits.}
\label{fig:NLOq2Dependence}
\end{figure}

The fitted coefficients determine the extrapolated central curves, while their covariance matrices are used to propagate the uncertainties outside the LCSR region. The resulting $q^2$ dependence is displayed in Fig.~\ref{fig:NLOq2Dependence}.

As seen from Fig.~\ref{fig:NLOq2Dependence}, the form factors exhibit smooth $q^2$ dependence over the entire kinematical range. The uncertainty bands are narrowest near $q^2 = 0$ and broaden at larger $q^2$ values, reflecting the extrapolation away from the region where the LCSRs provide the most reliable constraints. In the absence of lattice QCD results for $B\to f_2$ transitions, which would provide complementary constraints at large $q^2$, the $z$-series expansion offers a systematic framework to obtaining form factor predictions across the full physical domain.

\section{Conclusion}
\label{sec:conclusion}
In this work, we have performed the first NLO calculation of the $B\to f_2(1270)$ transition form factors within the $B$-meson light-cone sum rule framework at leading power in the $\sqrt{\Lambda_{\rm QCD}/m_b}$ expansion, extending the existing tree-level analyses~\cite{Wang:2010tz,Aliev:2019ojc}.

After subtracting the infrared divergences through matching onto the bilocal HQET operators, the resulting hard-scattering kernels are infrared finite and admit a factorized representation in terms of the hard functions $C^{(\pm)}(n\cdot p,\mu)$ and $C_\perp^{(+)}(n\cdot p,\mu)$, together with the jet functions $J^{(\pm)}$ and $J_\perp^{(+)}$. On this basis, the renormalization group equations for the individual components have been solved, and the large logarithms arising from the separation of the hard scale $\mu_h\sim m_b$ and the hard-collinear scale $\mu_{hc}\sim\sqrt{m_b\Lambda_{\rm QCD}}$ have been resummed to next-to-leading-logarithmic accuracy.

For the nonperturbative $B$-meson LCDAs, we have adopted the general profile-function ansatz $\phi_B^+(\omega) = \omega\,f(\omega)$ of Refs.~\cite{Braun:2017liq,Beneke:2018wjp}, in which the relevant two-particle and three-particle DAs up to twist four are constructed in terms of a common profile function $f(\omega)$ and the relevant local HQET parameters, subject to the tree-level equations of motion. The specific three-parameter model, characterized by the confluent hypergeometric $U$ function, is fixed by the physically transparent inputs $\{\lambda_B,\,\widehat\sigma_1,\,\widehat\sigma_2\}$, and the leading-twist DA is evolved analytically to the factorization scale using Meijer~$G$ functions. Combining these ingredients, the NLO sum rules yield form factor predictions in the large-recoil region that have been extrapolated to the full kinematical range $0\leq q^2\leq (m_B-m_{f_2})^2$ via the BCL $z$-series parameterization.

The dominant theoretical uncertainties arise from the inverse moment $\lambda_B$ and the LCDA shape parameters $\widehat\sigma_{1,2}$, while the dependence on the hard matching scales is mild after NLL resummation. A reduction of the uncertainty on $\lambda_B$ from future lattice QCD or $B\to\gamma\ell\nu$ analyses would translate directly into more precise form factor predictions.

The form factors obtained in this work provide the essential nonperturbative input for phenomenological studies of $B\to f_2(1270)$ semileptonic decays. In particular, they can be used to predict differential branching fractions and angular observables in $B\to f_2(1270)\ell\bar\nu_\ell$, which are sensitive to the $V\!-\!A$ structure of the weak current and may offer complementary probes of lepton flavour universality.

\acknowledgments

We are grateful to Yong-Kang Huang, and Bo-Xuan Shi for helpful and illuminating discussions. This work was supported by the National Natural Science Foundation of China under Grants No.~12475097 and No.~12535006, the Natural Science Foundation of Tianjin under Grant No.~25JCZDJC01190, and the Fundamental Research Funds for the Central Universities under Grant No.~63261180. Xue-Chen Zhao is supported by the China Postdoctoral Science Foundation under Grant Number GZB20250794, 2026T190897 and 2026M793702. In addition, Teng-Fei Wang acknowledges additional support from the University Development Fund of the Chinese University of Hong Kong, Shenzhen under Grant No.~UDF0100386, and the Guangdong Basic and Applied Basic Research Foundation under Grant No.~2026A1515011306.

\newpage
\appendix
\section{Spectral representations}
\label{appendix:spectral-representations}
The spectral densities in Sec.~\ref{sec:nlo-lcsr} follow from the imaginary parts of the convolution integrals in Eq.~\eqref{eq:renormalized-factorization-formulae} upon the substitution $\bar n\cdot p\to\omega'+i0$. Here and in the following, this prescription is understood, and the corresponding infinitesimal imaginary parts in the denominators and logarithms are left implicit. With $\bar n\cdot p\to\omega'$, the logarithms of the jet functions read
\begin{equation}
    \ln\hat\mu_{hc}^2=\ln\frac{\mu^2}{n\cdot p\,(\omega-\omega')},\qquad
    \ln(1+\eta)=\ln\frac{\omega'-\omega}{\omega'},\qquad
    \ln\eta=\ln\frac{-\omega}{\omega'}.
\end{equation}
With $[J]_1$ denoting the coefficient of $\alpha_sC_F/(4\pi)$ in the jet function $J$, this decomposition reads
\begin{align}
    \frac{\omega}{\omega-\bar n\cdot p}\,\big[J^{(+)}_{\perp,X}\big]_1
    ={}&\frac{\bar n\cdot p}{\omega-\bar n\cdot p}\,\mathcal K
    -\frac{8}{3}\ln\hat\mu_{hc}^2-\frac{46}{9}
    \nonumber\\
    &+\frac{\bar n\cdot p}{\omega}\Big[2\ln(1+\eta)\ln\hat\mu_{hc}^2+\ln^2(1+\eta)+\frac{17}{3}\ln(1+\eta)\Big],
    \nonumber\\
    \frac{\omega\,(\omega+2\,\bar n\cdot p)}{\omega-\bar n\cdot p}\,\big[\widetilde J^{(-)}_{\parallel,X}\big]_1
    ={}&\frac{3\,(\bar n\cdot p)^2}{\omega-\bar n\cdot p}\,\mathcal K
    +\frac{4}{3}\,(\omega-12\,\bar n\cdot p)\ln\hat\mu_{hc}^2
    \nonumber\\
    &+\frac{6\,(\bar n\cdot p)^2}{\omega}\ln(1+\eta)
    +2\,\bar n\cdot p\,\ln\frac{\eta}{1+\eta}
    +\frac{29\,\omega-273\,\bar n\cdot p}{9},
    \nonumber\\
    \omega\,\big[J^{(+)}_{\parallel,V}\big]_1
    ={}&\Big(\frac{\omega}{3}-2\,\bar n\cdot p\Big)\ln\hat\mu_{hc}^2
    +\frac{(\bar n\cdot p)^2}{\omega}\ln(1+\eta)
    -3\,\bar n\cdot p+\frac{11}{9}\,\omega,
    \label{eq:kernel-decomposition}
\end{align}
with
\begin{equation}
    \mathcal K\equiv\ln^2\hat\mu_{hc}^2-2\ln(1+\eta)\ln\hat\mu_{hc}^2-\ln^2(1+\eta)-\frac{8}{3}\ln\hat\mu_{hc}^2-\frac{17}{3}\ln(1+\eta)-\frac{\pi^2}{6}-\frac{61}{9}.
\end{equation}
The imaginary parts of the logarithms are
\begin{equation}
\begin{aligned}
    &\frac{1}{\pi}\,{\rm Im}\ln\hat\mu_{hc}^2=\theta(\omega'-\omega),\qquad\qquad
    \frac{1}{\pi}\,{\rm Im}\ln(1+\eta)=\theta(\omega-\omega'),\qquad\qquad
    \frac{1}{\pi}\,{\rm Im}\ln\eta=1,\\
    &\frac{1}{\pi}\,{\rm Im}\ln^2\hat\mu_{hc}^2=2\,\theta(\omega'-\omega)\ln\frac{\mu^2}{n\cdot p\,(\omega'-\omega)},\qquad
    \frac{1}{\pi}\,{\rm Im}\ln^2(1+\eta)=2\,\theta(\omega-\omega')\ln\frac{\omega-\omega'}{\omega'},\\
    &\frac{1}{\pi}\,{\rm Im}\big[\ln(1+\eta)\ln\hat\mu_{hc}^2\big]=\theta(\omega'-\omega)\ln\frac{\omega'-\omega}{\omega'}+\theta(\omega-\omega')\ln\frac{\mu^2}{n\cdot p\,(\omega-\omega')}.
\end{aligned}
\label{eq:log-imaginary-parts}
\end{equation}
We need the spectral functions of the convolutions of $1/(\omega-\omega')$ times a logarithm with $\phi(\omega)$, where $\phi(\omega)$ stands for $\phi_B^+(\omega,\mu)$ or $\phi_B^-(\omega,\mu)$:
{
\allowdisplaybreaks
\begin{align}
    &\frac{1}{\pi}\,{\rm Im}_{\omega'}\int_0^{\infty}\frac{d\omega}{\omega-\omega'}\,\phi(\omega)=\phi(\omega'),\\
    &\frac{1}{\pi}\,{\rm Im}_{\omega'}\int_0^{\infty}\frac{d\omega}{\omega-\omega'}\ln\frac{\mu^2}{n\cdot p\,(\omega-\omega')}\,\phi(\omega)
    =\int_0^{\infty}d\omega\left[\frac{\theta(\omega'-\omega)}{\omega-\omega'}\right]_{\oplus}\phi(\omega)
    \nonumber\\
    &\hspace{206pt}+\ln\frac{\mu^2}{n\cdot p\,\omega'}\,\phi(\omega'),\\
    &\frac{1}{\pi}\,{\rm Im}_{\omega'}\int_0^{\infty}\frac{d\omega}{\omega-\omega'}\ln^2\frac{\mu^2}{n\cdot p\,(\omega-\omega')}\,\phi(\omega)=\int_0^{\infty}d\omega\left[\frac{2\,\theta(\omega'-\omega)}{\omega-\omega'}\ln\frac{\mu^2}{n\cdot p\,(\omega'-\omega)}\right]_{\oplus}\phi(\omega)
    \nonumber\\
    &\hspace{210pt}+\left[\ln^2\frac{\mu^2}{n\cdot p\,\omega'}-\frac{\pi^2}{3}\right]\phi(\omega'),\\
    &\frac{1}{\pi}\,{\rm Im}_{\omega'}\int_0^{\infty}\frac{d\omega}{\omega-\omega'}\ln\frac{\omega'-\omega}{\omega'}\,\phi(\omega)
    =-\int_{\omega'}^{\infty}d\omega\,\ln\frac{\omega-\omega'}{\omega'}\,\frac{d\phi(\omega)}{d\omega},\\
    &\frac{1}{\pi}\,{\rm Im}_{\omega'}\int_0^{\infty}\frac{d\omega}{\omega-\omega'}\ln^2\frac{\omega'-\omega}{\omega'}\,\phi(\omega)
    =-\int_{\omega'}^{\infty}d\omega\left[\ln^2\frac{\omega-\omega'}{\omega'}-\frac{\pi^2}{3}\right]\frac{d\phi(\omega)}{d\omega},\\
    &\frac{1}{\pi}\,{\rm Im}_{\omega'}\int_0^{\infty}\frac{d\omega}{\omega-\omega'}\ln\frac{\omega'-\omega}{\omega'}\ln\frac{\mu^2}{n\cdot p\,(\omega-\omega')}\,\phi(\omega)
    \nonumber\\
    &=\int_0^{\infty}d\omega\left[\frac{\theta(\omega'-\omega)}{\omega-\omega'}\ln\frac{\omega'-\omega}{\omega'}\right]_{\oplus}\phi(\omega)
    \nonumber\\
    &\phantom{=}+\frac{1}{2}\int_{\omega'}^{\infty}d\omega\left[\ln^2\frac{\mu^2}{n\cdot p\,(\omega-\omega')}-\ln^2\frac{\mu^2}{n\cdot p\,\omega'}+\frac{\pi^2}{3}\right]\frac{d\phi(\omega)}{d\omega}.
\end{align}
}
The spectral representations involving $\ln^2\hat\mu_{hc}^2$, $\ln(1+\eta)$, $\ln^2(1+\eta)$ and $\ln(1+\eta)\ln\hat\mu_{hc}^2$ were derived in Ref.~\cite{DeFazio:2007hw} and cross-checked in Ref.~\cite{Wang:2015vgv}.

\section{Evolution factors}
\label{appendix:evolution-factors}
The evolution factors $U_1(n \cdot p, \mu_{h1}, \mu)$ and $U_2(\mu_{h2}, \mu)$ for the hard functions and $\tilde{f}_B$ are given by \cite{Beneke:2011nf, Wang:2015vgv}. Expanding the anomalous dimensions and the QCD beta function as

\begin{equation}
\gamma(\alpha_s) = \sum_{n=0}^\infty \left( \frac{\alpha_s}{4\pi} \right)^{n+1} \gamma_n, \quad
\beta(\alpha_s) = -8\pi \sum_{n=0}^\infty \left( \frac{\alpha_s}{4\pi} \right)^{n+2} \beta_n, \quad
\Gamma_{\text{cusp}}(\alpha_s) = \sum_{n=0}^\infty \left( \frac{\alpha_s}{4\pi} \right)^{n+1} \Gamma_n,
\end{equation}
where
\begin{align}
    \Gamma_0 &= 4 C_F, \quad \Gamma_1 = C_F \left[ \frac{268}{3} - 4\pi^2 -\frac{40}{9}n_l \right], \nonumber\\
    \Gamma_2 &= C_F \left[ 1470 - \frac{536 \pi^2}{3} + \frac{44\pi^4}{5} + 264\zeta(3) + n_l \left(-\frac{1276}{9}+\frac{80\pi^2}{9}-\frac{208}{3}\zeta(3)\right) - \frac{16}{27} n_l^2 \right],
\end{align}
and
\begin{equation}
    \gamma_0 = -5 C_F, \quad \gamma_1 = C_F \left[ -\frac{1585}{18} - \frac{5\pi^2}{6} + 34 \zeta(3) + \left(\frac{125}{27}+\frac{\pi^2}{3}\right) n_l \right].
\end{equation}
Hence, the evolution factor for the hard functions is given by
\begin{align}
& U_1(n \cdot p, \mu_{h1}, \mu) = \exp \left( \int_{\alpha_s(\mu_{h1})}^{\alpha_s(\mu)} d\alpha_s \left[ \frac{\gamma(\alpha_s)}{\beta(\alpha_s)} + \frac{\Gamma_{\text{cusp}}(\alpha_s)}{\beta(\alpha_s)} \left( \ln \frac{n \cdot p}{\mu_{h1}} - \int_{\alpha_s(\mu_{h1})}^{\alpha_s} \frac{d\alpha_s'}{\beta(\alpha_s')} \right) \right] \right) \notag \\
&= \exp \left( -\frac{\Gamma_0}{4\beta_0^2} \left( \frac{4\pi}{\alpha_s(\mu_{h1})} \left[ \ln r - 1 + \frac{1}{r} \right] - \frac{\beta_1}{2\beta_0} \ln^2 r + \left( \frac{\Gamma_1}{\Gamma_0} - \frac{\beta_1}{\beta_0} \right) [r - 1 - \ln r] \right) \right) \notag \\
&\quad \times \left( \frac{n \cdot p}{\mu_{h1}} \right)^{-\frac{\Gamma_0}{2\beta_0} \ln r} r^{-\frac{\gamma_0}{2\beta_0}} \times \left[ 1 - \frac{\alpha_s(\mu_{h1})}{4\pi} \frac{\Gamma_0}{4\beta_0^2} \left( \frac{\Gamma_2}{2\Gamma_0} [1-r]^2 + \frac{\beta_2}{2\beta_0} \left[ 1 - r^2 + 2\ln r \right] \right. \right. \notag \\
&\quad - \frac{\Gamma_1 \beta_1}{2\Gamma_0 \beta_0} \left[ 3 - 4r + r^2 + 2r\ln r \right] + \frac{\beta_1^2}{2\beta_0^2} [1-r] [1-r - 2\ln r] \bigg) \notag \\
&\quad + \frac{\alpha_s(\mu_{h1})}{4\pi} \left( \ln \frac{n \cdot p}{\mu_{h1}} \left( \frac{\Gamma_1}{2\beta_0} - \frac{\Gamma_0 \beta_1}{2\beta_0^2} \right) + \frac{\gamma_1}{2\beta_0} - \frac{\gamma_0 \beta_1}{2\beta_0^2} \right) [1-r] + \mathcal{O}(\alpha_s^2) \bigg] ,
\end{align}
with $r=\alpha_s(\mu)/\alpha_s(\mu_{h1})$.

For the B-meson decay constant, the RGE is
\begin{equation}
    \frac{d}{d \ln \mu} \tilde{f}_B(\mu) = \tilde{\gamma}(\alpha_s) \tilde{f}_B(\mu),
\end{equation}
and,
\begin{equation}
	\begin{aligned}
		&\tilde{\gamma}(\alpha_s)=\sum_{n=0}^{\infty}\left(\frac{\alpha_s}{4\pi}\right)^{n+1}\tilde{\gamma}_n,\qquad\tilde{\gamma}_0=3C_F,\qquad
			\tilde{\gamma}_1=C_F\left(\frac{127}{6}+\frac{14\pi^2}{9}-\frac{5}{3}n_f\right).
	\end{aligned}
\end{equation}
where $n_f = n_l$ is the number of active light quark flavors. The solution to the RGE for $\tilde{f}_B$ is given by
\begin{align}
	U_2(\mu_{h2},\mu)
	&=\exp\left[\int_{\alpha_s(\mu_{h2})}^{\alpha_s(\mu)}d\alpha_s\,
	\frac{\tilde{\gamma}(\alpha_s)}{\beta(\alpha_s)}\right]\notag\\
	&=z^{-\frac{\tilde{\gamma}_0}{2\beta_0}}
		\left[1+\frac{\alpha_s(\mu_{h2})}{4\pi}
		\left(\frac{\tilde{\gamma}_1}{2\beta_0}
		-\frac{\tilde{\gamma}_0\beta_1}{2\beta_0^2}\right)(1-z)
		+\mathcal{O}(\alpha_s^2)\right].
\end{align}
with $z = \alpha_s(\mu) / \alpha_s(\mu_{h2})$.

The QCD evolution factor $U_3(\nu_h, \nu)$ for the tensor current is given by

\begin{eqnarray}
U_3(\nu_{h}, \nu) &={}& {\rm Exp}  \bigg [ \int_{\alpha_s(\nu_{h})}^{\alpha_s(\nu)} \,
d \alpha_s \, \frac{\gamma_T(\alpha_s)}{\beta(\alpha_s)} \bigg ] \, \nonumber \\
&={}& z^{- \frac{\gamma_T^{(0)}}{2 \,\beta_0}} \bigg [1+ \frac{\alpha_s(\nu_{h})}{4 \pi}  \,
\left (  {\gamma_T^{(1)} \over 2 \, \beta_0} - {\gamma_T^{(0)} \, \beta_1 \over 2 \, \beta_0^2 } \right ) (1-z)
+{\cal O}(\alpha_s^2) \bigg ]\,,
\end{eqnarray}
with $z=\alpha_s(\nu)/\alpha_s(\nu_h)$. At two-loop order, the anomalous dimension of the tensor current, $\gamma_T(\alpha_s)$, is given by \cite{Bell:2010mg}
\begin{eqnarray}
\gamma_T(\alpha_s) &={}& \sum_{n=0}^{\infty} \, \left ( {\alpha_s(\mu) \over 4 \, \pi} \right )^{n+1} \,
\gamma_T^{(n)} \,, \qquad \gamma_T^{(0)} = - 2\, C_F  \,, \nonumber \\
\gamma_T^{(1)} &={}&   C_F \, \left [ 19 \, C_F \,  -{257 \over 9} \, C_A
+  {52 \over 9} \, n_f \, T_F \right ]\,.
\end{eqnarray}

When the evolution crosses the charm-quark threshold $\mu_c = 1.6\,\mathrm{GeV}$, the evolution factors $U_1$, $U_2$, and $U_3$ (as well as $U_\phi$ and $U_\phi^{\mathrm{t3}}$ in Sec.~\ref{sec:numerical-analysis}) are evaluated piecewise across $\mu_c$, e.g.\ $U_2(\mu_{h2},\mu) = U_2(\mu_c,\mu)\,U_2(\mu_{h2},\mu_c)$ for $\mu < \mu_c < \mu_{h2}$.


\bibliographystyle{JHEP}
\bibliography{biblio.bib}




\end{document}